\documentclass[a4paper,10pt,twocolumn]{article}

\usepackage[T1]{fontenc}
\usepackage[utf8]{inputenc}
\usepackage{lmodern}
\usepackage[a4paper,left=19mm,right=19mm,top=22mm,bottom=22mm]{geometry}
\usepackage{microtype}
\usepackage{amsmath,amssymb,amsthm,mathtools,bm}
\usepackage{graphicx}
\graphicspath{{figures/}}
\usepackage{booktabs,array,enumitem}
\usepackage{arydshln} 
\usepackage{xcolor}
\usepackage{tikz}
\usepackage{caption}
\usepackage[numbers,super,sort&compress]{natbib}
\usepackage[hidelinks,bookmarksnumbered=true]{hyperref}

\setlist{nosep,leftmargin=*}
\allowdisplaybreaks[1]

\newif\ifdraftnotes
\draftnotestrue

\newif\ifadditionalappendix
\additionalappendixfalse

\theoremstyle{plain}
\newtheorem{theorem}{Theorem}
\newtheorem{lemma}[theorem]{Lemma}
\newtheorem{proposition}[theorem]{Proposition}
\newtheorem{corollary}[theorem]{Corollary}
\theoremstyle{definition}
\newtheorem{definition}{Definition}
\newtheorem{example}[definition]{Example}
\theoremstyle{remark}

\newcommand{\R}{\mathbb{R}}
\newcommand{\C}{\mathbb{C}}
\newcommand{\CP}{\mathbb{CP}}
\newcommand{\Herm}{\operatorname{Herm}}
\newcommand{\PSD}{\operatorname{PSD}}
\newcommand{\SEP}{\operatorname{SEP}}
\newcommand{\BP}{\operatorname{BP}}
\newcommand{\Tr}{\operatorname{Tr}}
\newcommand{\cone}{\operatorname{cone}}
\newcommand{\conv}{\operatorname{conv}}
\newcommand{\Span}{\operatorname{span}}
\newcommand{\ri}{\operatorname{ri}}
\newcommand{\aff}{\operatorname{aff}}
\newcommand{\Int}{\operatorname{int}}

\newcommand{\rank}{\operatorname{rank}}
\newcommand{\id}{\operatorname{id}}

\newcommand{\kmin}{K_{\min}}
\newcommand{\kmax}{K_{\max}}

\newcommand{\ip}[2]{\left\langle#1,#2\right\rangle}
\newcommand{\norm}[1]{\left\lVert#1\right\rVert}

\newcommand{\ones}{\mathbf{1}}

\newcommand{\setupappendix}{%
  \appendix
  \setcounter{secnumdepth}{2}%
  \numberwithin{equation}{section}%
  \numberwithin{theorem}{section}%
  \numberwithin{definition}{section}%
  \numberwithin{figure}{section}%
  \numberwithin{table}{section}%
  \renewcommand{\theequation}{\thesection\arabic{equation}}%
  \renewcommand{\thefigure}{\thesection\arabic{figure}}%
  \renewcommand{\thetable}{\thesection\arabic{table}}%
  \renewcommand{\theHequation}{app.\thesection.\arabic{equation}}%
  \renewcommand{\theHtheorem}{app.\thesection.\arabic{theorem}}%
  \renewcommand{\theHdefinition}{app.\thesection.\arabic{definition}}%
  \renewcommand{\theHfigure}{app.\thesection.\arabic{figure}}%
  \renewcommand{\theHtable}{app.\thesection.\arabic{table}}%
}

\newcommand{\ObservableName}{intersubjective observable}
\newcommand{\ObservablePlural}{\ObservableName{}s}
\newcommand{\PrimitiveObservableName}{primitive \ObservableName}
\newcommand{\PrimitiveObservablePlural}{\PrimitiveObservableName{}s}
\newcommand{\PrimitiveObservableAbbr}{PIO}
\newcommand{\PrimitiveObservableAbbrPlural}{\PrimitiveObservableAbbr{}s}
\newcommand{\ObsEntropyName}{\PrimitiveObservableAbbr{} entropy}
\newcommand{\ObsEntropySymbol}{S_{\mathrm{\PrimitiveObservableAbbr}}}
\newcommand{\ObsMeasurementSet}{\mathfrak M_{\mathrm{\PrimitiveObservableAbbr}}}
\newcommand{\PIOEffectSet}{\mathcal E_{\mathrm{\PrimitiveObservableAbbr}}}
\newcommand{\ExtremeEffectSet}{\mathcal E_{\mathrm{ray}}}
\newcommand{\PrimitiveMeasurementName}{primitive measurement}
\newcommand{\PrimitiveMeasurementAbbr}{PM}
\newcommand{\PrimitiveMeasurementAbbrPlural}{\PrimitiveMeasurementAbbr{}s}
\newcommand{\PMMeasurementSet}{\mathfrak M_{\mathrm{\PrimitiveMeasurementAbbr}}}
\newcommand{\PMEntropyName}{\PrimitiveMeasurementAbbr{} entropy}
\newcommand{\PMEntropySymbol}{S_{\mathrm{\PrimitiveMeasurementAbbr}}}
\newcommand{\ReferenceStateName}{universal zero-information state}
\newcommand{\ReferenceStateShort}{UZI}
\newcommand{\ReferenceStateAbbr}{\ReferenceStateShort{} state}
\newcommand{\DistinguishingMeasurementName}{maximum distinguishing measurement}
\newcommand{\DistinguishingMeasurementAbbr}{MDM}

\newcommand{\papertitle}{Entropic Derivations of Composition Rule, Spectrality, and Quantum Theory from Intersubjective Observables}
\newcommand{\paperauthors}{Hayato Arai$^{1}$, Koki Ono$^{2}$, and Shun Umekawa$^{3}$}
\newcommand{\paperaffiliations}{%
  $^{1}$Communication Science Laboratories, NTT, Inc., 3-1 Morinosato Wakamiya, Atsugi, Kanagawa 243-0198, Japan\\
  $^{2}$Department of Basic Science, The University of Tokyo, 3-8-1 Komaba, Meguro-ku, Tokyo 153-8902, Japan\\
  $^{3}$Department of Physics, The University of Tokyo, 5-1-5 Kashiwanoha, Kashiwa, Chiba 277-8574, Japan}
\newcommand{\paperemails}{%
  E-mail (H.A.): \href{mailto:h.arai6626@gmail.com}{h.arai6626@gmail.com}, \href{mailto:haya.arai@ntt.com}{haya.arai@ntt.com}\\
  E-mail (K.O.): \href{mailto:ono-koki667@g.ecc.u-tokyo.ac.jp}{ono-koki667@g.ecc.u-tokyo.ac.jp}\quad
  E-mail (S.U.): \href{mailto:umeshun2003@g.ecc.u-tokyo.ac.jp}{umeshun2003@g.ecc.u-tokyo.ac.jp}}
\hypersetup{pdftitle={\papertitle},pdfauthor={Hayato Arai, Koki Ono, Shun Umekawa}}

\newcommand{\printfrontmatter}{%
  \begin{center}
    {\LARGE\bfseries \papertitle\par}
    \vspace{0.65em}
    {\large \paperauthors\par}
    \vspace{0.35em}
    {\small \paperaffiliations\par
    \paperemails\par}
  \end{center}%
}

\begin{document}
\twocolumn[{%
  \printfrontmatter
  \vspace{0.35em}
  \noindent\textbf{Abstract}\par

A central challenge in quantum foundations is to identify the physical principles that single out quantum theory among general probabilistic theories.
Here we derive its fundamental structures from a hierarchy of entropic conditions.
(i) Maximizing the attainable entropy over locally tomographic composites of quantum systems selects the standard quantum composition rule up to local transposition.
(ii) Entropic consistency between preparation and observation characterizes a generalized form of spectrality and, when zero entropy certifies purity, yields strong spectrality.
(iii) The structures in (i) and (ii) are recovered at zeroth/first and second orders of entropic regularity, respectively, under capacity saturation, while third-order regularity further determines a Euclidean Jordan-algebraic structure.
Requiring capacity saturation and third-order regularity for a locally tomographic self-composite characterizes the probabilistic structure of complex quantum theory allowing for superselection rules.
The key to these results is a new definition of entropy based on maximally refined physical observables characterized by intersubjectivity rather than on general measurements.

  \par\vspace{1.2em}
}]

\section{Introduction}
The framework of general probabilistic theories (GPTs) generalizes classical and quantum theories on the basis of minimal requirements of operational consistency\cite{Barrett2007,Plavala2023}.
A central aim of GPT research is to identify the physical principles that single out classical and quantum theories from the multitude of mathematically consistent alternatives\cite{Hardy2001,DakicBrukner2011,MasanesMuller2011,ChiribellaDArianoPerinotti2011,MasanesEtAl2013,BarnumUdudecWetering2023,Nakahira2026,DmelloEtAl2026}.
Three fundamental questions have emerged in pursuing this aim.
First, under local tomography, the composition rule is unique for classical systems but not for quantum systems\cite{Barker,AubrunEtAl2021,DeLaTorre2012,AraiHayashi2023}.
What singles out the standard quantum composition rule?
Second, in classical and quantum theories, the spectrum of a state provides a common basis for defining entropy through state preparation and measurement.
In general GPTs, however, states need not admit spectral decompositions, and preparation-based and measurement-based entropies can differ\cite{BarnumEtAl2010,ShortWehner2010,KimuraNuidaImai2010,KimuraIshiguroFukui2016}.
These difficulties have thermodynamic consequences, including possible violations of the second law of thermodynamics\cite{KrummEtAl2017,MinagawaAraiBuscemi2022,OnoUmekawaTajima2026}.
Can spectrality be recovered from entropic consistency between preparation and measurement?
Third, classical theory is characterized by each of the following simple conditions: universal broadcasting, no entanglement and no measurement incompatibility\cite{AubrunEtAl2021,Plavala2016,BarnumEtAl2007}.
The corresponding non-classical features, however, are not exclusive to quantum theory.
What more discriminating operational principles can single out quantum theory itself?

Given the central role of entropy in both information theory and thermodynamics, entropic principles have long been considered a particularly promising route to uncovering the structure of quantum theory.
Strong subadditivity and the Holevo bound for measurement entropy imply information causality\cite{BarnumEtAl2010,BarnumEtAl2012Addendum}.
Under restrictive assumptions on state spaces, more specific characterizations have been obtained: equality of measurement and mixing entropies singles out classical theories among polytopic theories\cite{BarnumEtAl2010}, the existence of a thermodynamic entropy of mixing singles out the classical trit and the disk model among regular polygon theories\cite{Takakura2019}, and strict and monotone Bregman divergences characterize Euclidean balls among rank-two state spaces\cite{Harremoes2018}.
Conversely, agreement between spectral and measurement entropies has been derived from strong spectrality, projectivity and symmetry of transition probabilities\cite{BarnumEtAl2015}.
Pure-state transitivity guarantees that measurement entropy vanishes on pure states\cite{KimuraNuidaImai2010} and is maximized at the unique invariant state, although the conditions for its maximum to equal the logarithm of the information capacity were raised as an open question\cite{ChiribellaScandolo2015}.
A uniformity condition inspired by the maximally mixed quantum state has also been shown to determine information storability\cite{HeinosaariLeppajarvi,EncodingDecoding}, an information-theoretic quantity closely related to the geometry of state spaces\cite{MatsumotoKimura}.
Despite these developments, a unified entropic characterization of the fundamental structures of quantum theory remains lacking.

Here we show that defining entropy through physical observables provides a unified approach to these three questions.
Previous approaches rely on measurements to quantify information or define perfect distinguishability.
Physical observables play a central role in the formulation of physical laws, yet they constitute a special class of operationally allowed measurements.
In quantum theory, physical observables are represented by projection-valued measures (PVMs), which form a subclass of positive operator-valued measures (POVMs).
This distinction has not been fully exploited in addressing these questions.
Intersubjectivity requires agreement between the outcomes of two observers jointly performing the same measurement\cite{Ozawa2025,CandeloroDebarbaBinder2026}.
An operational characterization of physical observables has recently been established through this concept: a POVM is a PVM if and only if intersubjectivity is preserved under arbitrary deterministic coarse-graining\cite{Intersubjectivity}.
We refer to such measurements in GPTs as \ObservablePlural, and those admitting no nontrivial refinement within this class as \PrimitiveObservablePlural{} (\PrimitiveObservableAbbrPlural).
Conventional measurement entropy is defined in terms of \PrimitiveMeasurementName{}s (\PrimitiveMeasurementAbbrPlural), which admit no refinement other than splitting their effects into proportional effects\cite{BarnumEtAl2010,ShortWehner2010,KimuraNuidaImai2010,KimuraIshiguroFukui2016}.
We refer to this entropy as \PMEntropyName.
In quantum theory, \PrimitiveObservableAbbrPlural{} are rank-one PVMs, whereas \PrimitiveMeasurementAbbrPlural{} are rank-one POVMs.
By replacing \PrimitiveMeasurementAbbrPlural{} with \PrimitiveObservableAbbrPlural{} in the definition of \PMEntropyName, we introduce \ObsEntropyName{} $\ObsEntropySymbol(\rho)$, defined as the infimum of the Shannon entropy of outcome distributions over \PrimitiveObservableAbbrPlural.
In finite-dimensional GPTs with the no-restriction hypothesis, it recovers classical and quantum entropies, vanishes for pure states and satisfies $\ObsEntropySymbol(\rho)\leq\log_2 N$, where the information capacity $N$ is the maximum number of perfectly distinguishable states\cite{MasanesMuller2011}.

We first revisit the uniformity condition by replacing normalized \PrimitiveMeasurementAbbr{} effects with \PrimitiveObservableAbbr{} effects.
A state $\omega$ assigning equal probabilities to all \PrimitiveObservableAbbr{} effects is called a \ReferenceStateName{} (\ReferenceStateAbbr).
In such a state, the outcome of a binary test of a randomly selected \PrimitiveObservableAbbr{} effect reveals no information about which effect was selected.
We show that this condition is equivalent to attaining the entropy bound, $\ObsEntropySymbol(\omega)=\log_2 N$.
For two quantum systems, all admissible composites have the same information capacity $N$, but not all admit a \ReferenceStateAbbr.
Fixing the product of the local maximally mixed states $\omega_A\otimes\omega_B$, we find that
\begin{equation}
  \max_K \ObsEntropySymbol^{K}(\omega_A\otimes\omega_B)=\log_2 N,
  \label{eq:intro-composition}
\end{equation}
where only the standard quantum composition rule and its locally isomorphic counterpart maximize the entropy over $K$.
By contrast, even a non-quantum composite of two quantum systems satisfies the uniformity condition for normalized \PrimitiveMeasurementAbbr{} effects and attains the same maximum \PMEntropyName.
Unlike \PMEntropyName, \ObsEntropyName{} thus allows the maximum-entropy principle to select the composition rule itself.

The \ReferenceStateAbbr{} also provides a natural reference for reconsidering the agreement between entropies.
Rather than comparing measurement and mixing entropies, we compare the information required for state preparation with that accessible through \PrimitiveObservableAbbrPlural.
The preparation-side quantity is given by the reverse-test relative entropy $R(\rho\|\omega)$\cite{Matsumoto2010}.
On the observation side, the uniformity of a \ReferenceStateAbbr{} gives $\log_2 N-\ObsEntropySymbol(\rho)$ as the supremum of the relative entropy accessible through \PrimitiveObservableAbbrPlural.
We characterize the theories satisfying entropic consistency between preparation and observation,
\begin{equation}
  R(\rho\|\omega)=\log_2 N-\ObsEntropySymbol(\rho)
  \label{eq:intro-consistency}
\end{equation}
for every state $\rho$.
This consistency is equivalent to a generalized form of spectrality: $\omega$ is a \ReferenceStateAbbr, and every state admits a decomposition into $N$ perfectly distinguishable states whose uniform mixture is $\omega$.
If we additionally assume faithfulness, i.e., that zero \ObsEntropyName{} implies purity, we obtain strong spectrality\cite{BarnumHilgert2020,BarnumEtAl2015}: every state admits a decomposition into perfectly distinguishable pure states, and the nonzero coefficients of any such decomposition are unique up to permutation.
These coefficients play the role of the eigenvalues of a density operator in quantum theory.

The two results obtained above from entropy maximization and entropic consistency can in fact be unified within a single hierarchy of entropic regularity.
Extending this hierarchy to higher orders leads to a characterization of quantum theory itself.
Information-theoretic and thermodynamic approaches to recovering spectral and geometric structures have been investigated using sufficiency of information divergences and thermodynamic postulates\cite{Harremoes2017,KrummEtAl2017}.
In quantum information geometry, local expansions of entropic quantities are widely used to relate information-theoretic properties of quantum states, such as their distinguishability, to the geometry of quantum state spaces\cite{Petz1994,LesniewskiRuskai1999}.
Inspired by this approach, we investigate the regularity of \ObsEntropyName{} around a \ReferenceStateAbbr.
At zeroth order, capacity saturation of \ObsEntropyName, $\ObsEntropySymbol(\omega)=\log_2 N$, automatically guarantees first-order regularity and yields our first result on the characterization of quantum composition up to local transposition.
At second order, the existence of a Taylor expansion around the \ReferenceStateAbbr{} guarantees both entropic consistency and faithfulness, thereby recovering our second result on spectrality.
Moreover, its quadratic term determines a self-dualizing inner product.
This hierarchy not only unifies the preceding two results but also determines richer structures.
At third order, the cubic term, together with this inner product, determines a Jordan product and characterizes probabilistic theories based on Euclidean Jordan algebras (EJAs)\cite{FK}.
EJAs abstract the algebraic structure of quantum observables, and deriving such a structure is a central goal in many axiomatic reconstructions of quantum theory\cite{BarnumHilgert2020,BarnumWilce2014,BarnumGraydonWilce2020,BarnumUdudecWetering2023}.
Requiring capacity saturation and third-order regularity only for a locally tomographic self-composite characterizes the probabilistic models of finite-dimensional complex $C^*$-algebras, that is, the state-and-effect structures of complex quantum theory allowing for superselection rules.
In particular, an irreducible non-classical system satisfying this condition must be a standard complex quantum system.
The resulting hierarchy of entropic conditions and the structures they determine is summarized in Table~\ref{tab:entropic-principles}.
These characterizations fail for \PMEntropyName, even under analyticity at a state attaining the capacity bound.
Although the two entropies coincide for every quantum state, grounding entropy in physical observables rather than general measurements is decisive for our entropic characterization of quantum theory itself.

\begin{table*}[t]
  \centering
  \caption{\textbf{Entropic principles and the structures they determine.}
    All conditions concern PIO entropy, denoted here by $S$.
    The indicated order of regularity is sufficient to guarantee all results within the corresponding group, under capacity saturation and the stated compositional assumptions.
    Capacity saturation itself guarantees first-order regularity, while second-order regularity guarantees both entropic consistency and faithfulness.
    The dashed line distinguishes these weaker global entropic conditions, which yield spectral characterizations without assuming local regularity, from second-order regularity itself.
    For the Taylor expansions, $x\in\ker u$ and $x\to0$, with $B$ and $C$
    symmetric bilinear and trilinear forms, respectively.
    We assume finite-dimensional GPTs with unrestricted effects and, for
    composites, local tomography and all product states and effects.
    $N$ is the information capacity, $D=mn$ for two quantum systems of
    dimensions $m,n$, and $\Gamma$ denotes partial transposition.}
  \label{tab:entropic-principles}
  \begingroup
  \small
  \setlength{\tabcolsep}{4pt}
  \renewcommand{\arraystretch}{1.18}
  \setlength{\dashlinedash}{4pt}
  \setlength{\dashlinegap}{3pt}
  \begin{tabular}{@{}
    >{\raggedright\arraybackslash}p{.125\textwidth}
    >{\raggedright\arraybackslash}p{.350\textwidth}
    c
    >{\raggedright\arraybackslash}p{.335\textwidth}
    >{\raggedright\arraybackslash}p{.095\textwidth}@{}}
    \toprule
    \textbf{Order of regularity} &
    \textbf{Entropic condition} & &
    \textbf{Structure determined} & \textbf{Ref.} \\
    \midrule
    \textbf{0th / 1st} &
    Capacity saturation:\newline
    $\exists\omega\in\Omega:\ S(\omega)=\log_2 N$
    & $\Leftrightarrow$ &
    \textbf{Universal reference state.}\newline
    Existence and uniqueness of the \ReferenceStateAbbr.
    & Eq.~\eqref{eq:capacity-saturation} \\
    \addlinespace[4pt]
    & Capacity saturation for a locally quantum composite:\newline
    $S^K(I_D/D)=\log_2 D$
    & $\Leftrightarrow$ &
    \textbf{Quantum composition.}\newline
    $K=\PSD_D$ or $K=\Gamma(\PSD_D)$.
    & Thm.~\ref{thm:local} \\
    \midrule
    \textbf{2nd} &
    Entropic consistency:\newline
    $\exists\omega\in\Omega$ such that\newline
    $R_K(\rho\|\omega)+S(\rho)=\log_2 N$\newline
    for every $\rho\in\Omega$.
    & $\Leftrightarrow$ &
    \textbf{Spectral structure.}\newline
    \ReferenceStateShort-compatible spectral decompositions with unique spectral coefficients.
    & Thm.~\ref{thm:consistency} \\
    \addlinespace[4pt]
    & Entropic consistency and faithfulness:\newline
    $S(\rho)=0\Rightarrow\rho\text{ is pure}$
    & $\Rightarrow$ &
    \textbf{Pure spectral structure.}\newline
    Strong spectrality and extension to pure \ReferenceStateShort-compatible frames.
    & Thm.~\ref{thm:strong} \\
    \addlinespace[2pt]
    \cdashline{2-5}
    \addlinespace[2pt]
    & Second-order regularity:\newline
    $\begin{aligned}[t]
      S(\omega+x)&=\log_2 N\\
      &\quad+\tfrac12 B(x,x)+o(\norm{x}^2)
    \end{aligned}$
    & $\Rightarrow$ &
    \textbf{Geometric structure.}\newline
    Self-dualizing inner product and orthonormal spectral decompositions;
    entropic consistency and faithfulness follow.
    & Thm.~\ref{thm:hessian} \\
    \midrule
    \textbf{3rd} &
    Third-order regularity:\newline
    $\begin{aligned}[t]
      S(\omega+x)&=\log_2 N\\
      &\quad+\tfrac12 B(x,x)\\
      &\quad+\tfrac16 C(x,x,x)+o(\norm{x}^3)
    \end{aligned}$
    & $\Leftrightarrow$ &
    \textbf{Algebraic structure.}\newline
    Euclidean Jordan algebra with\newline
    $K=\{x\circ x:x\in V\}$, $u=\operatorname{tr}_J$;
    entropy is real analytic around the \ReferenceStateAbbr.
    & Thm.~\ref{thm:eja} \\
    \addlinespace[4pt]
    & Existence of a locally tomographic self-composite $AA$ satisfying
    capacity saturation and third-order regularity.
    & $\Leftrightarrow$ &
    \textbf{Complex quantum structure.}\newline
    $K_A\simeq\bigoplus_s\PSD_{n_s}$,\newline
    $u_A\simeq\sum_s\Tr_s$.
    & Thm.~\ref{thm:complex} \\
    \bottomrule
  \end{tabular}
  \endgroup
\end{table*}

\section{Results}
\subsection{Entropy of \ObservablePlural}\label{sec:entropy}
We consider finite-dimensional GPTs described by a triple $(V,K,u)$, where $V$ is a real vector space, $K\subseteq V$ is a closed, pointed and generating convex cone, and $u$ is a unit effect belonging to the interior of the dual cone $E=K^*$.
Throughout this work, we assume the no-restriction hypothesis, under which the state space and the set of effects are given by
\begin{align*}
  \Omega&=\{\rho\in K:u(\rho)=1\},\\
  [0,u]_E&=\{e\in E:u-e\in E\}.
\end{align*}
A measurement is a finite collection $M=(e_i)_{i=1}^r$ of nonzero effects satisfying $\sum_i e_i=u$, and its outcome distribution on a state $\rho$ is denoted by $M(\rho)=(e_i(\rho))_{i=1}^r$.
A deterministic coarse-graining of $M$ is obtained by partitioning its outcomes and summing the effects within each block of the partition.
Conversely, $M$ is a refinement of the resulting measurement, and the refinement is nontrivial if it increases the number of outcomes.
A more detailed formulation of finite-dimensional GPTs and their measurements is given in Appendix~\ref{app:gpt-framework}.

To distinguish physical observables from general measurements, we introduce the notion of intersubjectivity\cite{Ozawa2025,Intersubjectivity}.
For a measurement $M=(e_i)_{i=1}^r$, a joint measurement of $M$ with itself is a measurement $G=(g_{ij})_{i,j=1}^r$, allowing zero effects, whose two marginal measurements coincide with $M$, i.e.,
\[
  \begin{aligned}
    \sum_{j=1}^r g_{ij}&=e_i\quad(i=1,\ldots,r),\\
    \sum_{i=1}^r g_{ij}&=e_j\quad(j=1,\ldots,r).
  \end{aligned}
\]
A measurement $M$ is intersubjective if every such joint measurement satisfies $g_{ij}=0$ for $i\ne j$, ensuring that the two observers always obtain the same outcome.
In Ref.~\citenum{Intersubjectivity}, a measurement is called completely intersubjective (CIS) if all its deterministic coarse-grainings are intersubjective.
Following the operational characterization of physical observables in that work, we refer to such a measurement as an \ObservableName.
A \PrimitiveObservableName{} (\PrimitiveObservableAbbr) is an \ObservableName{} that admits no nontrivial refinement within this class.
We denote the set of \PrimitiveObservableAbbrPlural{} by $\ObsMeasurementSet$ and the set of all their individual effects by $\PIOEffectSet$.
An order-theoretic characterization of intersubjectivity and its preservation under coarse-graining is given in Appendix~\ref{app:intersubjectivity}.

A measurement $M=(e_i)_{i=1}^r$ is called a \DistinguishingMeasurementName{} (\DistinguishingMeasurementAbbr) if there exists a family of states $(\sigma_j)_{j=1}^r$ satisfying
\[
  e_i(\sigma_j)=\delta_{ij}.
\]
Every \ObservableName{} is an \DistinguishingMeasurementAbbr\cite{Intersubjectivity}.
Let $N$ denote the information capacity of the GPT, defined as the maximum cardinality of a perfectly distinguishable family of states.
It follows that every \ObservableName{} has at most $N$ outcomes.
Hence, successive nontrivial refinements within this class terminate after finitely many steps at a \PrimitiveObservableAbbr.
Since the trivial single-outcome measurement $(u)$ is an \ObservableName, $\ObsMeasurementSet$ is nonempty.

We define \ObsEntropyName{} as
\begin{equation}\label{eq:pio-entropy}
  \ObsEntropySymbol(\rho)
  =\inf_{M\in\ObsMeasurementSet}H(M(\rho)),
\end{equation}
where $H(a)=-\sum_i a_i\log_2 a_i$ is the Shannon entropy (with $0\log_2 0=0$).
For comparison, conventional measurement entropy \cite{BarnumEtAl2010,ShortWehner2010,KimuraNuidaImai2010,KimuraIshiguroFukui2016} is defined by
\begin{equation}\label{eq:pm-entropy}
  \PMEntropySymbol(\rho)
  =\inf_{M\in\PMMeasurementSet}H(M(\rho)),
\end{equation}
where $\PMMeasurementSet$ denotes the set of \PrimitiveMeasurementName{}s (\PrimitiveMeasurementAbbrPlural).
Here, a \PrimitiveMeasurementAbbr{} is a measurement that admits no refinement other than splitting its effects into proportional effects, or equivalently, a measurement whose effects all lie on extreme rays of $E$.
Such measurements are also known as fine-grained measurements\cite{ShortWehner2010} or indecomposable measurements\cite{KimuraNuidaImai2010}.
The two entropies, \PMEntropyName{} and \ObsEntropyName, differ only in the underlying class of measurements.
In quantum theory, for example, \PrimitiveObservableAbbrPlural{} are rank-one PVMs, whereas \PrimitiveMeasurementAbbrPlural{} are rank-one POVMs.

\ObsEntropyName{} is concave and continuous and satisfies
\begin{equation}\label{eq:pio-entropy-bound}
  0\leq\ObsEntropySymbol(\rho)\leq\log_2 N,
\end{equation}
with $\ObsEntropySymbol(\varphi)=0$ for every pure state $\varphi$ (an extreme point of $\Omega$).
In contrast, \PMEntropyName{} can be strictly positive even for pure states\cite{BarnumEtAl2010}.
Both \ObsEntropyName{} and \PMEntropyName{} reduce to Shannon entropy in classical theory and von Neumann entropy in quantum theory.
In general GPTs, however, the distinction between their underlying measurement classes leads to substantially different structural consequences, as we demonstrate below.
The proofs of these basic entropy properties are given in Appendix~\ref{app:entropy-properties}.

\subsection{Quantum composition rule from entropy maximization}\label{sec:composition}
A central role in our entropic characterizations is played by a state at which \ObsEntropyName{} attains its capacity bound $\log_2 N$.
The existence of such a state provides a criterion for selecting the composition rule, while the state itself serves as a reference for characterizing spectrality and the geometry and algebra of a theory.
To elucidate the operational meaning of this condition, we first consider the notion of information erasure.
Uniformly randomizing the outcome labels of any measurement yields a uniform outcome distribution independently of the prepared state.
Thus, information about the state can always be erased by randomization on the measurement side.
This is an extreme case of information degradation by classical post-processing in the sense of Blackwell\cite{Blackwell}.

Conversely, can information about the effect being tested be erased by preparing a suitable state?
While quantum measurement discrimination seeks a probe state that reveals the identity of an unknown measurement\cite{SedlakZiman}, we seek a state that erases information about the effect being tested.
We formulate this question in terms of \PrimitiveObservableAbbr{} effects.
Let $X$ label a randomly selected \PrimitiveObservableAbbr{} effect $e_X\in\PIOEffectSet$, and let $Y\in\{0,1\}$ be the outcome of the binary test with effects $(e_X,u-e_X)$ (allowing a zero effect), with $Y=1$ corresponding to $e_X$.
We call a state $\omega$ a \ReferenceStateName{} (\ReferenceStateAbbr) if the mutual information $I(X:Y)=0$ for every finitely supported distribution of $X$, or equivalently, if there exists a constant $c$ such that
\begin{equation}\label{eq:uzi-state-definition}
  e(\omega)=c\qquad(\forall {e}\in\PIOEffectSet).
\end{equation}
It follows immediately from this definition that, whenever a \ReferenceStateAbbr{} exists, all \PrimitiveObservableAbbrPlural{} have the same number of outcomes, namely $1/c$.

We show that a state $\omega$ is a \ReferenceStateAbbr{} if and only if
\begin{equation}\label{eq:capacity-saturation}
  \ObsEntropySymbol(\omega)=\log_2 N.
\end{equation}
Whenever a \ReferenceStateAbbr{} exists, it is unique, belongs to the relative interior of $\Omega$, and satisfies $e(\omega)=1/N$ for every $e\in\PIOEffectSet$.
Consequently, this common number of outcomes equals the information capacity $N$ (see Appendix~\ref{app:capacity-saturation}).

Throughout this work, we assume local tomography for composite systems, meaning that the state of a composite system is uniquely determined by the joint statistics of local measurements\cite{Barrett2007,MasanesMuller2011,ChiribellaDArianoPerinotti2011}.
Under this assumption, the vector space of a composite system is given by the tensor product of the local vector spaces, but its state cone is not necessarily uniquely determined.
In particular, even when both local systems are quantum, there exist infinitely many admissible composition rules other than the standard quantum composition rule\cite{AubrunEtAl2021,DeLaTorre2012,YoshidaAraiHayashi2020,AraiHayashi2023}.
Specifically, for two quantum systems of Hilbert space dimensions $m$ and $n$, the composite vector space is $V=\Herm(D)$, where $D=mn$ and $\Herm(D)$ denotes the real vector space of $D\times D$ Hermitian matrices, and the unit effect is $u(X)=\Tr X$.
Identifying the dual space with $V$ through the Hilbert--Schmidt inner product, we denote by $\PSD_d$ the cone of positive semidefinite $d\times d$ matrices and define the separable cone and the block-positive cone, respectively, by
\[
  \begin{aligned}
    \SEP&=\cone\{A\otimes B:A\in\PSD_m,\ B\in\PSD_n\},\\
    \BP&=\SEP^*.
  \end{aligned}
\]
A closed convex cone $K$ is an admissible composition cone of these two quantum systems if and only if
\begin{equation}\label{eq:admissible-composition}
  \SEP\subseteq K\subseteq\BP.
\end{equation}
We investigate whether the quantum composition rule $K=\PSD_D$ can be singled out among these admissible composition rules by an entropic principle, without assuming self-duality or invariance under local unitary transformations.
The general framework for GPT composites and its specialization to locally quantum systems are detailed in Appendices~\ref{app:gpt-composites} and~\ref{app:local-quantum-setting}.

Every admissible composite has information capacity $N=D=mn$\cite{Yoshida2021} (see Appendix~\ref{app:local-quantum-setting}).
Thus, information capacity itself cannot distinguish the quantum composition rule from other admissible composition rules.
In contrast, whether \ObsEntropyName{} attains this common capacity bound depends on the composition rule.

\begin{theorem}[Quantum composition from entropy maximization]\label{thm:local}
Let $K$ be an admissible composition cone of two quantum systems, and let $\Omega_K=\{\rho\in K:\Tr\rho=1\}$.
The following conditions are equivalent:
\begin{enumerate}[label=(\roman*)]
  \item $\displaystyle\max_{\rho\in\Omega_K}\ObsEntropySymbol^K(\rho)=\log_2 D$;
  \item $\ObsEntropySymbol^K(I_D/D)=\log_2 D$;
  \item $K=\PSD_D$ or $K=\Gamma(\PSD_D)$.
\end{enumerate}
Here, $\ObsEntropySymbol^K$ denotes \ObsEntropyName{} in the model specified by $K$, $I_D$ is the identity matrix, and $\Gamma$ denotes partial transposition on the second subsystem.
Moreover, for every admissible cone other than these two,
\begin{equation}\label{eq:composition-gap}
  \max_{\rho\in\Omega_K}\ObsEntropySymbol^K(\rho)
  \leq\log_2(D-1).
\end{equation}
\end{theorem}

The proof of Theorem~\ref{thm:local} is given in Appendix~\ref{app:composition-classification}.
When \ObsEntropyName{} is maximized jointly over all admissible composition cones and all states allowed by each cone, the only maximizing cones are $\PSD_D$ and $\Gamma(\PSD_D)$, with the unique maximizing state being $I_D/D$ in both cases.
These two cones are related by local transposition, which preserves the state--effect pairing when applied to both states and effects.
Thus, the maximum-entropy principle selects not only a state within a given theory but also the composition rule itself.
Moreover, the entropy gap is strictly positive and uniform over all other admissible composition cones at fixed local dimensions.

This characterization fails for \PMEntropyName.
Consider the maximal tensor product $K=\BP$, whose effect cone is $\SEP$.
For this non-quantum composite, we show that
\begin{equation}\label{eq:pm-composition-counterexample}
  \begin{aligned}
    \PMEntropySymbol^{\BP}(I_D/D)
      &=\max_{\rho\in\Omega_{\BP}}\PMEntropySymbol^{\BP}(\rho)\\
      &=\log_2 D.
  \end{aligned}
\end{equation}
(see Appendix~\ref{app:composition-pm}).
Thus, unlike \PMEntropyName, \ObsEntropyName{} singles out the quantum composition rule through capacity saturation.
This demonstrates the importance of defining entropy through physical observables rather than general measurements.

\subsection{Spectrality from entropic consistency}\label{sec:consistency}
We revisit the question of whether spectrality can be recovered from entropic consistency between state preparation and measurement by reformulating the consistency condition in terms of relative entropy with respect to a common reference state.
On the preparation side, we adopt the notion of reverse tests, while on the observation side, we replace general measurements with \PrimitiveObservablePlural.
As we show below, the \ReferenceStateAbbr{} plays a central role in connecting these quantities.

To quantify the information required for state preparation, we consider two states $\rho,\tau\in\Omega$ prepared from a common finite collection of states $(\sigma_i)$ with classical probability distributions $a$ and $c$, respectively.
Following the notion of reverse tests in quantum theory\cite{Matsumoto2010}, we define the reverse-test relative entropy as
\begin{equation}\label{eq:reverse-test}
  R_K(\rho\|\tau)
  =\inf_{\substack{\rho=\sum_i a_i\sigma_i\\
                    \tau=\sum_i c_i\sigma_i}}
       D_{\rm cl}(a\|c),
\end{equation}
where $D_{\rm cl}$ denotes the classical relative entropy and the infimum is taken over all finite collections of states and all pairs of probability distributions satisfying the above constraints.
This quantity represents the minimum classical relative entropy required to prepare the two states from a common collection of states.

On the observation side, whenever a \ReferenceStateAbbr{} $\omega$ exists, every \PrimitiveObservableAbbr{} gives the uniform distribution on $\omega$.
This uniformity determines the supremum of the relative entropy over \PrimitiveObservableAbbrPlural, while the classical data-processing inequality bounds it by the reverse-test relative entropy, i.e.,
\begin{equation}\label{eq:preparation-observation-bound}
  \begin{aligned}
    &\sup_{M\in\ObsMeasurementSet}D_{\rm cl}(M(\rho)\|M(\omega))\\
    &\qquad=\log_2 N-\ObsEntropySymbol(\rho)\\
    &\qquad\leq R_K(\rho\|\omega).
  \end{aligned}
\end{equation}
Equality in this inequality corresponds to agreement between the preparation-side entropy $\log_2 N-R_K(\rho\|\omega)$ and the observation-side entropy $\ObsEntropySymbol(\rho)$.
In quantum theory, with the maximally mixed state as the reference state, both quantities coincide with the von Neumann entropy.
We thus formulate entropic consistency between preparation and observation as the existence of a reference state $\omega\in\Omega$ satisfying
\[
  R_K(\rho\|\omega)+\ObsEntropySymbol(\rho)=\log_2 N
  \qquad(\forall\rho\in\Omega),
\]
without assuming a priori that $\omega$ is a \ReferenceStateAbbr.

\begin{theorem}[Entropic consistency and spectrality]\label{thm:consistency}
The following conditions are equivalent:
\begin{enumerate}[label=(\roman*)]
  \item There exists a state $\omega\in\Omega$ such that
    \begin{equation}\label{eq:entropic-consistency}
      R_K(\rho\|\omega)+\ObsEntropySymbol(\rho)=\log_2 N
    \end{equation}
    for every $\rho\in\Omega$.
  \item There exists a \ReferenceStateAbbr{} $\omega$ such that every state $\rho\in\Omega$ admits a decomposition
    \begin{equation}\label{eq:consistent-decomposition}
      \rho=\sum_{i=1}^{N}\lambda_i\sigma_i,
      \qquad
      \omega=\frac{1}{N}\sum_{i=1}^{N}\sigma_i,
    \end{equation}
    where $(\sigma_i)_{i=1}^{N}$ are perfectly distinguishable states and $\lambda=(\lambda_i)_{i=1}^{N}$ is a probability distribution.
\end{enumerate}
Under either condition, the reference states in (i) and (ii) coincide, and the coefficients $\lambda(\rho)$, arranged in decreasing order, are independent of the choice of such a decomposition.
Furthermore, both entropies are determined by these coefficients, i.e.,
\begin{equation}\label{eq:entropy-agreement}
  \ObsEntropySymbol(\rho)=\PMEntropySymbol(\rho)=H(\lambda(\rho)).
\end{equation}
\end{theorem}

The proof of Theorem~\ref{thm:consistency} is given in Appendix~\ref{app:consistent-spectra}.
Thus, entropic consistency between preparation and observation recovers a common spectral structure underlying their entropies, although the states constituting the decomposition need not be pure.
Moreover, \PMEntropyName{} also coincides with the Shannon entropy of the resulting spectrum.

To recover spectrality in its conventional sense, we additionally require that \ObsEntropyName{} faithfully detects the mixedness of a state, namely,
\begin{equation}\label{eq:entropy-faithfulness}
  \ObsEntropySymbol(\rho)=0
  \quad\Longrightarrow\quad\rho\text{ is pure}.
\end{equation}
Under entropic consistency, faithfulness is equivalent to the existence of a pure-state decomposition of the form in condition~(ii) of Theorem~\ref{thm:consistency} for every state.
We refer to an $N$-tuple of perfectly distinguishable pure states whose uniform mixture is the \ReferenceStateAbbr{} $\omega$ as a pure \ReferenceStateShort-compatible frame.

\begin{theorem}[Strong spectrality and frame extension]\label{thm:strong}
Entropic consistency together with faithfulness implies that every finite set of pairwise perfectly distinguishable pure states can be extended to a pure \ReferenceStateShort-compatible frame and hence can be perfectly distinguished by a single measurement.
Furthermore, the theory satisfies strong spectrality: every state admits a perfectly distinguishable pure-state decomposition, and the nonzero coefficients of any such decomposition are unique up to permutation.
\end{theorem}

The proof of Theorem~\ref{thm:strong} and the characterization of faithfulness under entropic consistency are given in Appendix~\ref{app:strong-spectrality}.

Entropic consistency alone does not guarantee that every state admits a perfectly distinguishable pure-state decomposition, as demonstrated by the square-bit model.
Strong spectrality allows us to define information measures and majorization relations in terms of the spectra of states, and provides a basis for developing thermodynamics in GPTs\cite{BarnumEtAl2015,KrummEtAl2017,Microcanonical}. However, even entropic consistency and faithfulness together are insufficient to recover quantum theory or even a more general algebraic structure underlying classical and quantum theories.
Indeed, GPTs with strictly convex non-Euclidean norm balls as their state spaces satisfy both conditions (see Appendix~\ref{app:consistency-examples}).
For a related characterization of rank-two state spaces using monotonicity of Bregman divergences, see Ref.~\citenum{Harremoes2018}.
We therefore investigate further entropic conditions that determine the geometry and algebra of a theory.

\subsection{Quantum theory from entropic regularity}\label{sec:regularity}
In quantum information geometry, local expansions of entropic quantities provide a systematic way to extract geometric structures, such as metrics that quantify state distinguishability and dual affine connections, from information-theoretic properties of quantum states\cite{Petz1994,LesniewskiRuskai1999,AmariNagaoka2000}.
Such expansions can also encode the algebraic structure of quantum theory. To illustrate this, consider von Neumann entropy, which is smooth to all orders around the maximally mixed state.
For a traceless Hermitian matrix $X$, the Taylor expansion of von Neumann entropy around $I_d/d$ is given by
\begin{equation}
  \begin{aligned}
    S_{\mathrm{vN}}(I_d/d+X)
      &=\log_2 d-\frac{d}{2\ln 2}\Tr(X^2)\\
      &\quad+\frac{d^2}{6\ln 2}\Tr(X^3)
      +O(\norm{X}^4).
  \end{aligned}
\end{equation}
The zeroth-order term equals the logarithm of the information capacity, while the first-order term vanishes at the maximally mixed state.
The second-order term reflects the Hilbert--Schmidt inner product, and the third-order term, together with this inner product and the identity, determines the Jordan product.

This suggests that different structures of a physical theory may be characterized by different orders of entropic regularity.
Indeed, our characterization of the quantum composition rule relies only on capacity saturation, a zeroth-order condition on \ObsEntropyName{} that automatically guarantees first-order regularity.
We show below that second-order regularity not only implies the entropic consistency and faithfulness conditions introduced in the previous subsection, but also determines the geometry of the theory.
Third-order regularity further determines its Jordan-algebraic structure and, when required together with capacity saturation for a locally tomographic self-composite, characterizes complex quantum theory.
The resulting hierarchy of entropic conditions and the structures they determine is summarized in Table~\ref{tab:entropic-principles}.

To derive the spectral, geometric and algebraic structures of a GPT, we assume that \ObsEntropyName{} attains its capacity bound $\ObsEntropySymbol(\omega)=\log_2 N$ and investigate its regularity around the unique \ReferenceStateAbbr{} $\omega$.

To investigate the regularity of \ObsEntropyName{} around the \ReferenceStateAbbr{} $\omega$, we consider perturbations $\omega+x$ satisfying the normalization condition $u(x)=0$.
We thus define the subspace
\[
  W:=\{x\in V:u(x)=0\}.
\]
Since the \ReferenceStateAbbr{} lies in the relative interior of $\Omega$, every sufficiently small $x\in W$ gives a valid state $\omega+x$.
In fact, the uniformity of all \PrimitiveObservableAbbr{} outcome distributions at the \ReferenceStateAbbr{} yields
\[
  \ObsEntropySymbol(\omega+x)=\log_2 N+O(\norm{x}^2),
\]
as follows from Eq.~\eqref{eq:P2-taylor} below.
Thus, capacity saturation automatically guarantees first-order regularity with a vanishing linear term.

We say that \ObsEntropyName{} satisfies second-order regularity if there exists a symmetric bilinear form $B$ on $W$ such that
\begin{equation}\label{eq:taylor2}
  \ObsEntropySymbol(\omega+x)
  =\log_2 N+\frac12 B(x,x)+o(\norm{x}^2).
\end{equation}
Third-order regularity requires a further expansion,
\begin{equation}\label{eq:taylor3}
  \begin{aligned}
    \ObsEntropySymbol(\omega+x)
      &=\log_2 N+\frac12 B(x,x)\\
      &\quad+\frac16 C(x,x,x)+o(\norm{x}^3),
  \end{aligned}
\end{equation}
where $C$ is a symmetric trilinear form on $W$.
Both conditions require multivariate Taylor expansions as $x\to0$ in $W$, with respect to any fixed norm, but do not require continuous differentiability in a neighbourhood of $\omega$.
In particular, we impose no non-degeneracy condition on $B$.

\noindent\textbf{Geometry from second-order regularity.}
Expanding the Shannon entropy of the outcome distribution of each \PrimitiveObservableAbbr{} around the uniform distribution and taking the infimum over \PrimitiveObservableAbbrPlural, we obtain
\begin{equation}\label{eq:P2-taylor}
  \begin{aligned}
    \ObsEntropySymbol(\omega+x)&=\log_2 N\\
      &\quad-\frac{N}{2\ln 2}\sup_{M=(e_i)\in\ObsMeasurementSet}\sum_{i=1}^N e_i(x)^2\\
      &\quad+O(\norm{x}^3),\qquad x\in W.
  \end{aligned}
\end{equation}
Thus, second-order regularity holds if and only if the supremum appearing in the expansion defines a quadratic form on $W$.
When this condition holds, we show that the same function is a positive-definite quadratic form on $V$, and hence defines a unique inner product characterized by
\begin{equation}\label{eq:entropy-inner-product}
  \ip{x}{x}=\sup_{M=(e_i)\in\ObsMeasurementSet}\sum_{i=1}^N e_i(x)^2.
\end{equation}
As the following theorem shows, this inner product determines both the geometry of the state cone and the spectral structure of the theory.

\begin{theorem}[Geometry and spectrality from second-order regularity]\label{thm:hessian}
Capacity saturation and second-order regularity imply that $K$ is self-dual with respect to the inner product in Eq.~\eqref{eq:entropy-inner-product}{, i.e.,
\[
  K=\{x\in V:\ip{x}{y}\geq0\ \text{for all }y\in K\}.
\]}
Furthermore, every $x\in V$ admits a decomposition
\begin{equation}\label{eq:orthogonal-spectral-decomposition}
  x=\sum_{i=1}^N\lambda_i\varphi_i,
  \qquad\ip{\varphi_i}{\varphi_j}=\delta_{ij},
\end{equation}
where $\lambda_i\in\R$ and $(\varphi_i)_{i=1}^N$ is a pure \ReferenceStateShort-compatible frame.
The spectral coefficients are unique up to permutation.
In particular, entropic consistency, faithfulness and strong spectrality all follow.
\end{theorem}

The proof of Theorem~\ref{thm:hessian}, including the derivation of Eq.~\eqref{eq:P2-taylor}, is given in Appendix~\ref{app:second-order}.
The decomposition of arbitrary vectors in $V$ into an orthonormal pure frame is analogous to the spectral decomposition of Hermitian matrices in quantum theory.
Self-duality, which identifies the state and effect cones through an inner product, is another fundamental structural property of quantum theory and has been derived from symmetry principles in previous studies\cite{MullerUdudec2012,BarnumUdudecWetering2023,Niestegge2024}.
Our second-order regularity condition not only implies the entropic conditions of the previous subsection but also determines a self-dualizing inner product directly from the quadratic term of \ObsEntropyName.

\noindent\textbf{Algebra from third-order regularity.}
Euclidean Jordan algebras provide a common algebraic framework encompassing classical and quantum theories as well as alternatives to them\cite{FK}.
Importantly, EJAs retain mathematical structures that underlie fundamental results in classical and quantum information theory.
For instance, relative entropy and its R\'enyi generalizations can be formulated on EJAs through spectral decompositions, and their role in asymptotic hypothesis testing has been investigated\cite{SonodaAraiHayashi2025}.
Their state spaces have been characterized by geometric and operational conditions\cite{AlfsenShultz1978,BarnumMullerUdudec2014,BarnumHilgert2020,BarnumUdudecWetering2023,Wilce2019}.
Establishing a Jordan-algebraic structure is an important step towards reconstructing complex quantum theory, which can be singled out under suitable additional conditions on composition\cite{HancheOlsen1985,BarnumWilce2014,BarnumGraydonWilce2020,BarnumUdudecWetering2023}.
We show that third-order regularity of \ObsEntropyName{} gives rise to precisely this algebraic structure.

Under second-order regularity, let $\lambda_i(x)$ denote the spectral coefficients of $x\in V$ obtained in Theorem~\ref{thm:hessian}.
Since the uniform mixture of each spectral frame is the \ReferenceStateAbbr, the spectral coefficients of $\omega+x$ are $1/N+\lambda_i(x)$.
For sufficiently small $x\in W$, these coefficients form a probability distribution. Expanding its Shannon entropy around the uniform distribution, we obtain
\begin{equation}\label{eq:P3-taylor}
  \begin{aligned}
    \ObsEntropySymbol(\omega+x)
      &=\log_2 N-\frac{N}{2\ln 2}\ip{x}{x}\\
      &\quad+\frac{N^2}{6\ln 2}\sum_{i=1}^N\lambda_i(x)^3\\
      &\quad+O(\norm{x}^4),\qquad x\in W.
  \end{aligned}
\end{equation}
Thus, third-order regularity holds if and only if the cubic expression appearing in the expansion defines a homogeneous cubic polynomial on $W$.
When this condition holds, we show that the same expression also defines a homogeneous cubic polynomial on $V$ and, together with the inner product, determines a unique commutative bilinear product $\circ$ satisfying
\[
  x\circ x=\sum_{i=1}^N\lambda_i^2\varphi_i
\]
for every spectral decomposition $x=\sum_i\lambda_i\varphi_i$.
In classical theory, this product corresponds to componentwise multiplication, while in quantum theory it corresponds to the symmetrized matrix product $x\circ y=(xy+yx)/2$.
The following theorem establishes that, under capacity saturation, third-order regularity characterizes precisely the probabilistic models associated with Euclidean Jordan algebras.

\begin{theorem}[Jordan structure from third-order regularity]\label{thm:eja}
Capacity saturation and third-order regularity hold if and only if $V$ admits a Euclidean Jordan algebra structure with product $\circ$ and canonical Jordan trace $\operatorname{tr}_J$ satisfying
\[
  K=\{x\circ x:x\in V\},\qquad u=\operatorname{tr}_J.
\]
The product and inner product constructed above coincide with the Jordan product and the trace inner product $\ip{x}{y}=\operatorname{tr}_J(x\circ y)$, respectively.
\end{theorem}

Remarkably, under capacity saturation, regularity up to third order already guarantees that \ObsEntropyName{} is real analytic around the \ReferenceStateAbbr.
The definition of a Euclidean Jordan algebra and the proof of Theorem~\ref{thm:eja} are given in Appendix~\ref{app:third-order}.

This characterization of Jordan structure fails if \ObsEntropyName{} is replaced by \PMEntropyName.
For example, consider the non-Jordan GPT with the trapezoidal state space
\begin{equation}\label{eq:pm-trapezoid}
  \Omega=\{(x,y)\in\R^2:0\leq y\leq1,\ |x|\leq1+y\}.
\end{equation}
This model has information capacity $N=2$, and its \PMEntropyName{} is analytic in a neighbourhood of a capacity-saturating state (see Appendix~\ref{app:regularity-pm}).
Its second-order coefficient, however, is degenerate, whereas capacity saturation and second-order regularity of \ObsEntropyName{} automatically yield a positive-definite inner product.

\noindent\textbf{Complex quantum theory from self-composition.}
Although third-order regularity characterizes Jordan-algebraic theories, it does not yet single out complex quantum theory.
To distinguish complex quantum theory from other Jordan-algebraic theories, we require capacity saturation and third-order regularity for a locally tomographic composite of two copies of a system.
Remarkably, these conditions on the composite alone guarantee that the local system also has a Jordan-algebraic structure.
The multiplicativity of both the vector-space dimension and the information capacity then places strong constraints on the possible Jordan-algebraic structures, leading to the following characterization of complex quantum theory.

\begin{theorem}[Complex quantum theory from entropic regularity]\label{thm:complex}
Let $A$ be a GPT admitting a locally tomographic self-composite $AA$, with all product states and product effects allowed.
If the \ObsEntropyName{} of $AA$ satisfies capacity saturation and third-order regularity, then the local state cone and normalization are order-isomorphic to
\begin{equation}\label{eq:complex-algebra-cone}
  K_A\simeq\bigoplus_s\PSD_{n_s},
  \qquad u_A\simeq\sum_s\Tr_s.
\end{equation}
Conversely, every such system admits a self-composite satisfying these conditions.
\end{theorem}

The resulting models are precisely the static probabilistic models associated with finite-dimensional complex $C^*$-algebras, that is, the state-and-effect structures of complex quantum theory allowing for superselection rules.
In particular, an irreducible non-classical system must be a standard complex quantum system, and Theorem~\ref{thm:local} further determines its composition rule up to local transposition.
The proof of Theorem~\ref{thm:complex} is given in Appendix~\ref{app:quantum}.

\section{Discussion}
We have established that entropy maximization, entropic consistency and entropic regularity can serve as principles for determining the compositional, spectral, geometric and algebraic structures of physical theories.
Deriving structural principles of quantum theory from entropic conditions has long been a subject of interest in general probabilistic theories, yet previous approaches have yielded only limited structural characterizations.
Our results reveal that a key to overcoming these limitations lies in defining entropy through physical observables rather than general measurements.
Remarkably, this distinction leaves the value of entropy in classical and quantum theories unchanged, yet fundamentally changes what can be derived from entropic principles in general probabilistic theories.
Beyond the structural characterizations obtained here, \ObsEntropyName{} may also provide a basis for extending fundamental entropy-based results of classical and quantum information theory and thermodynamics to GPTs.

The equivalences established in this work suggest a further direction for GPT research.
Rather than asking only which physical principles single out quantum theory, we can ask under what physical conditions those principles remain valid.
The hierarchy of entropic conditions identified here allows us to formulate this question through the statistics of physical observables without presupposing the mathematical formalism of quantum theory.
Within the scope of our assumptions, a breakdown of these entropic principles would signal a departure from quantum theory, offering a new perspective on probing its domain of validity.


\paragraph{Acknowledgments}
The authors are grateful to Masanao Ozawa for his pioneering work
on the intersubjectivity of quantum measurements
in Ref.~\cite{Ozawa2025}.
The operational extension of Ozawa's notion of intersubjectivity
established in Ref.~\cite{Intersubjectivity}
was indispensable to the present work.
While the two papers share the same three authors,
H.A.~wishes to give particular recognition to the seminal
contributions of S.U.~and K.O., the co-first authors of the
earlier paper~\cite{Intersubjectivity}, and to emphasize
their foundational significance in the development of
this line of research.
H.A.~was supported by JSPS KAKENHI Grant Nos.~25KJ0043,
26K17031, and 26K21941.
K.O.~was supported by Advanced Basic Science Course, a World-leading Innovative Graduate Study Program, the University of Tokyo.
S.U.~was supported by Forefront Physics and Mathematics Program to Drive Transformation, a World-leading Innovative Graduate Study Program, the University of Tokyo.
The authors used OpenAI's ChatGPT (GPT-6.1 Sol and GPT-6.2 Astra)
to assist with discussions and verification of mathematical proofs
and with drafting and revising the manuscript.
The AI was used under detailed and iterative instructions
specifying the mathematical arguments, logical structure,
and intended presentation.
All AI-assisted outputs, including mathematical arguments
and manuscript text, were thoroughly and independently checked,
revised, and approved by the authors;
the final proofs, scientific claims, and presentation
were determined by the authors.

\bibliographystyle{naturemag}
\bibliography{references}

@article{Barrett2007,
  author = {Barrett, J.},
  title = {Information processing in generalized probabilistic theories},
  journal = {Phys. Rev. A},
  volume = {75},
  pages = {032304},
  year = {2007},
  doi = {10.1103/PhysRevA.75.032304}
}

@article{Plavala2023,
  author = {Pl\'avala, M.},
  title = {General probabilistic theories: An introduction},
  journal = {Phys. Rep.},
  volume = {1033},
  pages = {1--64},
  year = {2023},
  doi = {10.1016/j.physrep.2023.09.001}
}

@misc{Hardy2001,
  author = {Hardy, L.},
  title = {Quantum theory from five reasonable axioms},
  howpublished = {arXiv:quant-ph/0101012},
  year = {2001},
  url = {https://arxiv.org/abs/quant-ph/0101012}
}

@incollection{DakicBrukner2011,
  author = {Daki\'c, B. and Brukner, {\v{C}}.},
  title = {Quantum theory and beyond: Is entanglement special?},
  booktitle = {Deep Beauty: Understanding the Quantum World through Mathematical Innovation},
  editor = {Halvorson, H.},
  publisher = {Cambridge University Press},
  pages = {365--392},
  year = {2011},
  doi = {10.1017/CBO9780511976971.011}
}

@article{MasanesMuller2011,
  author = {Masanes, L. and M\"uller, M. P.},
  title = {A derivation of quantum theory from physical requirements},
  journal = {New J. Phys.},
  volume = {13},
  pages = {063001},
  year = {2011},
  doi = {10.1088/1367-2630/13/6/063001}
}

@article{ChiribellaDArianoPerinotti2011,
  author = {Chiribella, G. and D'Ariano, G. M. and Perinotti, P.},
  title = {Informational derivation of quantum theory},
  journal = {Phys. Rev. A},
  volume = {84},
  pages = {012311},
  year = {2011},
  doi = {10.1103/PhysRevA.84.012311}
}

@article{MasanesEtAl2013,
  author = {Masanes, L. and M\"uller, M. P. and Augusiak, R. and P\'erez-Garc\'ia, D.},
  title = {Existence of an information unit as a postulate of quantum theory},
  journal = {Proc. Natl Acad. Sci. USA},
  volume = {110},
  pages = {16373--16377},
  year = {2013},
  doi = {10.1073/pnas.1304884110}
}

@misc{BarnumUdudecWetering2023,
  title = {Self-duality and {Jordan} structure of quantum theory follow from homogeneity and pure transitivity},
  author = {Howard Barnum and Cozmin Ududec and John van de Wetering},
  year = {2023},
  eprint = {2306.00362},
  archivePrefix = {arXiv},
  primaryClass = {quant-ph},
  url = {https://arxiv.org/abs/2306.00362},
  howpublished = {arXiv:2306.00362}
}

@misc{Nakahira2026,
  title = {Two Operational Principles Single Out Quantum Theory},
  author = {Kenji Nakahira},
  year = {2026},
  eprint = {2605.23217},
  archivePrefix = {arXiv},
  primaryClass = {quant-ph},
  url = {https://arxiv.org/abs/2605.23217},
  howpublished = {arXiv:2605.23217}
}

@misc{DmelloEtAl2026,
  title = {An operational characterization of finite-dimensional quantum theory},
  author = {Lionel J. Dmello and Xiangling Xu and Marc-Olivier Renou and David Gross},
  year = {2026},
  eprint = {2610.03694},
  archivePrefix = {arXiv},
  primaryClass = {quant-ph},
  url = {https://arxiv.org/abs/2610.03694},
  howpublished = {arXiv:2610.03694}
}

@article{Barker,
  author = {Barker, George Phillip},
  title = {Monotone norms and tensor products},
  journal = {Linear and Multilinear Algebra},
  volume = {4},
  number = {3},
  pages = {191--199},
  year = {1976},
  doi = {10.1080/03081087608817150}
}

@article{AubrunEtAl2021,
  author = {Aubrun, Guillaume and Lami, Ludovico and Palazuelos, Carlos and Pl{\'a}vala, Martin},
  title = {Entangleability of cones},
  journal = {Geometric and Functional Analysis},
  year = {2021},
  volume = {31},
  pages = {181--205},
  doi = {10.1007/s00039-021-00565-5}
}

@article{DeLaTorre2012,
  author = {de la Torre, G. and Masanes, L. and Short, A. J. and M\"uller, M. P.},
  title = {Deriving quantum theory from its local structure and reversibility},
  journal = {Phys. Rev. Lett.},
  volume = {109},
  pages = {090403},
  year = {2012},
  doi = {10.1103/PhysRevLett.109.090403}
}

@article{AraiHayashi2023,
  author = {Arai, Hayato and Hayashi, Masahito},
  title = {Pseudo standard entanglement structure cannot be distinguished from standard entanglement structure},
  journal = {New Journal of Physics},
  year = {2023},
  volume = {25},
  pages = {023009},
  doi = {10.1088/1367-2630/acb565}
}

@article{BarnumEtAl2010,
  author = {Barnum, H. and Barrett, J. and Clark, L. O. and Leifer, M. and Spekkens, R. and Stepanik, N. and Wilce, A. and Wilke, R.},
  title = {Entropy and information causality in general probabilistic theories},
  journal = {New J. Phys.},
  volume = {12},
  pages = {033024},
  year = {2010},
  doi = {10.1088/1367-2630/12/3/033024}
}

@article{ShortWehner2010,
  author = {Short, A. J. and Wehner, S.},
  title = {Entropy in general physical theories},
  journal = {New J. Phys.},
  volume = {12},
  pages = {033023},
  year = {2010},
  doi = {10.1088/1367-2630/12/3/033023}
}

@article{KimuraNuidaImai2010,
  author = {Kimura, Gen and Nuida, Koji and Imai, Hideki},
  title = {Distinguishability measures and entropies for general probabilistic theories},
  journal = {Reports on Mathematical Physics},
  year = {2010},
  volume = {66},
  pages = {175--206},
  doi = {10.1016/S0034-4877(10)00025-X}
}

@article{KimuraIshiguroFukui2016,
  author = {Kimura, Gen and Ishiguro, Junji and Fukui, Makoto},
  title = {Entropies in general probabilistic theories and their application to the {Holevo} bound},
  journal = {Physical Review A},
  year = {2016},
  volume = {94},
  pages = {042113},
  doi = {10.1103/PhysRevA.94.042113}
}

@article{KrummEtAl2017,
  author = {Krumm, Marius and Barnum, Howard and Barrett, Jonathan and M{\"u}ller, Markus P.},
  title = {Thermodynamics and the structure of quantum theory},
  journal = {New Journal of Physics},
  year = {2017},
  volume = {19},
  pages = {043025},
  doi = {10.1088/1367-2630/aa68ef}
}

@article{MinagawaAraiBuscemi2022,
  author = {Minagawa, Shintaro and Arai, Hayato and Buscemi, Francesco},
  title = {{Von Neumann}'s information engine without the spectral theorem},
  journal = {Phys. Rev. Research},
  volume = {4},
  pages = {033091},
  year = {2022},
  doi = {10.1103/PhysRevResearch.4.033091}
}

@misc{OnoUmekawaTajima2026,
  author = {Ono, Koki and Umekawa, Shun and Tajima, Hiroyasu},
  title = {Information Thermodynamics in Generalized Probabilistic Theories},
  year = {2026},
  howpublished = {arXiv:2605.12331},
  eprint = {2605.12331},
  archivePrefix = {arXiv},
  primaryClass = {quant-ph},
  url = {https://arxiv.org/abs/2605.12331}
}

@article{Plavala2016,
  author = {Pl\'avala, M.},
  title = {All measurements in a probabilistic theory are compatible if and only if the state space is a simplex},
  journal = {Phys. Rev. A},
  volume = {94},
  pages = {042108},
  year = {2016},
  doi = {10.1103/PhysRevA.94.042108}
}

@article{BarnumEtAl2007,
  author = {Barnum, H. and Barrett, J. and Leifer, M. and Wilce, A.},
  title = {Generalized no-broadcasting theorem},
  journal = {Phys. Rev. Lett.},
  volume = {99},
  pages = {240501},
  year = {2007},
  doi = {10.1103/PhysRevLett.99.240501}
}

@article{BarnumEtAl2012Addendum,
  author = {Barnum, H. and Barrett, J. and Clark, L. O. and Leifer, M. and Spekkens, R. and Stepanik, N. and Wilce, A. and Wilke, R.},
  title = {Entropy and information causality in general probabilistic theories (addendum)},
  journal = {New J. Phys.},
  volume = {14},
  pages = {129401},
  year = {2012},
  doi = {10.1088/1367-2630/14/12/129401}
}

@article{Takakura2019,
  author = {Takakura, Ryo},
  title = {Entropy of mixing exists only for classical and quantum-like theories among the regular polygon theories},
  journal = {J. Phys. A: Math. Theor.},
  volume = {52},
  pages = {465302},
  year = {2019},
  doi = {10.1088/1751-8121/ab4a2e}
}

@incollection{Harremoes2018,
  author = {Harremo{\"e}s, Peter},
  title = {Entropy on Spin Factors},
  booktitle = {Information Geometry and Its Applications},
  editor = {Ay, Nihat and Gibilisco, Paolo and Mat{\'u}{\v{s}}, Franti{\v{s}}ek},
  series = {Springer Proceedings in Mathematics \& Statistics},
  volume = {252},
  pages = {247--278},
  publisher = {Springer, Cham},
  year = {2018},
  doi = {10.1007/978-3-319-97798-0_9}
}

@article{BarnumEtAl2015,
  author = {Barnum, H. and Barrett, J. and Krumm, M. and M\"uller, M. P.},
  title = {Entropy, majorization and thermodynamics in general probabilistic theories},
  journal = {Electron. Proc. Theor. Comput. Sci.},
  volume = {195},
  pages = {43--58},
  year = {2015},
  doi = {10.4204/EPTCS.195.4}
}

@article{ChiribellaScandolo2015,
  author = {Chiribella, Giulio and Scandolo, Carlo Maria},
  title = {Entanglement and thermodynamics in general probabilistic theories},
  journal = {New J. Phys.},
  volume = {17},
  pages = {103027},
  year = {2015},
  doi = {10.1088/1367-2630/17/10/103027}
}

@article{HeinosaariLeppajarvi,
  author = {Heinosaari, T. and Lepp\"aj\"arvi, L.},
  title = {Random access test as an identifier of nonclassicality},
  journal = {J. Phys. A},
  volume = {55},
  pages = {174003},
  year = {2022},
  doi = {10.1088/1751-8121/ac5b91},
  url = {https://doi.org/10.1088/1751-8121/ac5b91}
}

@article{Ozawa2025,
  author = {Ozawa, M.},
  title = {Intersubjectivity and value reproducibility of outcomes of quantum measurements},
  journal = {Sci. Rep.},
  volume = {15},
  pages = {36112},
  year = {2025},
  doi = {10.1038/s41598-024-65927-z}
}

@article{CandeloroDebarbaBinder2026,
  title = {Thermodynamic constraints on the emergence of intersubjectivity in quantum systems},
  author = {Candeloro, Alessandro and Debarba, Tiago and Binder, Felix C.},
  journal = {Phys. Rev. A},
  volume = {113},
  issue = {3},
  pages = {032201},
  numpages = {19},
  year = {2026},
  month = {Mar},
  publisher = {American Physical Society},
  doi = {10.1103/3312-b63x},
  url = {https://link.aps.org/doi/10.1103/3312-b63x}
}

@misc{Intersubjectivity,
  author = {Umekawa, S. and Ono, K. and Arai, H.},
  title = {Intersubjectivity as a principle determining physical observables and non-classicality},
  year = {2026},
  howpublished = {arXiv:2603.01575v2},
  url = {https://arxiv.org/abs/2603.01575v2}
}

@misc{Matsumoto2010,
  author = {Matsumoto, K.},
  title = {Reverse test and characterization of quantum relative entropy},
  howpublished = {arXiv:1010.1030},
  year = {2010},
  url = {https://arxiv.org/abs/1010.1030}
}

@article{BarnumHilgert2020,
  author = {Barnum, H. and Hilgert, J.},
  title = {Spectral properties of convex bodies},
  journal = {J. Lie Theory},
  volume = {30},
  pages = {315--344},
  year = {2020},
  doi = {10.5802/jolt.1118}
}

@article{Harremoes2017,
  author = {Harremo{\"e}s, Peter},
  title = {Maximum Entropy and Sufficiency},
  journal = {AIP Conference Proceedings},
  year = {2017},
  volume = {1853},
  pages = {040001},
  doi = {10.1063/1.4985352},
  eprint = {1607.02259},
  archivePrefix = {arXiv}
}

@article{Petz1994,
  author = {Petz, D.},
  title = {Geometry of canonical correlation on the state space of a quantum system},
  journal = {J. Math. Phys.},
  volume = {35},
  pages = {780--795},
  year = {1994},
  doi = {10.1063/1.530611}
}

@article{LesniewskiRuskai1999,
  author = {Lesniewski, A. and Ruskai, M. B.},
  title = {Monotone {Riemannian} metrics and relative entropy on noncommutative probability spaces},
  journal = {J. Math. Phys.},
  volume = {40},
  pages = {5702--5724},
  year = {1999},
  doi = {10.1063/1.533053}
}

@book{FK,
  author = {Faraut, J. and Kor\'anyi, A.},
  title = {Analysis on Symmetric Cones},
  publisher = {Oxford University Press},
  year = {1994},
  doi = {10.1093/oso/9780198534778.001.0001}
}

@article{BarnumWilce2014,
  author = {Barnum, Howard and Wilce, Alexander},
  title = {Local Tomography and the {Jordan} Structure of Quantum Theory},
  journal = {Foundations of Physics},
  year = {2014},
  volume = {44},
  number = {2},
  pages = {192--212},
  doi = {10.1007/s10701-014-9777-1}
}

@article{BarnumGraydonWilce2020,
  author = {Barnum, Howard and Graydon, Matthew A. and Wilce, Alexander},
  title = {Composites and Categories of {Euclidean Jordan} Algebras},
  journal = {Quantum},
  year = {2020},
  volume = {4},
  pages = {359},
  doi = {10.22331/q-2020-11-08-359}
}

@article{YoshidaAraiHayashi2020,
  author = {Yoshida, Yuuya and Arai, Hayato and Hayashi, Masahito},
  title = {Perfect Discrimination in Approximate Quantum Theory of General Probabilistic Theories},
  journal = {Physical Review Letters},
  year = {2020},
  volume = {125},
  pages = {150402},
  doi = {10.1103/PhysRevLett.125.150402}
}

@article{Yoshida2021,
  author = {Yoshida, Yuuya},
  title = {Maximum dimension of subspaces with no product basis},
  journal = {Linear Algebra and its Applications},
  year = {2021},
  volume = {620},
  pages = {228--241},
  doi = {10.1016/j.laa.2021.03.001}
}

@book{AmariNagaoka2000,
  author = {Amari, Shun-ichi and Nagaoka, Hiroshi},
  title = {Methods of Information Geometry},
  series = {Translations of Mathematical Monographs},
  volume = {191},
  publisher = {American Mathematical Society and Oxford University Press},
  year = {2000},
  doi = {10.1090/mmono/191}
}

@article{MullerUdudec2012,
  author = {M{\"u}ller, Markus P. and Ududec, Cozmin},
  title = {Structure of Reversible Computation Determines the Self-Duality of Quantum Theory},
  journal = {Phys. Rev. Lett.},
  volume = {108},
  pages = {130401},
  year = {2012},
  doi = {10.1103/PhysRevLett.108.130401}
}

@misc{SonodaAraiHayashi2025,
  author = {Sonoda, Kanta and Arai, Hayato and Hayashi, Masahito},
  title = {Hypothesis testing and {Stein}'s lemma in general probability theories with {Euclidean Jordan} algebra and its quantum realization},
  year = {2025},
  howpublished = {arXiv:2505.02487},
  eprint = {2505.02487},
  archivePrefix = {arXiv},
  primaryClass = {quant-ph},
  url = {https://arxiv.org/abs/2505.02487}
}

@article{AlfsenShultz1978,
  author = {Alfsen, Erik M. and Shultz, Frederic W.},
  title = {State spaces of {Jordan} algebras},
  journal = {Acta Mathematica},
  year = {1978},
  volume = {140},
  pages = {155--190},
  doi = {10.1007/BF02392307}
}

@article{BarnumMullerUdudec2014,
  author = {Barnum, Howard and M{\"u}ller, Markus P. and Ududec, Cozmin},
  title = {Higher-order interference and single-system postulates characterizing quantum theory},
  journal = {New Journal of Physics},
  year = {2014},
  volume = {16},
  pages = {123029},
  doi = {10.1088/1367-2630/16/12/123029}
}

@incollection{HancheOlsen1985,
  author = {Hanche-Olsen, Harald},
  title = {{JB}-algebras with tensor products are {$C^*$}-algebras},
  booktitle = {Operator Algebras and their Connections with Topology and Ergodic Theory},
  editor = {Araki, Huzihiro and Moore, Calvin C. and Stratila, {\c{S}}erban-Valentin and Voiculescu, Dan-Virgil},
  series = {Lecture Notes in Mathematics},
  volume = {1132},
  pages = {223--229},
  publisher = {Springer, Berlin, Heidelberg},
  year = {1985},
  doi = {10.1007/BFb0074886}
}

@article{GB,
  author = {Gurvits, L. and Barnum, H.},
  title = {Largest separable balls around the maximally mixed bipartite quantum state},
  journal = {Phys. Rev. A},
  volume = {66},
  pages = {062311},
  year = {2002},
  doi = {10.1103/PhysRevA.66.062311},
  url = {https://doi.org/10.1103/PhysRevA.66.062311}
}

@book{Rockafellar1970,
  author = {Rockafellar, R. Tyrrell},
  title = {Convex Analysis},
  publisher = {Princeton University Press},
  address = {Princeton, NJ},
  year = {1970}
}

@article{Tam1992PositiveOperators,
  author = {Tam, Bit-Shun},
  title = {On the structure of the cone of positive operators},
  journal = {Linear Algebra and its Applications},
  volume = {167},
  pages = {65--85},
  year = {1992},
  doi = {10.1016/0024-3795(92)90339-C}
}

@book{MarshallOlkinArnold2011,
  author = {Marshall, Albert W. and Olkin, Ingram and Arnold, Barry C.},
  title = {Inequalities: Theory of Majorization and Its Applications},
  edition = {2},
  publisher = {Springer},
  address = {New York},
  year = {2011},
  doi = {10.1007/978-0-387-68276-1}
}

@article{Peres,
  author = {Peres, A.},
  title = {Separability criterion for density matrices},
  journal = {Phys. Rev. Lett.},
  volume = {77},
  pages = {1413--1415},
  year = {1996},
  doi = {10.1103/PhysRevLett.77.1413},
  url = {https://doi.org/10.1103/PhysRevLett.77.1413}
}

@article{Horodecki,
  author = {Horodecki, M. and Horodecki, P. and Horodecki, R.},
  title = {Separability of mixed states: necessary and sufficient conditions},
  journal = {Phys. Lett. A},
  volume = {223},
  pages = {1--8},
  year = {1996},
  url = {https://arxiv.org/abs/quant-ph/9605038},
  doi = {10.1016/S0375-9601(96)00706-2}
}

@article{Stormer,
  author = {St{\o}rmer, E.},
  title = {Positive linear maps of operator algebras},
  journal = {Acta Math.},
  volume = {110},
  pages = {233--278},
  year = {1963},
  doi = {10.1007/BF02391860}
}

@book{BCR,
  author = {Bochnak, J. and Coste, M. and Roy, M.-F.},
  title = {Real Algebraic Geometry},
  publisher = {Springer},
  year = {1998},
  doi = {10.1007/978-3-662-03718-8}
}

@article{ChitambarDuanHsieh2014,
  author = {Chitambar, Eric and Duan, Runyao and Hsieh, Min-Hsiu},
  title = {When Do Local Operations and Classical Communication Suffice for Two-Qubit State Discrimination?},
  journal = {IEEE Transactions on Information Theory},
  volume = {60},
  number = {3},
  pages = {1549--1561},
  year = {2014},
  doi = {10.1109/TIT.2013.2295356},
  eprint = {1308.1737},
  archivePrefix = {arXiv}
}

@article{Jelonek2002,
  author = {Jelonek, Zbigniew},
  title = {Geometry of real polynomial mappings},
  journal = {Mathematische Zeitschrift},
  volume = {239},
  number = {2},
  pages = {321--333},
  year = {2002},
  doi = {10.1007/s002090100298}
}

@article{vonNeumannWigner1929,
  author = {von Neumann, John and Wigner, Eugene},
  title = {{\"U}ber das Verhalten von Eigenwerten bei adiabatischen Prozessen},
  journal = {Physikalische Zeitschrift},
  volume = {30},
  pages = {467--470},
  year = {1929}
}

@article{FrankEtAl2026,
  author = {Frank, Gy{\"o}rgy and Pint{\'e}r, Gerg{\H{o}} and Varjas, D{\'a}niel and P{\'a}lyi, Andr{\'a}s},
  title = {Multifold degeneracy points of quantum systems and singularities of matrix varieties},
  journal = {Research in the Mathematical Sciences},
  volume = {13},
  pages = {37},
  year = {2026},
  doi = {10.1007/s40687-026-00615-0}
}

@book{CoverThomas2006,
  author = {Cover, Thomas M. and Thomas, Joy A.},
  title = {Elements of Information Theory},
  edition = {2},
  publisher = {Wiley-Interscience},
  address = {Hoboken, NJ},
  year = {2006},
  doi = {10.1002/047174882X}
}

@article{ChayetGaribaldi2021,
  author = {Chayet, Maurice and Garibaldi, Skip},
  title = {A class of continuous non-associative algebras arising from algebraic groups including {$E_8$}},
  journal = {Forum of Mathematics, Sigma},
  volume = {9},
  pages = {e6},
  year = {2021},
  doi = {10.1017/fms.2020.66}
}

@article{EncodingDecoding,
  author = {Heinosaari, T. and Lepp\"aj\"arvi, L. and Pl\'avala, M.},
  title = {Encoding and decoding of information in general probabilistic theories},
  journal = {Int. J. Quantum Inf.},
  volume = {22},
  number = {5},
  pages = {2440007},
  year = {2024},
  doi = {10.1142/S0219749924400070}
}

@misc{MatsumotoKimura,
  author = {Matsumoto, K. and Kimura, G.},
  title = {Information storing yields a point-asymmetry of state space in general probabilistic theories},
  howpublished = {arXiv:1802.01162},
  year = {2018},
  url = {https://arxiv.org/abs/1802.01162}
}

@article{Wilce2019,
  author = {Wilce, A.},
  title = {Conjugates, filters and quantum mechanics},
  journal = {Quantum},
  volume = {3},
  pages = {158},
  year = {2019},
  doi = {10.22331/q-2019-07-08-158},
  url = {https://doi.org/10.22331/q-2019-07-08-158}
}

@article{Niestegge2024,
  author = {Niestegge, G.},
  title = {Quantum transition probability in convex sets and self-dual cones},
  journal = {Proc. R. Soc. A},
  volume = {480},
  pages = {20230941},
  year = {2024},
  doi = {10.1098/rspa.2023.0941},
  url = {https://doi.org/10.1098/rspa.2023.0941}
}

@article{JencovaPlavala,
  author = {Jen\v{c}ov\'a, A. and Pl\'avala, M.},
  title = {On the properties of spectral effect algebras},
  journal = {Quantum},
  volume = {3},
  pages = {148},
  year = {2019},
  doi = {10.22331/q-2019-06-03-148},
  url = {https://doi.org/10.22331/q-2019-06-03-148}
}

@article{Blackwell,
  author = {Blackwell, D.},
  title = {Equivalent comparisons of experiments},
  journal = {Ann. Math. Stat.},
  volume = {24},
  pages = {265--272},
  year = {1953},
  doi = {10.1214/aoms/1177729032},
  url = {https://doi.org/10.1214/aoms/1177729032}
}

@article{SedlakZiman,
  author = {Sedl\'ak, M. and Ziman, M.},
  title = {Optimal single-shot strategies for discrimination of quantum measurements},
  journal = {Phys. Rev. A},
  volume = {90},
  pages = {052312},
  year = {2014},
  doi = {10.1103/PhysRevA.90.052312},
  url = {https://arxiv.org/abs/1408.0934}
}

@article{Microcanonical,
  author = {Chiribella, G. and Scandolo, C. M.},
  title = {Microcanonical thermodynamics in general physical theories},
  journal = {New J. Phys.},
  volume = {19},
  pages = {123043},
  year = {2017},
  doi = {10.1088/1367-2630/aa91c7}
}

\onecolumn
\setupappendix
\begin{center}
  {\Large\bfseries Appendix}
\end{center}

\paragraph{Overview of the proofs.}
Figure~\ref{fig:app-proof-roadmap} summarizes the main proof dependencies.
Appendix~\ref{app:preliminaries} establishes perfect distinguishability, finite refinement, and order extraction for \PrimitiveObservableAbbrPlural{} (Lemmas~\ref{lem:app-observable-refinement}--\ref{lem:app-extract}).
Appendix~\ref{app:uzi-state} establishes the basic entropy properties (Lemmas~\ref{lem:app-entropy-continuity} and \ref{lem:app-purezero}) and identifies capacity saturation with the existence of a \ReferenceStateAbbr{} (Theorem~\ref{thm:app-saturation}).
The \ReferenceStateAbbr{} yields a generalized trace and an integer rank for sharp effects (Lemma~\ref{lem:app-uz}).

Two results in Appendix~\ref{app:common-structure} provide the main structural tools.
Theorem~\ref{thm:app-rigidity} derives self-duality and orthonormal spectral decompositions from the existence of a \ReferenceStateAbbr{} and norm bounds on states and normalized extreme effects; Lemma~\ref{lem:app-face} extends the resulting structure to faces.
Independently of an inner product, Lemma~\ref{lem:app-classical} reduces the statistics of a state and the \ReferenceStateAbbr{} with a common perfectly distinguishable decomposition to classical distributions, yielding the spectral uniqueness and variational formula of Proposition~\ref{prop:app-spec} for compatible decompositions.

Appendix~\ref{app:composition} obtains the required Hilbert--Schmidt norm bounds from the separable-ball theorem\cite{GB} (Lemma~\ref{lem:app-localrigidity}) and classifies the composition cones through their two-qubit faces (Proposition~\ref{prop:app-22} and Lemmas~\ref{lem:app-localface}--\ref{lem:app-2bp}), proving Theorem~\ref{thm:local}.
Appendix~\ref{app:consistency} derives capacity saturation from entropic consistency, uses reverse-test equality (Proposition~\ref{prop:app-equality}) and the variational formula to prove Theorem~\ref{thm:consistency}, and adds faithfulness to obtain Theorem~\ref{thm:strong}.
Appendix~\ref{app:regularity} derives the norm bounds from second-order regularity (Theorem~\ref{thm:hessian}), applies Theorems~\ref{thm:consistency} and \ref{thm:strong} to the resulting pure frames, and uses third-order regularity to construct a Jordan product (Theorem~\ref{thm:eja}).
Finally, Appendix~\ref{app:quantum} applies the latter theorem to a locally tomographic self-composite, using marginal faces and rank multiplicativity (Lemma~\ref{lem:app-marginal}, Eq.~\eqref{eq:app-pure-marginal-face}, and Lemma~\ref{lem:app-rank-product}) to prove Theorem~\ref{thm:complex}.

\begin{center}
\begin{minipage}{\linewidth}
\centering
{
\begin{tikzpicture}[
  x=1cm,y=1cm,
  every node/.style={font=\small,text=black,align=center,inner sep=5pt},
  stage/.style={draw=black,line width=.55pt,rounded corners=2pt,fill=black!3,anchor=north},
  route/.style={draw=black,line width=.55pt,rounded corners=2pt,anchor=north},
  arr/.style={->,>=stealth,line width=.65pt,draw=black},
  ]
\node[stage,text width=15.0cm,minimum height=1.0cm] (a) at (0,0) {
  \textbf{Appendix~\ref{app:preliminaries}: PIO structure} (Lemmas~\ref{lem:app-observable-refinement}--\ref{lem:app-extract})\\
  Perfect distinguishability, finite refinement, and order extraction};
\node[stage,text width=15.0cm,minimum height=1.15cm] (b) at (0,-1.37) {
  \textbf{Appendix~\ref{app:uzi-state}: Capacity saturation $\Longleftrightarrow$ \ReferenceStateAbbr} (Theorem~\ref{thm:app-saturation})\\
  Generalized trace, integer ranks, and a common order bound (Lemma~\ref{lem:app-uz})};
\node[stage,text width=9.65cm,minimum height=2.20cm] (rig) at (-2.7,-2.94) {
  \textbf{Inner-product spectral rigidity (Theorem~\ref{thm:app-rigidity})}\\
  \ReferenceStateAbbr{} + norm bounds $\Longrightarrow$ self-duality and orthonormal spectra\\
  Spectral structure of faces (Lemma~\ref{lem:app-face})};
\node[stage,text width=4.6cm,minimum height=2.20cm] (cl) at (5.4,-2.94) {
  \textbf{Classicalization (Lemma~\ref{lem:app-classical})}\\
  \ReferenceStateAbbr{} + common decomposition\\
  $\Longrightarrow$ classical statistics\\
  Spectral formula (Prop.~\ref{prop:app-spec})};
\node[route,text width=4.6cm,minimum height=4.15cm] (c) at (-5.4,-5.60) {
  \textbf{Appendix~\ref{app:composition}: Composition}\\[2pt]
  Locally quantum + capacity saturation\\[2pt]
  HS norm bounds (Lemma~\ref{lem:app-localrigidity})\\
  Two-qubit face classification\\[3pt]
  \textbf{Theorem~\ref{thm:local}}\\
  $K=\PSD$ or $K=\Gamma(\PSD)$};
\node[route,text width=4.6cm,minimum height=4.15cm] (e) at (0,-5.60) {
  \textbf{Appendix~\ref{app:regularity}: Regularity}\\[2pt]
  Capacity saturation + second-order regularity\\[2pt]
  Entropy-induced norm bounds\\
  \textbf{Theorem~\ref{thm:hessian}}\\
  Self-duality and spectra\\[3pt]
  Third-order regularity $\Longrightarrow$\\
  \textbf{Theorem~\ref{thm:eja}}: Jordan structure};
\node[route,text width=4.6cm,minimum height=4.15cm] (d) at (5.4,-5.60) {
  \textbf{Appendix~\ref{app:consistency}: Consistency}\\[2pt]
  Entropic consistency\\
  $\Longrightarrow$ \ReferenceStateAbbr{} and common decompositions (Prop.~\ref{prop:app-equality})\\
  \textbf{Theorem~\ref{thm:consistency}}: compatible spectra and entropy agreement\\[3pt]
  + faithfulness $\Longrightarrow$\\
  \textbf{Theorem~\ref{thm:strong}}\\
  Strong spectrality and\\
  frame extension};
\node[route,text width=10.1cm,minimum height=1.7cm] (f) at (0,-10.18) {
  \textbf{Appendix~\ref{app:quantum}: Complex quantum theory}\\
  Locally tomographic self-composite:\\
  capacity saturation + third-order regularity\\
  Marginal faces (Lemma~\ref{lem:app-marginal}) and rank multiplicativity (Lemma~\ref{lem:app-rank-product})\\
  \textbf{Theorem~\ref{thm:complex}}: $K_A\simeq\bigoplus_s\PSD_{n_s}$ with canonical trace};
\draw[arr] (a.south) -- (b.north);
\draw[arr] (b.south) -- ++(0,-.20) -| (rig.north);
\draw[arr] (b.south) -- ++(0,-.20) -| (cl.north);
\draw[arr] (rig.south) -- ++(0,-.20) -| (c.north);
\draw[arr] (rig.south) -- ++(0,-.20) -| (e.north);
\draw[arr] (cl.south) -- (d.north);
\draw[arr] (e.south) -- (f.north);
\end{tikzpicture}
\par\smallskip
\renewcommand{\thefigure}{S\arabic{figure}}
\renewcommand{\theHfigure}{app.overview.\arabic{figure}}
\captionsetup{hypcap=false,textfont={color=black},labelfont={bf,color=black}}

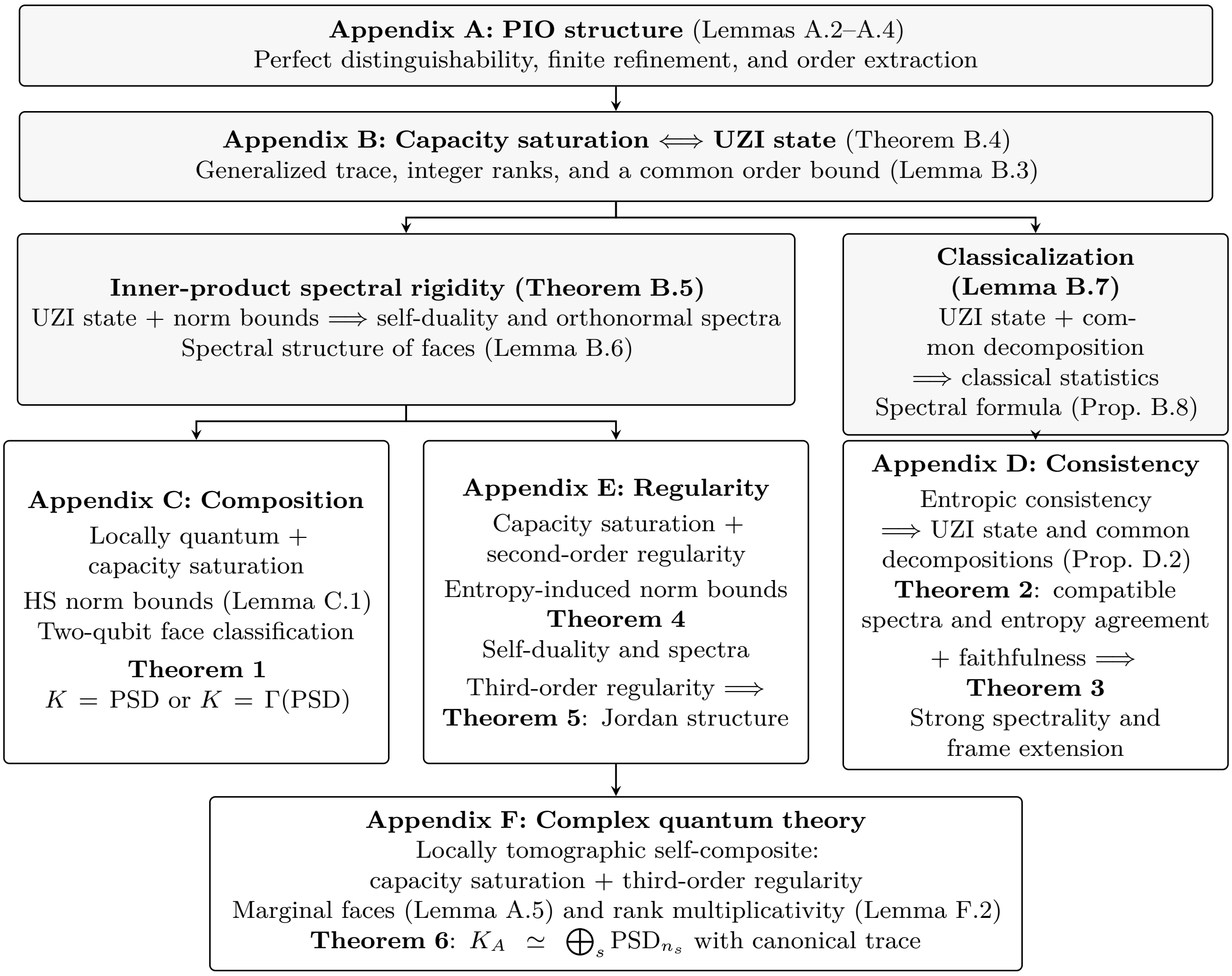
\captionof{figure}{\textbf{Proof roadmap.} Connecting arrows indicate the use of earlier results in later arguments, not unconditional logical implications. The three branches are grouped by the common structural tool they use. Only the principal proof dependencies are displayed.}\label{fig:app-proof-roadmap}
}
\end{minipage}
\end{center}
\clearpage


\section{Mathematical preliminaries}\label{app:preliminaries}

\subsection{Finite-dimensional GPTs and measurements}\label{app:gpt-framework}
Throughout the Appendix, $\R$ and $\C$ denote the real and complex fields, respectively, and $\ln$ denotes the natural logarithm.
All entropies are expressed in bits.
For $r\in\mathbb N=\{1,2,\ldots\}$, we write $[r]=\{1,\ldots,r\}$ and denote the Kronecker delta by $\delta_{ij}$.
An empty sum is understood to be zero.

\paragraph{Convex cones and their faces.}
Let $V$ be a finite-dimensional real vector space with $\dim V\geq 1$, and let $V^*$ be its dual space.
We consider a closed convex cone $K\subseteq V$ that is pointed and generating, i.e.,
\[
  K\cap(-K)=\{0\},\qquad \Span K=V.
\]
The dual cone of $K$ is defined by
\[
  E=K^*:=\{e\in V^*:e(x)\geq 0\text{ for all }x\in K\}.
\]
We identify $V^{**}$ with $V$ via the canonical isomorphism.
By the bipolar theorem, $E^*=K$.
Both $K$ and $E$ are closed, pointed and generating convex cones.
The order induced by $K$ and the corresponding order intervals are defined by
\begin{align*}
  x\leq_K y&\quad\Longleftrightarrow\quad y-x\in K,\\
  [x,y]_K&:=\{z\in V:x\leq_K z\leq_K y\}.
\end{align*}
We define $\leq_E$ and $[e,f]_E$ analogously for $E$.
The notation $z\leq_K x,y$ means that both $z\leq_K x$ and $z\leq_K y$ hold, and we use the same convention for $\leq_E$.
We write $\Span$, $\aff$, $\Int$ and $\ri$ for the linear span, affine hull, interior and relative interior, respectively.
For a subset $S$ of a real vector space, $\conv S$ and $\cone S$ denote the sets of all finite convex combinations and finite nonnegative linear combinations of elements of $S$, respectively.

\begin{definition}[Extreme points, faces and extreme rays]\label{def:app-faces}
  Let $C$ be a convex set.
  We denote by $\operatorname{ext}C$ the set of extreme points of $C$, i.e., the points $x\in C$ satisfying
  \[
    x=ty+(1-t)z\quad\Longrightarrow\quad y=z=x
    \qquad(y,z\in C,\ 0<t<1).
  \]
  A convex subset $F\subseteq C$ is a face of $C$ if
  \[
    ty+(1-t)z\in F\quad\Longrightarrow\quad y,z\in F
    \qquad(y,z\in C,\ 0<t<1).
  \]
  For a nonzero $x\in K$, the ray $\R_{\geq 0}x$ is an extreme ray of $K$ if
  \[
    0\leq_K y\leq_K x\quad\Longrightarrow\quad y\in\R_{\geq 0}x.
  \]
  An exposed face of a compact convex set $C$ is the set of maximizers of a linear functional over $C$.
  An exposed face of $K$ is a set of the form $K\cap\ker e$ for some $e\in E$.
  If an exposed face of $C$ consists of a single point, that point is called an exposed point of $C$.
\end{definition}

Every nonempty face $F$ of $K$ is a convex cone.
In particular, a convex subcone $F$ of $K$ is a face if and only if $x+y\in F$ implies $x,y\in F$ for all $x,y\in K$.
For $x\in K$, let $F_K(x)$ denote the smallest face of $K$ containing $x$.
The standard properties of faces of convex sets (see Sec.~18 of Ref.~\citenum{Rockafellar1970}) yield the following description of $F_K(x)$:
\begin{equation}\label{eq:app-minimal-face}
  F_K(x)=\{y\in K:y\leq_K tx\text{ for some }t\geq 0\}.
\end{equation}
Moreover, $x\in\ri F_K(x)$ by the relative-interior characterization of the minimal face.
In particular, Eq.~\eqref{eq:app-minimal-face} gives $F_K(x)=F_K(y)$ whenever $x\leq_K sy$ and $y\leq_K tx$ for some $s,t>0$.
For $e\in V^*$, we write $e^\perp=\ker e$; when an inner product $\ip{\cdot}{\cdot}$ on $V$ has been specified, we write $v^\perp=\{x\in V:\ip{v}{x}=0\}$ for $v\in V$.

\paragraph{States and effects.}
A finite-dimensional GPT is described by a triple $(V,K,u)$, where $K$ is the state cone and the unit effect $u$ belongs to $\Int E$.
Throughout this work, we assume the no-restriction hypothesis, which allows every positive functional bounded above by $u$ as an effect.
The state space $\Omega$ and the set of effects are given by
\begin{equation}\label{eq:app-state-effect}
  \Omega:=\{\rho\in K:u(\rho)=1\},\qquad
  [0,u]_E=\{e\in E:u-e\in E\}.
\end{equation}
The extreme points of $\Omega$ are called pure states, and all other states in $\Omega$ are called mixed states.

By standard properties of finite-dimensional closed, pointed and generating cones and their duals (see Ref.~\citenum{Plavala2023}, Sec.~3 and Appendices~A and B), we have
\begin{equation}\label{eq:app-interior}
  \Int K=\{x\in V:e(x)>0\text{ for all }e\in E\setminus\{0\}\},\qquad
  \Int E=\{e\in V^*:e(x)>0\text{ for all }x\in K\setminus\{0\}\}.
\end{equation}
Every $x\in K\setminus\{0\}$ admits the unique representation $x=u(x)\rho$ with $\rho=x/u(x)\in\Omega$ by Eq.~\eqref{eq:app-interior}.
The state space $\Omega$ is a compact base of $K$, and its affine hull is the hyperplane $\{x\in V:u(x)=1\}$.
Applying the relative-interior formula for convex intersections (Theorem~6.5 of Ref.~\citenum{Rockafellar1970}), we obtain
\begin{equation}\label{eq:app-relative-interior}
  \ri\Omega=\Omega\cap\Int K.
\end{equation}
For any $\tau\in\ri\Omega$, Eq.~\eqref{eq:app-interior} implies $e(\tau)>0$ for all $e\in E\setminus\{0\}$.
Analogously, $\{e\in E:e(\tau)=1\}$ is a compact base of $E$, and $\{e\in E:e(\tau)\leq 1\}$ is compact. In particular, the effect interval $[0,u]_E$ is compact.

For $e\in E$, define the maximum expectation value by
\begin{equation}\label{eq:app-maximum-expectation}
  M_K(e):=\max_{\rho\in\Omega}e(\rho).
\end{equation}
The maximum exists by compactness of $\Omega$, and $M_K$ is continuous on $E$.
Indeed, for any $e,f\in E$, we have
\[
  |M_K(e)-M_K(f)|\leq\max_{\rho\in\Omega}|(e-f)(\rho)|.
\]
Since $\Omega$ is a base of $K$, for $e\in E$ we have
\[
  e\in[0,u]_E\quad\Longleftrightarrow\quad M_K(e)\leq1,
  \qquad e\ne0\quad\Longrightarrow\quad M_K(e)>0.
\]
An effect $e$ attains probability one on some state if and only if $M_K(e)=1$.
We refer to the effects on extreme rays of $E$ whose maximum expectation value is one as normalized extreme effects, and denote their set by
\begin{equation}\label{eq:app-normalized-extreme}
  \ExtremeEffectSet:=\{e\in E:M_K(e)=1,\ \R_{\geq 0}e\text{ is an extreme ray of }E\}.
\end{equation}

\begin{definition}[Measurements, coarse-grainings and refinements]\label{def:app-measurement}
  A measurement is a finite tuple $M=(e_i)_{i=1}^r$ satisfying
  \[
    e_i\in E\setminus\{0\}\quad(i\in[r]),\qquad
    \sum_{i=1}^r e_i=u.
  \]
  We write $|M|=r$ for the number of outcomes.
  For $x\in V$, we denote the vector of evaluations by $M(x)=(e_i(x))_{i=1}^r$; in particular, $M(\rho)$ is a probability distribution for $\rho\in\Omega$.
  The labels of the outcomes may be permuted freely.
  Given a partition $[r]=\bigsqcup_{j=1}^s J_j$ into nonempty sets, the measurement
  \[
    M'=\biggl(\sum_{i\in J_j}e_i\biggr)_{j=1}^s
  \]
  is called a deterministic coarse-graining of $M$, and $M$ is called a refinement of $M'$.
  The refinement is nontrivial if $r>s$.
\end{definition}

\begin{definition}[Perfect distinguishability and information capacity]\label{def:app-capacity}
  A family of states $(\sigma_i)_{i=1}^r$ in $\Omega$ is perfectly distinguishable if there exists a measurement $M=(e_i)_{i=1}^r$ such that
  \[
    e_i(\sigma_j)=\delta_{ij}\qquad(i,j\in[r]).
  \]
  Such an $M$ is called a \DistinguishingMeasurementName{} (\DistinguishingMeasurementAbbr) for the family.
  The family is pairwise perfectly distinguishable if, for each pair of distinct indices $i,j$, the states $\sigma_i$ and $\sigma_j$ can be perfectly distinguished by a two-outcome measurement.
  The information capacity of the GPT is defined by
  \begin{equation}\label{eq:app-capacity}
    N=N(K):=\max\{r\in\mathbb N:\text{there exists a perfectly distinguishable family of }r\text{ states in }\Omega\}.
  \end{equation}
\end{definition}
Every perfectly distinguishable family is linearly independent, as follows by evaluating any linear relation with an \DistinguishingMeasurementAbbr. Consequently, $1\leq N\leq\dim V$, and the maximum in Eq.~\eqref{eq:app-capacity} exists.

\subsection{Intersubjectivity and physical observables}\label{app:intersubjectivity}
Following Ref.~\citenum{Intersubjectivity}, we distinguish intersubjectivity of a measurement from its preservation under deterministic coarse-graining.
For the proofs in the subsequent sections, we express these two properties in terms of the order induced by the effect cone $E$.

\begin{definition}[Intersubjectivity and sharpness]\label{def:app-intersubjectivity}
  Let $M=(e_i)_{i=1}^r$ be a measurement.
  A joint measurement of two copies of $M$ is a family $(g_{ij})_{i,j\in[r]}$ of elements of $E$ satisfying
  \begin{equation}\label{eq:app-joint-measurement}
    \sum_{j=1}^r g_{ij}=e_i\quad(i\in[r]),\qquad
    \sum_{i=1}^r g_{ij}=e_j\quad(j\in[r]).
  \end{equation}
  Unlike the effects of $M$, the individual components $g_{ij}$ are allowed to be zero.
  We say that $M$ is intersubjective (IS) if every such joint measurement satisfies $g_{ij}=0$ whenever $i\ne j$.
  An effect $e\in[0,u]_E$ is called sharp if
  \begin{equation}\label{eq:app-sharpness}
    [0,e]_E\cap[0,u-e]_E=\{0\}.
  \end{equation}
  A measurement is completely intersubjective (CIS) if every deterministic coarse-graining of it is IS.
  We refer to a CIS measurement as an \ObservableName{} throughout this work.
\end{definition}

The diagonal family $g_{ij}=\delta_{ij}e_i$ is always a joint measurement of two copies of $M$.
Intersubjectivity requires this joint measurement to be unique, whereas complete intersubjectivity requires uniqueness also for every deterministic coarse-graining.
To define entropy through physical observables, we consider refinements that preserve complete intersubjectivity.

\begin{definition}[\PrimitiveObservableAbbrPlural{} and their effects]\label{def:app-pio}
  A \PrimitiveObservableName{} (\PrimitiveObservableAbbr) is an \ObservableName{} that admits no nontrivial refinement into another \ObservableName.
  We denote the set of such observables and the set of their effects by
  \begin{align*}
    \ObsMeasurementSet&:=\{M:M\text{ is a \PrimitiveObservableAbbr}\},\\
    \PIOEffectSet&:=\{e:\text{there exists }M\in\ObsMeasurementSet\text{ such that }e\text{ is an effect of }M\},
  \end{align*}
  respectively.
\end{definition}

\begin{lemma}\label{lem:app-sharp}
  Let $M=(e_i)_{i=1}^r$ be a measurement, and write $e_J:=\sum_{i\in J}e_i$ for $J\subseteq[r]$.
  The following equivalences hold:
  \begin{align}
    M\text{ is IS}
    &\quad\Longleftrightarrow\quad
    [0,e_i]_E\cap[0,e_j]_E=\{0\}\quad\text{for all }i\ne j,\label{eq:app-is-characterization}\\
    M\text{ is an \ObservableName}
    &\quad\Longleftrightarrow\quad
    e_J\text{ is sharp for every }J\subseteq[r].\label{eq:app-observable-characterization}
  \end{align}
\end{lemma}
\begin{proof}
  Equations~\eqref{eq:app-is-characterization} and \eqref{eq:app-observable-characterization} are the finite-outcome specializations of Theorem~1 and Lemma~S.5 of Ref.~\citenum{Intersubjectivity}, respectively.
\end{proof}

In particular, the one-outcome measurement $(u)$ is an \ObservableName, and for any effect $e\in[0,u]_E\setminus\{0,u\}$, the two-outcome measurement $(e,u-e)$ is an \ObservableName{} if and only if $e$ is sharp.

\subsection{Structural properties of \PrimitiveObservableAbbrPlural}\label{app:pio-properties}
We first establish that every \ObservableName{} is an \DistinguishingMeasurementAbbr{} and has a refinement that is a \PrimitiveObservableAbbr.
We then show that \PrimitiveObservableAbbr{} effects can be extracted from arbitrary nonzero elements of the effect cone.

\begin{lemma}\label{lem:app-observable-refinement}
  Every nonzero sharp effect $e$ satisfies $M_K(e)=1$.
  Every \ObservableName{} is an \DistinguishingMeasurementAbbr{} for some family of states and admits a refinement that is a \PrimitiveObservableAbbr.
  In particular, $\ObsMeasurementSet\ne\varnothing$ and $|M|\leq N$ for every $M\in\ObsMeasurementSet$.
\end{lemma}
\begin{proof}
  The first assertion and the existence of a perfectly distinguishable family for every \ObservableName{} are established in Ref.~\citenum{Intersubjectivity} (see Theorem~6(iii) and the discussion following it). In particular, the number of outcomes of every \ObservableName{} is at most $N$. Let $M$ be an \ObservableName{} with $r=|M|$.

  Each nontrivial refinement $M'$ of $M$ into an \ObservableName{} satisfies $|M|<|M'|\leq N$.
  Thus, successive nontrivial refinements within this class terminate at a \PrimitiveObservableAbbr{} after at most $N-r$ steps.
  Taking $M=(u)$ proves that $\ObsMeasurementSet\ne\varnothing$.
\end{proof}

For the subsequent proofs, we also need a sufficient condition for an \DistinguishingMeasurementAbbr{} to be an \ObservableName.

\begin{lemma}\label{lem:app-interior}
  Let $(\sigma_i)_{i=1}^r$ be a perfectly distinguishable family of states with an \DistinguishingMeasurementAbbr{} $M=(e_i)_{i=1}^r$.
  If there exists a probability distribution $a=(a_i)_{i=1}^r$ with $a_i>0$ for all $i$ such that
  \[
    \tau:=\sum_{i=1}^r a_i\sigma_i\in\ri\Omega,
  \]
  then $M$ is an \ObservableName.
  If, in addition, $r=N$, then $M$ is a \PrimitiveObservableAbbr.
\end{lemma}
\begin{proof}
  Fix $J\subseteq[r]$ and $g\in[0,e_J]_E\cap[0,u-e_J]_E$, where $e_J=\sum_{i\in J}e_i$.
  Since $e_i(\sigma_j)=\delta_{ij}$, we obtain
  \[
    0\leq g(\sigma_i)\leq\min\{e_J(\sigma_i),1-e_J(\sigma_i)\}=0
    \qquad(i\in[r]).
  \]
  Evaluating $g$ on $\tau$ gives
  \[
    g(\tau)=\sum_{i=1}^r a_i g(\sigma_i)=0.
  \]
  Since $\tau\in\ri\Omega=\Omega\cap\Int K$ and $g\in E$, Eq.~\eqref{eq:app-interior} implies $g=0$.
  As $J$ was arbitrary, we have
  \[
    [0,e_J]_E\cap[0,u-e_J]_E=\{0\}\qquad(J\subseteq[r]).
  \]
  Lemma~\ref{lem:app-sharp} therefore implies that $M$ is an \ObservableName.
  If $r=N$, Lemma~\ref{lem:app-observable-refinement} excludes any nontrivial refinement of $M$ into an \ObservableName, so $M$ is a \PrimitiveObservableAbbr.
\end{proof}

The next lemma allows us to relate the order structure of $E$ to the effects of \PrimitiveObservableAbbrPlural.

\begin{lemma}\label{lem:app-extract}
  For every $h\in E\setminus\{0\}$, there exists $e\in\PIOEffectSet$ such that
  \begin{equation}\label{eq:app-order-extraction}
    h-M_K(h)e\in E.
  \end{equation}
  Moreover, every normalized extreme effect is a \PrimitiveObservableAbbr{} effect, i.e., $\ExtremeEffectSet\subseteq\PIOEffectSet$.
\end{lemma}
\begin{proof}
  Fix $h\in E\setminus\{0\}$ and $\tau\in\ri\Omega$, and set
  \[
    a:=\frac{h}{M_K(h)},\qquad
    \mathcal C_a:=\{f\in[0,a]_E:M_K(f)=1\}.
  \]
  Since $a\in\mathcal C_a$ and $[0,a]_E\subseteq[0,u]_E$, compactness of the effect interval and continuity of $M_K$ allow us to choose
  \[
    e\in\operatorname*{arg\,min}_{f\in\mathcal C_a}f(\tau).
  \]
  For any $f\in[0,e]_E$ with $M_K(f)=1$, we have $f\in\mathcal C_a$ and, by the minimality of $e$,
  \[
    0\leq(e-f)(\tau)\leq0.
  \]
  Since $e-f\in E$ and $\tau\in\ri\Omega$, Eq.~\eqref{eq:app-interior} implies $e=f$.
  Thus, $e$ satisfies the order-minimality condition
  \begin{equation}\label{eq:app-mincert}
    f\in[0,e]_E,\quad M_K(f)=1\quad\Longrightarrow\quad f=e.
  \end{equation}

  We show that every effect $e$ with $M_K(e)=1$ satisfying Eq.~\eqref{eq:app-mincert} belongs to $\PIOEffectSet$.
  Choose $\sigma\in\Omega$ with $e(\sigma)=1$ and let $g\in[0,e]_E\cap[0,u-e]_E$.
  By the definition of $g$, we have
  \begin{align*}
    0\leq g(\sigma)&\leq 1-e(\sigma)=0,\\
    (e-g)(\sigma)&=1,\qquad 0\leq_E e-g\leq_E e.
  \end{align*}
  In particular, $M_K(e-g)=1$, so Eq.~\eqref{eq:app-mincert} implies $e-g=e$, i.e., $g=0$.
  Hence, $e$ is sharp.
  By Lemmas~\ref{lem:app-sharp} and \ref{lem:app-observable-refinement}, the measurement $(e,u-e)$ (or $(u)$ if $e=u$) admits a \PrimitiveObservableAbbr{} refinement $M'\in\ObsMeasurementSet$.
  Write $e=\sum_{j=1}^s e_j$, where the $e_j$ are the effects of $M'$ refining $e$.
  By construction, $0\neq e_j\leq_E e$ for every $j\in[s]$, and Lemma~\ref{lem:app-observable-refinement} ensures that $M_K(e_j)=1$.
  Applying the order-minimality condition in Eq.~\eqref{eq:app-mincert} to each $e_j$, we obtain $e_j=e$ for all $j\in[s]$.
  Since $e=se\neq0$, we have $s=1$ and hence $e\in\PIOEffectSet$.
  In particular, the minimizer chosen above satisfies Eq.~\eqref{eq:app-order-extraction}, since
  \[
    h-M_K(h)e=M_K(h)(a-e)\in E.
  \]

  Finally, let $e\in\ExtremeEffectSet$ and let $f\in[0,e]_E$ satisfy $M_K(f)=1$.
  By extremality of the ray generated by $e$, there exists $t\in[0,1]$ such that
  \[
    f=te,\qquad 1=M_K(f)=tM_K(e)=t.
  \]
  Thus, $f=e$, so $e$ satisfies Eq.~\eqref{eq:app-mincert}.
  The preceding argument gives $e\in\PIOEffectSet$, proving $\ExtremeEffectSet\subseteq\PIOEffectSet$.
\end{proof}

Fix $\tau\in\ri\Omega$ and let $\mathcal B_\tau:=\{e\in E:e(\tau)=1\}$ be the compact base of $E$ introduced in Appendix~\ref{app:gpt-framework}.
The extreme points of $\mathcal B_\tau$ correspond to the extreme rays of $E$ and satisfy
\[
  \ExtremeEffectSet=\left\{\frac{e}{M_K(e)}:e\in\operatorname{ext}\mathcal B_\tau\right\}.
\]
By Corollary~18.5.1 of Ref.~\citenum{Rockafellar1970}, $\mathcal B_\tau=\conv(\operatorname{ext}\mathcal B_\tau)$.
Combining this identity with $\ExtremeEffectSet\subseteq\PIOEffectSet\subseteq E$ and $\Span E=V^*$, we obtain
\begin{equation}\label{eq:app-generators}
  E=\cone\ExtremeEffectSet=\cone\PIOEffectSet,
  \qquad
  V^*=\Span\ExtremeEffectSet=\Span\PIOEffectSet.
\end{equation}
These identities require no closedness assumption on the sets of pure states or normalized extreme effects.
Together with the capacity bound in Lemma~\ref{lem:app-observable-refinement}, the order-extraction property of Lemma~\ref{lem:app-extract} and Eq.~\eqref{eq:app-generators} provide the input for the spectral rigidity theorem in Appendix~\ref{app:common-structure}.

\subsection{Composition of GPT systems}\label{app:gpt-composites}
The proofs of Theorems~\ref{thm:local} and~\ref{thm:complex} concern composites of two GPT systems.
Let $(V_X,K_X,u_X)$ be the local GPT of system $X\in\{A,B\}$, with effect cone $E_X=K_X^*$ and state space $\Omega_X$.
We assume local tomography, meaning that a composite state is uniquely determined by its statistics on product effects\cite{MasanesMuller2011,ChiribellaDArianoPerinotti2011,BarnumWilce2014}.
With the usual real tensor-product representation of product states and product effects, the composite vector space and unit effect are given by
\begin{equation}\label{eq:app-composite-space}
  V_{AB}=V_A\otimes V_B,\qquad u_{AB}=u_A\otimes u_B.
\end{equation}
We identify $V_{AB}^*$ with $V_A^*\otimes V_B^*$ via the canonical pairing
\[
  (e\otimes f)(a\otimes b)=e(a)f(b)
  \qquad(a\in V_A,\ b\in V_B,\ e\in V_A^*,\ f\in V_B^*).
\]

\begin{definition}[Admissible composition]\label{def:app-admissible-composition}
  The minimal and maximal tensor-product cones of $K_A$ and $K_B$ are defined by
  \begin{align}
    \kmin&:=\cone\{a\otimes b:a\in K_A,\ b\in K_B\},\label{eq:app-min-composite}\\
    \kmax&:=\{x\in V_{AB}:(e\otimes f)(x)\geq 0\text{ for all }e\in E_A,\ f\in E_B\}.\label{eq:app-max-composite}
  \end{align}
  A closed convex cone $K_{AB}\subseteq V_{AB}$ is called an admissible composition cone if
  \begin{equation}\label{eq:app-admissible-composite}
    \kmin\subseteq K_{AB}\subseteq\kmax.
  \end{equation}
  Under the no-restriction hypothesis, the effect cone and normalized state space of the composite are given by
  \[
    E_{AB}=K_{AB}^*,\qquad
    \Omega_{AB}=\{x\in K_{AB}:u_{AB}(x)=1\}.
  \]
  When $B$ is a copy of $A$, we call such a composite an admissible self-composite of $A$ and denote the composite system by $AA$.
\end{definition}

The inclusions in Eq.~\eqref{eq:app-admissible-composite} are the standard bounds for locally tomographic GPT composites (see Sec.~5 of Ref.~\citenum{Plavala2023}).
The lower inclusion ensures that product states are allowed, and the upper inclusion ensures that product positive functionals belong to $E_{AB}$.
In particular, product effects of local effects are allowed effects, and products of local measurements are allowed measurements.
No further restrictions, such as self-duality or invariance under local reversible transformations, are imposed.

As in the standard tensor-product construction (see Sec.~5 of Ref.~\citenum{Plavala2023}), every admissible composition cone defines a GPT of the form introduced in Appendix~\ref{app:gpt-framework}: $K_{AB}$ is closed, pointed and generating, and $u_{AB}\in\Int E_{AB}$.
We will also use the standard order-unit space identity $\Span[0,u_X]_{E_X}=V_X^*$ for $X\in\{A,B\}$ (see Sec.~3 of Ref.~\citenum{Plavala2023}).

\paragraph{Marginals and support on local faces.}
For any $x\in V_{AB}$, we define its marginals by
\begin{equation}\label{eq:app-marginals}
  x_A:=(\id_A\otimes u_B)x,\qquad
  x_B:=(u_A\otimes\id_B)x,
\end{equation}
where $\id_X$ denotes the identity map on $V_X$.
For $x\in K_{AB}$, positivity of product functionals implies $x_A\in K_A$ and $x_B\in K_B$ by duality.
If $x\in\Omega_{AB}$, then $u_A(x_A)=u_B(x_B)=u_{AB}(x)=1$, so the marginals are normalized states.
The following lemma relates the faces containing the marginals to the tensor-product subspace containing the composite state.
It will be used to restrict the classification of locally quantum composition cones to local subspaces and to recover the local cone from a face of an admissible self-composite.

\begin{lemma}\label{lem:app-marginal}
  Let $K_{AB}$ be an admissible composition cone and let $F_A$ and $F_B$ be nonempty faces of $K_A$ and $K_B$, respectively.
  For any $x\in K_{AB}$, if $x_A\in F_A$, then
  \begin{equation}\label{eq:app-marginal-support-one}
    x\in(\Span F_A)\otimes V_B.
  \end{equation}
  If, in addition, $x_B\in F_B$, then
  \begin{equation}\label{eq:app-marginal-support-both}
    x\in(\Span F_A)\otimes(\Span F_B).
  \end{equation}
  In particular, if $x\in\Omega_{AB}$ and $x_B=\varphi$ for some pure state $\varphi\in\Omega_B$, then $x=x_A\otimes\varphi$.
\end{lemma}
\begin{proof}
  For any $f\in[0,u_B]_{E_B}$, positivity of product functionals gives
  \[
    0\leq_{K_A}(\id_A\otimes f)x\leq_{K_A}x_A.
  \]
  Since $x_A\in F_A$ and $F_A$ is a face, we have $(\id_A\otimes f)x\in F_A$ (cf. Theorem~3.3(a) of Ref.~\citenum{Tam1992PositiveOperators}).
  As $[0,u_B]_{E_B}$ spans $V_B^*$, this implies $(\id_A\otimes g)x\in\Span F_A$ for every $g\in V_B^*$, or equivalently, Eq.~\eqref{eq:app-marginal-support-one}.
  Interchanging $A$ and $B$ and intersecting the two tensor-product subspaces gives Eq.~\eqref{eq:app-marginal-support-both}.

  If $x_B\in\R_{\geq 0}\varphi$ for a pure state $\varphi\in\Omega_B$, then taking $F_A=K_A$ and $F_B=\R_{\geq 0}\varphi$ gives $x=y\otimes\varphi$ for some $y\in V_A$. Applying $\id_A\otimes u_B$ yields $y=x_A$.
\end{proof}

In fact, the last part of the proof yields a useful identification of a face of the composite cone even for unnormalized positive elements.
For a pure state $\varphi\in\Omega_B$, define
\begin{equation}\label{eq:app-pure-marginal-face}
  F_\varphi:=\{x\in K_{AB}:x_B\in\R_{\geq 0}\varphi\}.
\end{equation}
Since the marginal map $u_A\otimes\id_B$ is positive and $\R_{\geq 0}\varphi$ is a face of $K_B$, its inverse image within $K_{AB}$ is a face of $K_{AB}$.
Lemma~\ref{lem:app-marginal} and the inclusion $\kmin\subseteq K_{AB}$ imply
\[
  F_\varphi=\{a\otimes\varphi:a\in K_A\},\qquad
  u_{AB}(a\otimes\varphi)=u_A(a).
\]
Thus, $a\mapsto a\otimes\varphi$ is a normalization-preserving order isomorphism from $K_A$ onto $F_\varphi$, with inverse given by the first marginal map on $\Span F_\varphi$.

\section{Entropy and the \ReferenceStateName}\label{app:uzi-state}

\subsection{Basic properties of \ObsEntropyName}\label{app:entropy-properties}
We extend the two entropies defined in Eqs.~\eqref{eq:pio-entropy} and \eqref{eq:pm-entropy} to positive-order R\'enyi entropies and establish basic properties of \ObsEntropyName.
For $r\in\mathbb N$, let $\Delta_r:=\{a\in\R_{\geq 0}^r:\sum_i a_i=1\}$ denote the probability simplex, and let $\ones$ denote the all-ones vector of the appropriate dimension.

\begin{definition}[\ObsEntropyName{} and \PMEntropyName]\label{def:app-entropy}
  For $a\in\Delta_r$, define the Shannon entropy by $H(a):=-\sum_{i=1}^r a_i\log_2 a_i$, with $0\log_2 0=0$.
  For $0<\alpha\leq\infty$, the R\'enyi entropy of order $\alpha$ is defined by
  \begin{equation}\label{eq:app-renyi}
    H_\alpha(a):=
    \begin{cases}
      \dfrac{1}{1-\alpha}\log_2\displaystyle\sum_{i=1}^r a_i^\alpha,
        &0<\alpha<\infty,\ \alpha\ne 1,\\[3pt]
      H(a),&\alpha=1,\\[3pt]
      -\log_2\displaystyle\max_{i\in[r]}a_i,&\alpha=\infty.
    \end{cases}
  \end{equation}
  A \PrimitiveMeasurementName{} (\PrimitiveMeasurementAbbr) is a measurement that admits no refinement other than splitting its effects into proportional effects.
  Equivalently, each of its effects lies on an extreme ray of $E$\cite{BarnumEtAl2010,ShortWehner2010,KimuraNuidaImai2010}.
  Thus, the set of \PrimitiveMeasurementAbbrPlural{} is
  \begin{equation}\label{eq:app-pm-set}
    \PMMeasurementSet:=\biggl\{(t_i e_i)_{i=1}^r:r\in\mathbb N,\ e_i\in\ExtremeEffectSet,\ t_i>0,\ \sum_{i=1}^r t_ie_i=u\biggr\}.
  \end{equation}
  For $X\in\{\mathrm{\PrimitiveObservableAbbr},\mathrm{\PrimitiveMeasurementAbbr}\}$, we define
  \begin{equation}\label{eq:app-measurement-entropies}
    S_{X,\alpha}(\rho):=\inf_{M\in\mathfrak M_X}H_\alpha(M(\rho)).
  \end{equation}
  For the Shannon case $\alpha=1$, we use the notation $\ObsEntropySymbol:=S_{\mathrm{\PrimitiveObservableAbbr},1}$ and $\PMEntropySymbol:=S_{\mathrm{\PrimitiveMeasurementAbbr},1}$ as in the main text.
\end{definition}

The set of \PrimitiveMeasurementAbbrPlural{} is nonempty because $E=\cone\ExtremeEffectSet$ by Eq.~\eqref{eq:app-generators}, and each coefficient $t_i$ in Eq.~\eqref{eq:app-pm-set} satisfies $t_i=M_K(t_ie_i)\leq 1$.
Unlike \PrimitiveMeasurementAbbrPlural, which are defined by the requirement that each effect lie on an extreme ray of $E$, \PrimitiveObservableAbbrPlural{} are defined in terms of refinements within the class of \ObservablePlural.
In complex quantum theory, for instance, a rank-one projection-valued measure belongs to both classes, whereas a \PrimitiveMeasurementAbbr{} consisting of nonorthogonal rank-one effects need not be an \DistinguishingMeasurementAbbr.

\begin{lemma}\label{lem:app-entropy-continuity}
  For every $0<\alpha\leq\infty$, the function $S_{\mathrm{\PrimitiveObservableAbbr},\alpha}$ is continuous on $\Omega$ and satisfies
  \begin{equation}\label{eq:app-entropy-bound}
    0\leq S_{\mathrm{\PrimitiveObservableAbbr},\alpha}(\rho)\leq\log_2 N\qquad(\rho\in\Omega).
  \end{equation}
  In particular, it attains its maximum on $\Omega$.
\end{lemma}
\begin{proof}
  Fix $0<\alpha\leq\infty$.
  By Lemma~\ref{lem:app-observable-refinement}, for every $M\in\ObsMeasurementSet$ and $\rho\in\Omega$ we have
  \[
    0\leq S_{\mathrm{\PrimitiveObservableAbbr},\alpha}(\rho)
    \leq H_\alpha(M(\rho))\leq\log_2|M|\leq\log_2 N.
  \]

  Fix any norm $\norm{\cdot}$ on $V$ and define
  \[
    C_0:=\max_{e\in[0,u]_E}\max_{\norm{x}\leq1}|e(x)|.
  \]
  Compactness of $[0,u]_E$ and of the unit ball gives $C_0<\infty$.
  Writing $\norm{a}_1:=\sum_i|a_i|$ for the $\ell_1$ norm, for $M=(e_i)_{i=1}^{|M|}\in\ObsMeasurementSet$ and $\rho,\sigma\in\Omega$ we obtain
  \begin{equation}\label{eq:app-uniform-measurement-bound}
    \norm{M(\rho)-M(\sigma)}_1
    =\sum_{i=1}^{|M|}|e_i(\rho-\sigma)|
    \leq |M|C_0\norm{\rho-\sigma}\leq NC_0\norm{\rho-\sigma}.
  \end{equation}
  By padding the outcome distributions with zeros, we regard them as elements of $\Delta_N$ without changing their R\'enyi entropies or their $\ell_1$ distance.
  The function $H_\alpha$ is uniformly continuous on the compact simplex $\Delta_N$ for every $\alpha\in(0,\infty]$.
  Consequently, Eq.~\eqref{eq:app-uniform-measurement-bound} gives uniform continuity of $H_\alpha\circ M$ with a modulus independent of $M$.
  For two bounded families $(a_M)_M$ and $(b_M)_M$ indexed by the same nonempty set, taking infima in $b_M-D\leq a_M\leq b_M+D$, where $D:=\sup_M|a_M-b_M|$, yields $|\inf_M a_M-\inf_M b_M|\leq D$.
  In particular,
  \begin{align*}
    &|S_{\mathrm{\PrimitiveObservableAbbr},\alpha}(\rho)-S_{\mathrm{\PrimitiveObservableAbbr},\alpha}(\sigma)|\\
    &\qquad\leq\sup_{M\in\ObsMeasurementSet}|H_\alpha(M(\rho))-H_\alpha(M(\sigma))|\longrightarrow0
    \qquad(\norm{\rho-\sigma}\to0).
  \end{align*}
  This proves continuity of $S_{\mathrm{\PrimitiveObservableAbbr},\alpha}$, and compactness of $\Omega$ guarantees attainment of its maximum.
\end{proof}

\begin{lemma}\label{lem:app-purezero}
  For every pure state $\varphi\in\Omega$ and every $0<\alpha\leq\infty$, we have $S_{\mathrm{\PrimitiveObservableAbbr},\alpha}(\varphi)=0$.
\end{lemma}
\begin{proof}
  If $\Omega$ consists of a single state, every \PrimitiveObservableAbbr{} has one outcome by Lemma~\ref{lem:app-observable-refinement}, and its entropy vanishes.
  Otherwise, first suppose that $\varphi$ is an exposed point of $\Omega$.
  Choose $\ell\in V^*$ whose unique maximizer over $\Omega$ is $\varphi$.
  Since $u\in\Int E$, we can take $a>0$ sufficiently large that $\ell+au\in E\setminus\{0\}$ and define the effect
  \[
    h:=\frac{\ell+au}{M_K(\ell+au)}.
  \]
  Since $u(\rho)=1$ for $\rho\in\Omega$, we have
  \[
    M_K(h)=1,\qquad \operatorname*{argmax}_{\rho\in\Omega}h(\rho)=\{\varphi\}.
  \]
  Lemmas~\ref{lem:app-extract} and \ref{lem:app-observable-refinement} give $e\in\PIOEffectSet$ and $\sigma\in\Omega$ with $e\leq_E h$ and $e(\sigma)=1$.
  It follows that
  \[
    1=e(\sigma)\leq h(\sigma)\leq1
    \quad\Longrightarrow\quad \sigma=\varphi.
  \]
  Any \PrimitiveObservableAbbr{} containing $e$ therefore gives a deterministic distribution on $\varphi$, and $S_{\mathrm{\PrimitiveObservableAbbr},\alpha}(\varphi)=0$.

  For any $\varphi\in\operatorname{ext}\Omega$, Straszewicz's theorem (Theorem~18.6 of Ref.~\citenum{Rockafellar1970}) provides exposed points $\varphi_n\to\varphi$.
  By Lemma~\ref{lem:app-entropy-continuity},
  \[
    S_{\mathrm{\PrimitiveObservableAbbr},\alpha}(\varphi)
    =\lim_{n\to\infty}S_{\mathrm{\PrimitiveObservableAbbr},\alpha}(\varphi_n)=0.
  \]
\end{proof}

The reductions of these entropies to the classical and quantum entropies will also follow from the general comparison with spectral decompositions at the end of Appendix~\ref{app:common-structure}.
We restrict the R\'enyi order to $\alpha>0$ throughout these arguments because continuity on the closed probability simplex is used above.

\subsection{Capacity saturation and the \ReferenceStateAbbr}\label{app:capacity-saturation}
\begin{definition}[\ReferenceStateName]\label{def:app-uzi-state}
  A state $\omega\in\Omega$ is called a \ReferenceStateName{} (\ReferenceStateAbbr) if there exists a constant $c\in[0,1]$ such that
  \begin{equation}\label{eq:app-uzi-state-definition}
    e(\omega)=c\qquad(e\in\PIOEffectSet).
  \end{equation}
\end{definition}

For a finitely supported random selection $X$ of effects $e_x\in\PIOEffectSet$, let $Y$ be the binary test outcome, with $\Pr(Y=1\mid X=x)=e_x(\omega)$.
Then Eq.~\eqref{eq:app-uzi-state-definition} implies
\[
  \Pr(Y=1\mid X=x)=c=\Pr(Y=1)\quad(x\in\operatorname{supp}X),
  \qquad I(X:Y)=0.
\]
Conversely, if $I(X:Y)=0$ for every distribution of $X$, choosing a selection supported on any pair $e,f\in\PIOEffectSet$ with both probabilities positive gives $e(\omega)=f(\omega)$.
This proves the equivalence with the information-erasure property in the main text.

\begin{lemma}\label{lem:app-uz}
  If a \ReferenceStateAbbr{} exists, it is unique and belongs to $\ri\Omega$.
  Every \PrimitiveObservableAbbr{} then has exactly $N$ outcomes, and $f(\omega)=1/N$ for every $f\in\PIOEffectSet$.
  Set $b:=N\omega\in\Int K$ and define a linear functional $T$ on $V^*$ by $T(e):=e(b)$.
  The following relations hold:
  \begin{equation}\label{eq:app-uzi-state-trace}
    M_K(e)\leq T(e)\quad(e\in E),\qquad
    T(f)=M_K(f)=1\quad(f\in\PIOEffectSet).
  \end{equation}
  In particular, $\rho\leq_K b$ for every $\rho\in\Omega$.
  Moreover, $T(e)$ is an integer for every sharp effect $e$, and in any refinement of an \ObservableName{} into a \PrimitiveObservableAbbr, each effect $e$ of the original measurement is split into exactly $T(e)$ effects.
\end{lemma}
\begin{proof}
  Let $c$ be the common value in Eq.~\eqref{eq:app-uzi-state-definition}.
  For every $M\in\ObsMeasurementSet$, normalization gives $|M|c=1$, so $c>0$.
  By Lemma~\ref{lem:app-extract}, for every $e\in E\setminus\{0\}$ there exists $f\in\PIOEffectSet$ such that $M_K(e)f\leq_E e$.
  Evaluating this inequality at $\omega$ and using $f(\omega)=c>0$, we obtain
  \begin{equation}\label{eq:app-uzi-state-norm-bound}
    M_K(e)\leq\frac{e(\omega)}{c}.
  \end{equation}
  The inequality also holds for $e=0$.
  Applying Eq.~\eqref{eq:app-uzi-state-norm-bound} to the effects of an $N$-outcome \DistinguishingMeasurementAbbr{} $(e_j)_{j=1}^N$, each of which satisfies $M_K(e_j)=1$, gives
  \[
    Nc=c\sum_{j=1}^N M_K(e_j)\leq\sum_{j=1}^N e_j(\omega)=1.
  \]
  For every $M\in\ObsMeasurementSet$, Lemma~\ref{lem:app-observable-refinement} gives $1=|M|c\leq Nc$.
  Combining the two bounds on $Nc$, we obtain
  \[
    c=1/N,\qquad |M|=N\quad(M\in\ObsMeasurementSet).
  \]
  Equation~\eqref{eq:app-uzi-state-norm-bound} now yields $M_K(e)\leq T(e)$ for $e\in E$, while $T(f)=M_K(f)=1$ for $f\in\PIOEffectSet$ by the normalization and Lemma~\ref{lem:app-observable-refinement}.

  For every $e\in E\setminus\{0\}$, $e(\omega)\geq M_K(e)/N>0$.
  Equations~\eqref{eq:app-interior} and \eqref{eq:app-relative-interior} therefore imply $\omega\in\ri\Omega$.
  For any two \ReferenceStateAbbr{}s $\omega,\omega'$, Eq.~\eqref{eq:app-generators} gives
  \[
    f(\omega-\omega')=0\quad(f\in\ExtremeEffectSet)
    \quad\Longrightarrow\quad\omega=\omega'.
  \]

  For any $\rho\in\Omega$ and $e\in E$, Eq.~\eqref{eq:app-uzi-state-trace} gives
  \[
    e(b-\rho)=T(e)-e(\rho)\geq T(e)-M_K(e)\geq0.
  \]
  The bipolar theorem then yields $b-\rho\in K$.

  For an effect $e$ of an \ObservableName, let $e=\sum_{j=1}^s f_j$ be the decomposition induced by a \PrimitiveObservableAbbr{} refinement.
  Applying $T$ gives
  \[
    T(e)=\sum_{j=1}^s T(f_j)=s\in\mathbb N.
  \]
  Every nonzero sharp effect belongs to an \ObservableName{} $(e,u-e)$ (or $(u)$ if $e=u$) by Lemma~\ref{lem:app-sharp}, and Lemma~\ref{lem:app-observable-refinement} guarantees such a refinement.
  Together with $T(0)=0$, this proves integrality for every sharp effect.
\end{proof}

We call $T$ the generalized trace and refer to $T(e)$ for a sharp effect $e$ as its rank.
The generalized trace need not take integer values on arbitrary positive functionals.
Note that $b\in V$ and $u\in V^*$ are distinct objects unless an identification of $V$ and $V^*$ has been specified.

\begin{theorem}[Capacity saturation]\label{thm:app-saturation}
  For each $0<\alpha\leq\infty$ and $\omega\in\Omega$, the equality $S_{\mathrm{\PrimitiveObservableAbbr},\alpha}(\omega)=\log_2 N$ holds if and only if $\omega$ is a \ReferenceStateAbbr.
  Equivalently,
  \begin{equation}\label{eq:app-capacity-uzi-state-equivalence}
    \max_{\rho\in\Omega}S_{\mathrm{\PrimitiveObservableAbbr},\alpha}(\rho)=\log_2 N
    \quad\Longleftrightarrow\quad\text{a \ReferenceStateAbbr{} exists}.
  \end{equation}
  When capacity saturation holds, the maximizing state is unique.
\end{theorem}
\begin{proof}
  Suppose $S_{\mathrm{\PrimitiveObservableAbbr},\alpha}(\omega)=\log_2 N$.
  For every $M\in\ObsMeasurementSet$, the definition of the infimum and the outcome-number bound give
  \[
    \log_2 N\leq H_\alpha(M(\omega))\leq\log_2|M|\leq\log_2 N.
  \]
  All inequalities must be equalities. In particular, $|M|=N$, and equality in the R\'enyi entropy bound implies $M(\omega)=\ones/N$.
  Since $M$ was arbitrary, $\omega$ is a \ReferenceStateAbbr.
  Conversely, Lemma~\ref{lem:app-uz} gives $M(\omega)=\ones/N$ for every $M\in\ObsMeasurementSet$ if $\omega$ is a \ReferenceStateAbbr.
  Taking the infimum gives $S_{\mathrm{\PrimitiveObservableAbbr},\alpha}(\omega)=\log_2 N$.
  Existence of a maximizing state follows from Lemma~\ref{lem:app-entropy-continuity}, and uniqueness in the saturation case follows from Lemma~\ref{lem:app-uz}.
\end{proof}

\paragraph{Meaning of capacity saturation.}
For a \PrimitiveObservableAbbr{} $M$ with $r=|M|$ outcomes, the difference between the capacity bound and the Shannon entropy of its outcome distribution can be written as
\begin{equation}\label{eq:app-entropy-deficit}
  \log_2 N-H(M(\rho))=\log_2\frac{N}{r}+\bigl(\log_2 r-H(M(\rho))\bigr).
\end{equation}
Both terms on the right-hand side are nonnegative: the first measures the deficit in the number of outcomes relative to the capacity, and the second vanishes exactly when $M(\rho)$ is uniform.
Since $\log_2 N-\ObsEntropySymbol(\rho)$ is the supremum of the left-hand side of Eq.~\eqref{eq:app-entropy-deficit} over $\ObsMeasurementSet$, capacity saturation requires both terms to vanish for every \PrimitiveObservableAbbr{} simultaneously.
Theorem~\ref{thm:app-saturation} shows that these two requirements can be satisfied by a state if and only if a \ReferenceStateAbbr{} exists.

\subsection{Common structural results}\label{app:common-structure}
The proofs of the composition and regularity theorems use a common spectral decomposition theorem based on norm bounds for states and effects.
The proofs of the consistency and regularity theorems also use a reduction of common perfectly distinguishable decompositions to classical probability distributions.
We develop both results here, assuming unless otherwise specified that the GPT admits a \ReferenceStateAbbr{} $\omega$ and using $b$ and $T$ from Lemma~\ref{lem:app-uz}.

\begin{definition}[\ReferenceStateShort-compatible frames and decompositions]\label{def:app-frame}
  A \ReferenceStateShort-compatible frame consists of a family of states $(\sigma_i)_{i=1}^N$ and a \PrimitiveObservableAbbr{} $(e_i)_{i=1}^N$ satisfying
  \begin{equation}\label{eq:app-frame}
    e_i(\sigma_j)=\delta_{ij}\quad(i,j\in[N]),\qquad
    \sum_{i=1}^N\sigma_i=b.
  \end{equation}
  We call the frame pure if all $\sigma_i$ are pure states.
  We call a state decomposition $\rho=\sum_{i=1}^N\lambda_i\sigma_i$ with $\lambda\in\Delta_N$ compatible if the family $(\sigma_i)_{i=1}^N$ belongs to a \ReferenceStateShort-compatible frame.
  The coefficients of a compatible decomposition arranged in decreasing order are called its spectrum.
\end{definition}

We also refer to the state family of a \ReferenceStateShort-compatible frame as a frame when the \DistinguishingMeasurementAbbr{} is not explicitly needed.
This is consistent with the terminology in the main text, since any \DistinguishingMeasurementAbbr{} for a perfectly distinguishable family of $N$ states with uniform mixture $\omega$ is a \PrimitiveObservableAbbr{} by Lemmas~\ref{lem:app-uz} and \ref{lem:app-interior}.
Proposition~\ref{prop:app-spec} below shows that the spectrum of a state with a compatible decomposition is independent of the choice of that decomposition.

\subsubsection*{Inner-product spectral rigidity}
Let $V$ be equipped with a positive-definite inner product $\ip{\cdot}{\cdot}$.
For $e\in V^*$, we write $\widehat e\in V$ for its Riesz representative, i.e., the unique vector satisfying $e(x)=\ip{\widehat e}{x}$ for every $x\in V$.
The map $e\mapsto\widehat e$ is a linear isomorphism.
We say that $K$ is self-dual with respect to this inner product if $\{\widehat e:e\in E\}=K$, which need not hold for an arbitrary choice of inner product.
We use $\norm{x}:=\sqrt{\ip{x}{x}}$ for the norm induced by this inner product.

The common starting point of the composition and regularity proofs is an upper bound on the norms of states and Riesz representatives of normalized extreme effects.
Since all \PrimitiveObservableAbbr{} effects have generalized trace one, such bounds also constrain the norm of every \PrimitiveObservableAbbr{} effect and force equality in the Cauchy--Schwarz inequality when the effect takes the value one on a state.
Related approaches to spectral decompositions use order properties of atomic effects or spectral effect algebras\cite{Niestegge2024,JencovaPlavala}.
The following theorem combines this observation with the order-extraction property of Lemma~\ref{lem:app-extract} to obtain an orthonormal spectral decomposition and self-duality.

\begin{theorem}[Inner-product spectral rigidity]\label{thm:app-rigidity}
  Suppose that there exists a positive-definite inner product on $V$ such that
  \begin{equation}\label{eq:app-rigidity-assumptions}
    \norm{\rho}\leq1\quad(\rho\in\Omega),\qquad
    \norm{\widehat{e}}\leq1\quad(e\in\ExtremeEffectSet).
  \end{equation}
  Then the following statements hold.
  \begin{enumerate}[label=(\roman*)]
    \item The Riesz representative of the unit effect is $\widehat u=b$, and $K$ is self-dual with respect to the inner product.
    \item For every $e\in\PIOEffectSet$, the unique state on which $e$ takes the value one is $\widehat{e}$, and this state is pure.
    \item For every $x\in V$, there exist a pure \ReferenceStateShort-compatible frame $((\varphi_i)_{i=1}^N,(e_i)_{i=1}^N)$ and $\lambda\in\R^N$ satisfying
    \begin{equation}\label{eq:app-rigidity-frame}
      x=\sum_{i=1}^N\lambda_i\varphi_i,\qquad
      \ip{\varphi_i}{\varphi_j}=\delta_{ij},\qquad
      \widehat{e_i}=\varphi_i.
    \end{equation}
    The multiset of coefficients and, for each $a\in\R$, the partial sum $\sum_{i:\lambda_i=a}\varphi_i$ are independent of the choice of such a decomposition.
  \end{enumerate}
\end{theorem}
\begin{proof}
  \textbf{(1) Riesz representatives of \PrimitiveObservableAbbr{} effects.}
  By Eq.~\eqref{eq:app-generators}, any $e\in E$ admits a decomposition $e=\sum_i t_if_i$ with $t_i\geq0$ and $f_i\in\ExtremeEffectSet$.
  Using the triangle inequality, the norm bound in Eq.~\eqref{eq:app-rigidity-assumptions} and the identity $T(f_i)=1$, we obtain
  \[
    \norm{\widehat e}\leq\sum_i t_i\norm{\widehat{f_i}}\leq\sum_i t_i=T(e)\qquad(e\in E).
  \]
  For any $e\in\PIOEffectSet$, choose $\varphi\in\Omega$ such that $e(\varphi)=1$, which is possible by Lemma~\ref{lem:app-observable-refinement}.
  Combining the estimate with Eq.~\eqref{eq:app-uzi-state-trace} and the Cauchy--Schwarz inequality, we obtain
  \[
    1=e(\varphi)=\ip{\widehat{e}}{\varphi}\leq\norm{\widehat{e}}\norm{\varphi}\leq T(e)=1.
  \]
  All inequalities must be equalities, so
  \begin{equation}\label{eq:app-riesz-equality}
    \widehat{e}=\varphi,\qquad\norm{\widehat{e}}=\norm{\varphi}=1.
  \end{equation}
  In particular, $\varphi$ is uniquely determined by $e$.
  Since $\Omega$ is contained in the inner-product unit ball and that ball is strictly convex, $\varphi$ is an extreme point of $\Omega$.
  This proves statement (ii).
  For every $f\in\ExtremeEffectSet\subseteq\PIOEffectSet$, we now have
  \[
    \ip{b}{\widehat{f}}=T(f)=1=u(\widehat{f}).
  \]
  The Riesz representatives of $\ExtremeEffectSet$ span $V$ by Eq.~\eqref{eq:app-generators}, so the last identity implies $\widehat u=b$.
  In particular, $b$ belongs to the interior of the Riesz image of $E$, and $\norm{b}^2=u(b)=N$.
  For the remainder of this proof, we identify $V^*$ with $V$ through the Riesz isomorphism, writing $E$, $e$ and $M_K(h)$ for the image of the effect cone, the representative of an effect, and the maximum expectation value of the functional represented by $h$, respectively.
  Under this identification, $u$ is represented by $b$, but we have not yet proved that $K=E$.

  \textbf{(2) Orthogonal extraction.}
  Let $h\in E\setminus\{0\}$.
  Set $\mu_1:=M_K(h)>0$. By Lemma~\ref{lem:app-extract}, there exist $e_1\in\PIOEffectSet$ and $h_1\in E$ such that
  \[
    h=\mu_1e_1+h_1.
  \]
  Equation~\eqref{eq:app-riesz-equality} implies $e_1\in\Omega$ and $\norm{e_1}=1$.
  Since $h_1\in E$ and $\ip{h}{e_1}\leq M_K(h)$, we obtain
  \[
    0\leq\ip{h_1}{e_1}=\ip{h}{e_1}-\mu_1\leq0.
  \]
  Suppose inductively that the extraction has produced
  \[
    h=\sum_{i=1}^k\mu_i e_i+h_k,\qquad
    \mu_i>0,\ e_i\in\PIOEffectSet,\ h_k\in E,
    \qquad\ip{e_i}{e_j}=\delta_{ij},\quad\ip{h_k}{e_i}=0\quad(i,j\in[k]).
  \]
  If $h_k\ne0$, set $\mu_{k+1}:=M_K(h_k)>0$. By Lemma~\ref{lem:app-extract}, there exist $e_{k+1}\in\PIOEffectSet$ and $h_{k+1}\in E$ such that
  \[
    h_k=\mu_{k+1}e_{k+1}+h_{k+1}.
  \]
  Since $e_i\in K$ and $e_{k+1},h_{k+1}\in E$, for $i\in[k]$ we have
  \[
    0=\ip{h_k}{e_i}
    =\underbrace{\mu_{k+1}\ip{e_{k+1}}{e_i}}_{\geq0}
     +\underbrace{\ip{h_{k+1}}{e_i}}_{\geq0}.
  \]
  Therefore, $\ip{e_{k+1}}{e_i}=\ip{h_{k+1}}{e_i}=0$ for $i\in[k]$.
  The same bound as in the first extraction gives $0\leq\ip{h_{k+1}}{e_{k+1}}=\ip{h_k}{e_{k+1}}-\mu_{k+1}\leq0$, and Eq.~\eqref{eq:app-riesz-equality} gives $\norm{e_{k+1}}=1$.
  Since an orthonormal family has at most $\dim V$ elements, the extraction terminates with zero remainder, giving
  \begin{equation}\label{eq:app-orthogonal-extraction}
    h=\sum_{i=1}^r\mu_i e_i,\qquad \mu_i>0,\quad e_i\in\PIOEffectSet,\quad\ip{e_i}{e_j}=\delta_{ij}.
  \end{equation}
  By Eq.~\eqref{eq:app-uzi-state-trace}, $\ip{b}{e_i}=1$ for every $i$, so Bessel's inequality gives $r=\sum_i\ip{b}{e_i}^2\leq\norm{b}^2=N$.

  \textbf{(3) Complete frames and self-duality.}
  Fix $x\in V$. Since $b\in\Int E$ by step (1), for every sufficiently large $c>0$ we have $h:=x+cb\in\Int E$.
  For each such $c$, Eq.~\eqref{eq:app-orthogonal-extraction} gives a decomposition
  \[
    h=\sum_{i=1}^r\mu_i e_i,\qquad r\leq N,
  \]
  where $\mu_i>0$ and $(e_i)_{i=1}^r$ is an orthonormal family in $\PIOEffectSet$ (the decomposition may depend on $c$).
  Using $\ip{b}{e_i}=1$ and the Cauchy--Schwarz inequality for the coefficient vector, we obtain
  \begin{equation}\label{eq:app-frame-length}
    N\geq r\geq\frac{(\sum_i\mu_i)^2}{\sum_i\mu_i^2}
    =\frac{\ip{b}{x+cb}^2}{\norm{x+cb}^2}\longrightarrow N\qquad(c\to\infty).
  \end{equation}
  Now fix a sufficiently large $c$ so that Eq.~\eqref{eq:app-frame-length} gives $N\geq r>N-1$; hence $r=N$.
  Using $\ip{b}{e_i}=1$ and orthonormality, we obtain
  \[
    \norm{b-\sum_{i=1}^N e_i}^2=N-2N+N=0,
    \qquad\sum_{i=1}^N e_i=b.
  \]
  Thus, the effects $(e_i)$ and the states represented by the same vectors satisfy
  \[
    \ip{e_i}{e_j}=\delta_{ij},\qquad
    \frac1N\sum_{i=1}^N e_i=\omega\in\ri\Omega.
  \]
  Since $e_i\in E$ and $\sum_i e_i=b=\widehat u$ under the Riesz identification, $(e_i)$ is a measurement. By Lemma~\ref{lem:app-interior}, $(e_i)$ is a \PrimitiveObservableAbbr, and Eq.~\eqref{eq:app-riesz-equality} ensures purity of the associated states.
  Subtracting $cb$ from the decomposition gives
  \begin{equation}\label{eq:app-orthframe}
    x=\sum_{i=1}^N(\mu_i-c)e_i,\qquad\sum_{i=1}^N e_i=b.
  \end{equation}
  Set $\lambda_i:=\mu_i-c$.
  Since $e_i\in K\cap E$, Eq.~\eqref{eq:app-orthframe} gives
  \[
    x\in K\cup E\quad\Longrightarrow\quad
    \lambda_i=\ip{e_i}{x}\geq0\quad(i\in[N])
    \quad\Longrightarrow\quad x\in K\cap E.
  \]
  Thus, $K=E$ under the Riesz identification, proving self-duality and the existence of the decomposition in statement (iii).

  \textbf{(4) Uniqueness of the spectral decomposition.}
  Let $(e_i)_{i=1}^N$ and $(f_j)_{j=1}^N$ be two orthonormal families in $\Omega$ with $\sum_i e_i=\sum_j f_j=b$, and let $\lambda,\mu\in\R^N$ satisfy
  \[
    x=\sum_{i=1}^N\lambda_i e_i=\sum_{j=1}^N\mu_j f_j.
  \]
  Define $A_{ij}:=\ip{e_i}{f_j}$.
  Self-duality and the frame normalization give
  \[
    A_{ij}\geq0,\qquad\sum_j A_{ij}=1\quad(i\in[N]),\qquad\sum_i A_{ij}=1\quad(j\in[N]).
  \]
  Thus, $A$ is doubly stochastic.
  Taking inner products with the frame elements and using orthonormality gives
  \[
    \lambda=A\mu,\qquad \sum_i\lambda_i^2=\norm{x}^2=\sum_j\mu_j^2.
  \]
  Combining these identities with the row and column sums of $A$, we obtain
  \begin{align*}
    \sum_{i,j}A_{ij}(\lambda_i-\mu_j)^2
      &=\sum_i\lambda_i^2+\sum_j\mu_j^2-2\lambda^{\mathsf T}A\mu\\
      &=0.
  \end{align*}
  Therefore, $A_{ij}>0$ implies $\lambda_i=\mu_j$.
  For any $a\in\R$, let $I_a:=\{i:\lambda_i=a\}$ and $J_a:=\{j:\mu_j=a\}$.
  Using the row and column sums of $A$ and the fact that $A_{ij}$ vanishes whenever $\lambda_i\ne\mu_j$, we obtain
  \[
    |I_a|=\sum_{i\in I_a,\,j\in J_a} A_{ij}=|J_a|.
  \]
  The coefficients thus coincide as multisets, and orthonormality further gives
  \[
    \norm{\sum_{i\in I_a}e_i-\sum_{j\in J_a}f_j}^2
      =|I_a|+|J_a|-2\sum_{i\in I_a,\,j\in J_a}A_{ij}=0.
  \]
  This proves uniqueness of the partial sum associated with each coefficient value $a$ and completes the proof.
\end{proof}

\subsubsection*{Inheritance of spectral structure by faces}
The spectral decomposition in Theorem~\ref{thm:app-rigidity} also determines the structure of the faces of $K$, which will be used in the composition and self-composition arguments.
For the following lemma, only self-duality and the existence of orthonormal decompositions with a common frame sum are needed. We use the Riesz identification of the state and effect cones.

\begin{lemma}\label{lem:app-face}
  Independently of the existence of a \ReferenceStateAbbr, suppose that $K$ is self-dual with respect to an inner product, write $b=\widehat u$, and assume that every $x\in V$ admits an orthonormal decomposition
  \[
    x=\sum_{i=1}^N\lambda_i \sigma_i,\qquad
    \lambda_i\in\R,\quad \sigma_i\in\Omega,\quad
    \ip{\sigma_i}{\sigma_j}=\delta_{ij},\quad\sum_{i=1}^N \sigma_i=b.
  \]
  Let $z$ be a nonzero partial sum of the vectors in such an orthonormal frame.
  The exposed face $F_z:=K\cap(b-z)^\perp$ satisfies $z\in\ri F_z$ and is self-dual in $\Span F_z$ with respect to the restricted inner product.
  Every $x\in\Span F_z$ has a decomposition
  \begin{equation}\label{eq:app-face-frame}
    x=\sum_{i=1}^r\lambda_i \sigma_i,\qquad
    \lambda_i\in\R,\quad \sigma_i\in F_z\cap\Omega,\quad
    \ip{\sigma_i}{\sigma_j}=\delta_{ij},\quad\sum_{i=1}^r \sigma_i=z.
  \end{equation}
  In particular, the number of frame elements is independent of the decomposition and is given by $r=u(z)=\norm{z}^2$.
  The normalization functional on this face is the restriction of $u$, given by $x\mapsto\ip{z}{x}$ on $\Span F_z$.
  Moreover, every nonzero face of $K$ is of the form $F_z$ for such a partial sum $z$.
\end{lemma}
\begin{proof}
  Since $z$ is a partial sum of an orthonormal frame with sum $b$, we have
  \[
    z,b-z\in K,\qquad \ip{b-z}{z}=0,\qquad z\in F_z\setminus\{0\}.
  \]
  Choose a nonzero $h\in\ri F_z$ and decompose $h=\sum_{i=1}^N\mu_i \sigma_i$ as in the hypothesis. Since $K$ is self-dual, $\mu_i=\ip{h}{\sigma_i}\geq0$.
  Let $J:=\{i:\mu_i>0\}$.
  Since $h\in F_z$, its spectral decomposition satisfies
  \[
    0=\ip{b-z}{h}=\sum_i\mu_i\ip{b-z}{\sigma_i}.
  \]
  By self-duality, each summand is nonnegative. Therefore, we obtain
  \[
    \ip{b-z}{\sigma_i}=0,\qquad \ip{z}{\sigma_i}=\ip{b}{\sigma_i}=1\qquad(i\in J).
  \]
  On the other hand, $h\in\ri F_z$ and $z\in F_z$ imply that $h-\epsilon z\in F_z$ for some $\epsilon>0$.
  For each $i\notin J$, orthonormality and self-duality give
  \[
    0=\ip{h}{\sigma_i}\geq\epsilon\ip{z}{\sigma_i}\geq0.
  \]
  Combining the two cases, we obtain
  \[
    \ip{z}{\sigma_i}=\begin{cases}1&i\in J,\\0&i\notin J,\end{cases}
    \qquad u(z)=\ip{b}{z}=\sum_{i=1}^N\ip{\sigma_i}{z}=|J|.
  \]
  Since $z$ is itself a partial sum of an orthonormal frame, $\norm{z}^2=u(z)$.
  Consequently,
  \[
    \norm{z-\sum_{i\in J}\sigma_i}^2=\norm{z}^2-|J|=0,
  \]
  which proves $z=\sum_{i\in J}\sigma_i$.
  Since $h=\sum_{i\in J}\mu_i \sigma_i$ and $z=\sum_{i\in J}\sigma_i$ with $\mu_i>0$, we have
  \[
    (\min_{i\in J}\mu_i)z\leq_K h\leq_K(\max_{i\in J}\mu_i)z.
  \]
  Equation~\eqref{eq:app-minimal-face} thus gives $F_K(z)=F_K(h)=F_z$, and $z\in\ri F_z$.

  For arbitrary $x\in\Span F_z$, choose $c>0$ large enough that $x+cz\in\ri F_z$.
  Set $h:=x+cz$. Applying the preceding argument to this $h$, we obtain an orthonormal family $(\sigma_i)_{i=1}^r$ in $F_z\cap\Omega$ and positive coefficients $(\nu_i)_{i=1}^r$ such that
  \[
    x+cz=\sum_{i=1}^r\nu_i \sigma_i,\qquad z=\sum_{i=1}^r \sigma_i.
  \]
  Subtracting $cz$ and setting $\lambda_i:=\nu_i-c$ gives Eq.~\eqref{eq:app-face-frame}.
  Write $F_z^*$ for the dual within $\Span F_z$.
  For the decomposition in Eq.~\eqref{eq:app-face-frame}, orthonormality and $\sigma_i\in F_z$ give
  \[
    x\in F_z^*\quad\Longrightarrow\quad
    \lambda_i=\ip{x}{\sigma_i}\geq0\quad(i\in[r])
    \quad\Longrightarrow\quad x\in F_z.
  \]
  The reverse inclusion follows from self-duality of $K$ and $F_z\subseteq K$.
  Moreover, $u(x)=\ip{b}{x}=\ip{z}{x}$ for $x\in\Span F_z\subseteq(b-z)^\perp$.

  Finally, let $F$ be any nonzero face of $K$ and choose a nonzero $h\in\ri F$.
  In a decomposition $h=\sum_{i=1}^N\mu_i \sigma_i$ as in the hypothesis, self-duality implies that $\mu_i=\ip{h}{\sigma_i}\geq0$.
  Set $z:=\sum_{i:\mu_i>0}\sigma_i$.
  As in the preceding argument, $h$ and $z$ generate the same smallest face by Eq.~\eqref{eq:app-minimal-face}.
  Since $h\in\ri F$ and $z\in\ri F_z$, we conclude that $F=F_K(h)=F_K(z)=F_z$.
\end{proof}

The dual cone of a face in Lemma~\ref{lem:app-face} is always taken in its linear span.
No physical transformation that compresses the original system onto a face is assumed.

\subsubsection*{Classicalization of common perfectly distinguishable decompositions}
For real vectors $v,w$ of equal length $r$, we write $v\succ w$ if $v$ majorizes $w$, i.e.,
\begin{equation}\label{eq:app-majorization}
  \sum_{i=1}^k v_i^\downarrow\geq\sum_{i=1}^k w_i^\downarrow\quad(k=1,\ldots,r-1),\qquad
  \sum_{i=1}^r v_i=\sum_{i=1}^r w_i,
\end{equation}
where $v^\downarrow$ denotes the components of $v$ arranged in decreasing order, and similarly for $w$; the partial-sum condition is empty for $r=1$.
For probability vectors of different lengths, we first pad the shorter vector with zeros.
We use the standard facts that $v\succ Av$ for a doubly stochastic matrix $A$ and that $H_\alpha$ is Schur-concave for all $0<\alpha\leq\infty$, i.e., $v\succ w$ implies $H_\alpha(v)\leq H_\alpha(w)$ for probability vectors~\cite{MarshallOlkinArnold2011}.

Consider two states $\rho$ and $\omega$ with decompositions over the same perfectly distinguishable family of states $(\sigma_i)_{i=1}^m$,
\begin{equation}\label{eq:app-common-decomposition}
  \rho=\sum_{i=1}^m a_i\sigma_i,\qquad
  \omega=\sum_{i=1}^m c_i\sigma_i,\qquad
  a,c\in\Delta_m,\quad c_i>0\quad(i\in[m]).
\end{equation}
We call a pair of decompositions satisfying Eq.~\eqref{eq:app-common-decomposition} a common perfectly distinguishable decomposition; its constituent states need not be pure.

\begin{lemma}\label{lem:app-classical}
  Suppose that $\rho$ and the \ReferenceStateAbbr{} $\omega$ admit a common perfectly distinguishable decomposition as in Eq.~\eqref{eq:app-common-decomposition}, and let $(e_i)_{i=1}^m$ be an \DistinguishingMeasurementAbbr{} for $(\sigma_i)_{i=1}^m$.
  Then $(e_i)_{i=1}^m$ is an \ObservableName, $r_i:=T(e_i)=Nc_i$ is a positive integer for each $i$, and the probability vector
  \begin{equation}\label{eq:app-classical-vector}
    v:=\bigl(\underbrace{a_1/r_1,\ldots,a_1/r_1}_{r_1\text{ entries}},\ldots,
      \underbrace{a_m/r_m,\ldots,a_m/r_m}_{r_m\text{ entries}}\bigr)\in\Delta_N
  \end{equation}
  is the outcome distribution of some \PrimitiveObservableAbbr{} on $\rho$.
  For every measurement $M$ with $s:=|M|$ outcomes, there exists an $s\times N$ column-stochastic matrix $A$ satisfying
  \begin{equation}\label{eq:app-classical-channel}
    M(\rho)=Av,\qquad M(\omega)=A\ones/N.
  \end{equation}
  When $M$ is a \PrimitiveObservableAbbr, $A$ is doubly stochastic.
  In particular, $S_{\mathrm{\PrimitiveObservableAbbr},\alpha}(\rho)=H_\alpha(v)$ for $0<\alpha\leq\infty$, and $v$ majorizes the outcome distribution on $\rho$ of every \PrimitiveMeasurementAbbr.
\end{lemma}
\begin{proof}
  Since $\omega\in\ri\Omega$, Lemma~\ref{lem:app-interior} gives that $(e_i)_{i=1}^m$ is an \ObservableName.
  By Lemmas~\ref{lem:app-observable-refinement} and \ref{lem:app-uz}, there exists a \PrimitiveObservableAbbr{} refinement $(g_{i\ell})_{i\in[m],\,\ell\in[r_i]}$ satisfying $e_i=\sum_{\ell=1}^{r_i}g_{i\ell}$, where $r_i=T(e_i)$.
  By Lemma~\ref{lem:app-uz} and Eq.~\eqref{eq:app-common-decomposition},
  \[
    r_i=T(e_i)=N e_i(\omega)=N c_i\qquad(i\in[m]).
  \]
  For each effect of the refined measurement, we have
  \[
    0\leq g_{i\ell}(\sigma_j)\leq e_i(\sigma_j)=\delta_{ij},\qquad
    \frac1N=g_{i\ell}(\omega)=\sum_{j=1}^m c_jg_{i\ell}(\sigma_j)=c_i g_{i\ell}(\sigma_i).
  \]
  Consequently, $g_{i\ell}(\sigma_j)=\delta_{ij}/r_i$ and
  \[
    g_{i\ell}(\rho)=\sum_j a_jg_{i\ell}(\sigma_j)=a_i/r_i,
  \]
  which gives the vector $v$ in Eq.~\eqref{eq:app-classical-vector}.

  Form a list $(\eta_\ell)_{\ell=1}^N$ by repeating each state $\sigma_i$ exactly $r_i$ times in the order of the entries of $v$.
  Then the common decomposition is expressed as
  \[
    \rho=\sum_{\ell=1}^N v_\ell\eta_\ell,\qquad \omega=\frac1N\sum_{\ell=1}^N\eta_\ell.
  \]
  For any measurement $M=(f_j)_{j=1}^s$, define the $s\times N$ matrix $A$ by $A_{j\ell}:=f_j(\eta_\ell)$.
  Evaluating each measurement effect on these decompositions, we obtain Eq.~\eqref{eq:app-classical-channel}, and the normalization and positivity of the measurement give
  \begin{equation}\label{eq:app-classical-matrix}
    A\geq0,\qquad A^{\mathsf T}\ones=\ones,\qquad (A\ones)_j=T(f_j).
  \end{equation}
  Here $A\geq0$ denotes entrywise nonnegativity, and $A^{\mathsf T}\ones=\ones$ states that $A$ is column-stochastic.
  Indeed, the column sums are $u(\eta_\ell)=1$, and the row sums are $f_j(\sum_{\ell=1}^N\eta_\ell)=f_j(N\omega)=T(f_j)$.
  If $M\in\ObsMeasurementSet$, then $s=N$ and $T(f_j)=1$ for every $j$ by Lemma~\ref{lem:app-uz}.
  Equation~\eqref{eq:app-classical-matrix} implies that $A$ is doubly stochastic. Hence, $v\succ Av=M(\rho)$. By Schur concavity of R\'enyi entropy, we obtain
  \[
    H_\alpha(v)\leq H_\alpha(M(\rho)).
  \]
  The \PrimitiveObservableAbbr{} refinement constructed above attains this lower bound, so $S_{\mathrm{\PrimitiveObservableAbbr},\alpha}(\rho)=H_\alpha(v)$.

  If $M$ is a \PrimitiveMeasurementAbbr, each effect has the form $f_j=t_jg_j$ with $g_j\in\ExtremeEffectSet$ and $0<t_j\leq1$.
  Thus, $T(f_j)=t_j\leq1$, and Eq.~\eqref{eq:app-classical-matrix} gives $A\ones\leq\ones$ and $A^{\mathsf T}\ones=\ones$.
  For $J\subseteq[s]$ with $|J|=k\leq N$, define $d_\ell:=\sum_{j\in J}A_{j\ell}$.
  These bounds imply
  \[
    0\leq d_\ell\leq1,\qquad \sum_\ell d_\ell=\sum_{j\in J}T(f_j)\leq k.
  \]
  Since $v\geq0$, the maximum of $\sum_{\ell=1}^N d_\ell v_\ell$ over this polytope is attained by setting $d_\ell=1$ on the indices of the $k$ largest components of $v$ and $d_\ell=0$ elsewhere. Hence,
  \[
    \sum_{j\in J}(Av)_j=\sum_{\ell=1}^N d_\ell v_\ell\leq\sum_{\ell=1}^k v_\ell^\downarrow.
  \]
  For $k>N$, the corresponding bound after zero padding is one by normalization.
  Taking the largest $k$ components of $Av$ on the left-hand side proves $v\succ Av=M(\rho)$ after zero padding.
\end{proof}

For each integer $k\in\{0,\ldots,N\}$, define the function $L_k:V\to\R$ by
\begin{equation}\label{eq:app-Lk-definition}
  L_k(x):=\max_{\substack{e\in[0,u]_E\\ T(e)=k}}e(x).
\end{equation}
The feasible set is nonempty and compact: it contains $ku/N$ and is a closed subset of the compact effect interval $[0,u]_E$. Thus, the maximum is well defined.

\begin{proposition}\label{prop:app-spec}
  For any state $\rho$ admitting a compatible decomposition, the spectrum is independent of the choice of that decomposition.
  Denote this unique decreasingly ordered vector by $\lambda(\rho)$.
  For every integer $k\in\{0,\ldots,N\}$, its partial sums are given by
  \begin{equation}\label{eq:app-kyfan}
    \sum_{i=1}^k\lambda_i(\rho)=L_k(\rho).
  \end{equation}
\end{proposition}
\begin{proof}
  Let $\lambda,\mu\in\Delta_N$ be the coefficient vectors of two compatible decompositions of $\rho$.
  For each decomposition, $c_i=1/N$ and hence $r_i=Nc_i=1$, so the vector $v$ in Lemma~\ref{lem:app-classical} coincides with the corresponding coefficient vector.
  Applying the lemma to each decomposition with the distinguishing \PrimitiveObservableAbbr{} of the other frame, we obtain
  \[
    \lambda\succ\mu,\qquad\mu\succ\lambda.
  \]
  By the definition of majorization, these two relations imply
  \[
    \lambda^\downarrow=\mu^\downarrow.
  \]

  Let $\rho=\sum_{i=1}^N\lambda_i(\rho)\sigma_i$ be a compatible decomposition in decreasing order with distinguishing \PrimitiveObservableAbbr{} $(e_i)_{i=1}^N$.
  Fix $k\in\{0,\ldots,N\}$. For every $e\in[0,u]_E$ with $T(e)=k$, set $d_i:=e(\sigma_i)$.
  The frame identity gives $d\in[0,1]^N$ and $\sum_i d_i=e(b)=k$.
  Since the coefficients $\lambda_i(\rho)$ are in decreasing order, the maximum of $\sum_i\lambda_i(\rho)d_i$ over this polytope is attained at $d_i=1$ for $i\leq k$ and $d_i=0$ otherwise. Hence,
  \[
    e(\rho)=\sum_{i=1}^N\lambda_i(\rho)e(\sigma_i)\leq\sum_{i=1}^k\lambda_i(\rho).
  \]
  The effect $e_*:=\sum_{i=1}^k e_i$ satisfies $T(e_*)=k$ and $e_*(\rho)=\sum_{i=1}^k\lambda_i(\rho)$, thus attaining the upper bound and proving Eq.~\eqref{eq:app-kyfan}.
\end{proof}

Under the hypotheses of Theorem~\ref{thm:app-rigidity}, let $\lambda(x)$ denote the decreasingly ordered vector of the real spectral coefficients of $x\in V$. Then the variational identity extends to every $x\in V$:
\[
  \sum_{i=1}^k\lambda_i(x)=L_k(x)\qquad(k\in\{0,\ldots,N\}).
\]
Indeed, the same maximization over $e(\varphi_i)\in[0,1]$ with total weight exactly $k$ remains valid for real coefficients of either sign, and the sum of the first $k$ frame effects attains the bound.

The distinguishing \PrimitiveObservableAbbr{} of each pure \ReferenceStateShort-compatible frame obtained in Theorem~\ref{thm:app-rigidity} is also a \PrimitiveMeasurementAbbr. Indeed, each pure frame state $\varphi_i$ lies on an extreme ray of $K$. By self-duality and $\widehat e_i=\varphi_i$, the corresponding effect $e_i$ lies on an extreme ray of $E$.
For every state $\rho$, applying Lemma~\ref{lem:app-classical} to a spectral decomposition from Theorem~\ref{thm:app-rigidity}, with $c_i=1/N$ and $r_i=1$, therefore gives
\begin{equation}\label{eq:app-rigidity-entropy-agreement}
  S_{\mathrm{\PrimitiveObservableAbbr},\alpha}(\rho)=S_{\mathrm{\PrimitiveMeasurementAbbr},\alpha}(\rho)=H_\alpha(\lambda(\rho))\qquad(0<\alpha\leq\infty).
\end{equation}
Indeed, the lemma establishes the equality for \ObsEntropyName{} and, together with Schur concavity, gives the same lower bound for \PMEntropyName. The distinguishing \PrimitiveObservableAbbr{} of the spectral frame is also a \PrimitiveMeasurementAbbr{} and attains this bound.

\paragraph{Classical and quantum reductions.}
For completeness, we verify that the hypotheses of Theorem~\ref{thm:app-rigidity} hold in the standard classical and complex quantum models, so Eq.~\eqref{eq:app-rigidity-entropy-agreement} establishes the reductions asserted in the main text.
In the classical model $K=\R_{\geq0}^d$, $u(x)=\sum_i x_i$, write $\epsilon_i$ for the coordinate vectors.
Lemma~\ref{lem:app-sharp} gives disjoint coordinate supports for effects of \ObservablePlural; normalization then fixes their nonzero coordinates to one.
Hence, up to permutations, the unique \PrimitiveObservableAbbr{} consists of the coordinate effects, and $\omega=d^{-1}\sum_i\epsilon_i$ is a \ReferenceStateAbbr.
Under the Euclidean inner product, the Riesz representatives of the coordinate effects are precisely the coordinate vectors $\epsilon_i$.
For the Euclidean inner product,
\[
  \norm{\rho}^2=\sum_i\rho_i^2\leq(\sum_i\rho_i)^2=1,
  \qquad \norm{\epsilon_i}=1.
\]
The normalized extreme effects are precisely the coordinate effects, so Eq.~\eqref{eq:app-rigidity-entropy-agreement} applies with $\lambda(\rho)=\rho^\downarrow$.

For a quantum system, $V=\Herm(d)$, $K=\PSD_d$ and $u(X)=\Tr X$.
The characterization of complete intersubjectivity in Ref.~\citenum{Intersubjectivity} identifies \PrimitiveObservableAbbrPlural{} with rank-one projection-valued measures, so $I_d/d$ is a \ReferenceStateAbbr.
Under the Hilbert--Schmidt inner product $\ip{X}{Y}=\Tr(XY)$, every density matrix has norm at most one and the Riesz representatives of normalized extreme effects are rank-one projections of norm one.
Every density matrix admits an eigenvalue decomposition in an orthonormal basis, and its rank-one projections and their associated effects form a pure \ReferenceStateShort-compatible frame.
Applying Eq.~\eqref{eq:app-rigidity-entropy-agreement} to this frame recovers the quantum R\'enyi entropy of the eigenvalue distribution and the von Neumann entropy for $\alpha=1$.

\section{Proof of the quantum composition theorem}\label{app:composition}
The proof of Theorem~\ref{thm:local} proceeds in three stages.

First, we reduce the entropic characterization to a geometric classification problem. The norm bound for block-positive matrices verifies the hypotheses of the inner-product spectral rigidity theorem (Theorem~\ref{thm:app-rigidity}) whenever capacity saturation holds. Consequently, the composition cone is HS self-dual and admits orthonormal spectral decompositions (Lemma~\ref{lem:app-localrigidity}).

Second, we classify two-qubit composition cones with this spectral structure. Although each frame element must be either a rank-one projector or its partial transpose (Lemma~\ref{lem:app-two-types}), this elementwise characterization does not exclude frames containing both types of elements. To address this issue, we use the dimension theory of semialgebraic sets to show that the set of matrices admitting decompositions over frames of neither type or both types is contained in a closed exceptional set of codimension at least two (Lemma~\ref{lem:app-thin}). This codimension bound, rather than merely the generic absence of mixed-type decompositions, is essential: together with spectral uniqueness, the connectedness of the complement of the exceptional sets forces a single frame type throughout the theory (Lemma~\ref{lem:app-connected} and Proposition~\ref{prop:app-22}).

Third, we extend the classification to arbitrary finite-dimensional bipartite quantum systems. The spectral structure is inherited by local two-qubit faces (Lemma~\ref{lem:app-localface}). A second connectedness argument, now on the space of local isometric embeddings, ensures that all these faces have the same type (Lemma~\ref{lem:app-orientation}). The resulting 2-block positivity constraints, together with the HS norm equality for frame elements, then determine the entire composition cone (Lemma~\ref{lem:app-2bp}).

These arguments require neither self-duality as an initial assumption nor invariance of the composition cone under local unitary transformations. Finally, we establish the converse implication and the uniform entropy gap, and compare the characterization with that based on \PMEntropyName.

\subsection{Locally quantum systems and their information capacity}\label{app:local-quantum-setting}
Let the local Hilbert spaces be $\C^m$ and $\C^n$, where $m,n\geq1$, and set $D:=mn$.
We use $\Herm(d)=\{X\in\C^{d\times d}:X=X^\dagger\}$ for the real vector space of Hermitian matrices, where $\dagger$ denotes the conjugate transpose, and $\PSD_d=\{X\in\Herm(d):X\geq0\}$ for the positive semidefinite cone.
Here, $X\geq0$ means that $X$ is positive semidefinite, and $I_d$ denotes the identity matrix on $\C^d$.
We omit the dimension subscript when the dimension is clear from the context.
By local tomography (see Eq.~\eqref{eq:app-composite-space} and Sec.~3.1 of Ref.~\citenum{BarnumWilce2014}), the composite vector space is identified with $V=\Herm(D)$, and its unit effect is $u(X)=\Tr X$.
Throughout this section, we identify $V^*$ with $V$ through the Hilbert--Schmidt (HS) inner product
\begin{equation}\label{eq:app-hs}
  \ip{X}{Y}=\Tr(XY),\qquad \norm{X}_2=\sqrt{\Tr X^2}\quad(X,Y\in\Herm(D)).
\end{equation}
Under this identification, the dual cone $E=K^*$ consists of Hermitian matrices, and the evaluation of an effect $e$ on a state $\rho$ is $\Tr(e\rho)$.
The minimal and maximal tensor products in Definition~\ref{def:app-admissible-composition} are the separable cone and the block-positive cone, respectively, given by
\begin{align}\label{eq:app-local-cones}
  \SEP&=\cone\{A\otimes B:A\in\PSD_m,\ B\in\PSD_n\},\nonumber\\
  \BP&=\SEP^*=\{X\in\Herm(D):\langle a\otimes c,X(a\otimes c)\rangle\geq0\text{ for all }a\in\C^m,\ c\in\C^n\}.
\end{align}
The inner product on the complex Hilbert space is taken to be conjugate-linear in its first argument.
An admissible composition cone satisfies $\SEP\subseteq K\subseteq\BP$, and duality gives the same inclusions for $E$.
We write $\Omega_K=\{\rho\in K:\Tr\rho=1\}$ for the normalized state space.
The trace-one sections and entropy functions are indexed by $K$ whenever we compare different admissible composition cones.

For a unit vector $v$, let $P_v:=vv^\dagger$ denote the rank-one orthogonal projector onto its span.
We call a projector of the form $P_a\otimes P_c$ a product projector, and call a basis formed by tensor products of two local orthonormal bases a product basis.
The partial transpose on the second subsystem, with respect to a fixed local orthonormal basis, is denoted by $\Gamma=\id\otimes(\cdot)^{\mathsf T}$.
This is a real-linear involution that preserves the HS inner product, trace and identity, and maps $\SEP$ and $\BP$ onto themselves.
We use the term coPSD for the cone $\Gamma(\PSD)$.
A matrix $X$ is said to have positive partial transpose (PPT) if both $X$ and $\Gamma(X)$ belong to $\PSD$.
For a bipartite unit vector $v$, its Schmidt decomposition is $v=\sum_j s_j a_j\otimes c_j$, where $(a_j)$ and $(c_j)$ are local orthonormal families and the Schmidt coefficients $s_j$ are positive with $\sum_j s_j^2=1$.
The number of these coefficients is its Schmidt rank.
For a unit vector $v$ of Schmidt rank at most two and $m,n\geq2$, write $v=s_1a_1\otimes c_1+s_2a_2\otimes c_2$ using local orthonormal pairs (allowing $s_2=0$ in the rank-one case). On the four-dimensional space spanned by $a_i\otimes\overline c_j$ for $i,j\in[2]$, $\Gamma(P_v)$ has spectrum
\begin{equation}\label{eq:app-schmidt-pt-spectrum}
  \{s_1^2,s_2^2,s_1s_2,-s_1s_2\}.
\end{equation}
Indeed, in the basis $a_i\otimes\overline c_j$ ($i,j\in[2]$), the diagonal vectors have eigenvalues $s_i^2$, and the off-diagonal pair forms a $2\times2$ block with off-diagonal entries $s_1s_2$ and zero diagonal. The operator vanishes on the orthogonal complement of this space. In particular, a rank-one projector in a two-qubit system is PPT if and only if it is a product projector.

\begin{lemma}\label{lem:app-localrigidity}
  Every admissible composition cone of two quantum systems has information capacity $N=D$.
  If capacity saturation holds, the unique \ReferenceStateAbbr{} is $I_D/D$, and the conclusions of Theorem~\ref{thm:app-rigidity} hold for the HS inner product.
\end{lemma}
\begin{proof}
  The information capacity of bipartite locally quantum systems is determined in Proposition~4.5 of Ref.~\citenum{Yoshida2021}. In particular, $N=D$ for $m,n\geq2$. The proof, based on the bipartite separable-ball theorem of Gurvits and Barnum\cite{GB}, also establishes the norm bound
  \begin{equation}\label{eq:app-bp-norm}
    \norm{X}_2\leq\Tr X\qquad(X\in\BP).
  \end{equation}
  If one local dimension is one, $\SEP=\BP=\PSD_D$ and both conclusions follow from the ordinary quantum capacity and the inequality $\norm{X}_2\leq\Tr X$ for positive semidefinite matrices.
  In particular, every $\rho\in\Omega_K$ satisfies $\norm{\rho}_2\leq1$.
  For an effect $e$ with $M_K(e)=1$, the Cauchy--Schwarz inequality and Eq.~\eqref{eq:app-bp-norm} give
  \begin{equation}\label{eq:app-certain-trace}
    1=M_K(e)=\max_{\rho\in\Omega_K}\Tr(e\rho)\leq\norm{e}_2\leq\Tr e.
  \end{equation}
  For any product basis $(v_i)_{i=1}^D$, the corresponding projectors belong to $\SEP\subseteq K\cap E$ and satisfy $\Tr(P_{v_i}P_{v_j})=\delta_{ij}$. As they sum to $I_D$, they are perfectly distinguishable states with the \DistinguishingMeasurementAbbr{} $(P_{v_i})_{i=1}^D$.
  By the separable-ball theorem,
  \[
    \frac1D\sum_i P_{v_i}=I_D/D\in\ri\Omega_K.
  \]
  Since $D=N$, Lemma~\ref{lem:app-interior} therefore implies that every product basis measurement is a \PrimitiveObservableAbbr.

  Suppose that capacity saturation holds, and let $\omega$ be the \ReferenceStateAbbr{} given by Theorem~\ref{thm:app-saturation}.
  Every product projector is an effect of a product basis measurement, which is a \PrimitiveObservableAbbr{} by the preceding argument.
  By Lemma~\ref{lem:app-uz}, we have
  \[
    \Tr((P_a\otimes P_c)\omega)=\frac1D=\Tr((P_a\otimes P_c)I/D)
  \]
  for every pair of local unit vectors $a,c$.
  Since rank-one projectors span each local Hermitian matrix space, $\Span\{P_a\otimes P_c:\norm{a}=\norm{c}=1\}=\Herm(D)$. The preceding identities therefore imply $\omega=I_D/D$.
  By Lemma~\ref{lem:app-extract}, $\ExtremeEffectSet\subseteq\PIOEffectSet$. Hence, Lemma~\ref{lem:app-uz} and $\omega=I_D/D$ imply that every $e\in\ExtremeEffectSet$ satisfies
  \[
    1=D\Tr(e\omega)=\Tr e.
  \]
  Applying Eq.~\eqref{eq:app-bp-norm} to the states and normalized extreme effects, we obtain
  \[
    \norm{\rho}_2\leq1\quad(\rho\in\Omega_K),\qquad\norm{e}_2\leq1\quad(e\in\ExtremeEffectSet).
  \]
  These are precisely the hypotheses of Theorem~\ref{thm:app-rigidity}, since the Riesz representative of an effect in the HS identification is the matrix representing that effect. Therefore, all the conclusions of Theorem~\ref{thm:app-rigidity} hold for the HS inner product.
\end{proof}

\subsection{Classification of capacity-saturating composition cones}\label{app:composition-classification}
The preceding lemma reduces the classification problem to a geometric one.
In the following classification, we assume that $\SEP\subseteq K\subseteq\BP$, that $K=K^*$ with respect to the HS inner product, and that every $X\in\Herm(D)$ admits an orthonormal decomposition
\begin{equation}\label{eq:app-localframe}
  X=\sum_{i=1}^D\lambda_i P_i,\qquad
  \lambda_i\in\R,\quad P_i\in\Omega_K,\quad
  \Tr(P_iP_j)=\delta_{ij},\quad\sum_{i=1}^D P_i=I_D.
\end{equation}
We refer to a family $(P_i)_{i=1}^D$ satisfying the conditions on the $P_i$ in Eq.~\eqref{eq:app-localframe} as an orthonormal frame of $K$.
Here, the matrices $P_i$ are not assumed to be projectors; the notation $P_v$ with a vector subscript is reserved for an ordinary rank-one projector.
By Lemma~\ref{lem:app-localrigidity}, every capacity-saturating cone has this structure.
We first classify the cones satisfying these conditions when $m=n=2$.

\subsubsection*{Orthonormal frames of two-qubit systems}
\begin{lemma}\label{lem:app-two-types}
In a $2\times2$ system, a matrix $X\in\BP$ satisfies $\Tr X=\norm{X}_2=1$ if and only if there exists a unit vector $\psi\in\C^2\otimes\C^2$ such that
  \[
    X=P_\psi\quad\text{or}\quad X=\Gamma(P_\psi).
  \]
\end{lemma}
\begin{proof}
  The Peres--Horodecki criterion\cite{Peres,Horodecki} and St{\o}rmer's decomposability theorem\cite{Stormer} (under the Choi correspondence) give, respectively,
  \begin{equation}\label{eq:app-22-decomposable}
    \SEP=\PSD\cap\Gamma(\PSD),\qquad\BP=\PSD+\Gamma(\PSD).
  \end{equation}
  Consequently, the trace-one section of $\BP$ is the convex hull of rank-one projectors and their partial transposes. All these generators have unit HS norm. By strict convexity of the HS unit ball, a convex combination of these generators has unit HS norm if and only if all generators appearing with positive weight coincide. This proves the assertion.
\end{proof}

In a two-qubit system, an orthonormal frame is of PSD type if $P_i\in\PSD$ for all $i\in[4]$, and of coPSD type if $P_i\in\Gamma(\PSD)$ for all $i\in[4]$.
By Lemma~\ref{lem:app-two-types}, every element of an orthonormal frame is either a rank-one projector or its partial transpose.
By that lemma and the PPT criterion for rank-one projectors (Eq.~\eqref{eq:app-schmidt-pt-spectrum}), a frame element belongs to both cones if and only if it is a product projector.
If three elements of a frame belong to $\PSD$, they are mutually orthogonal rank-one projectors, and their sum subtracted from $I_4$ is the remaining rank-one projector.
Such a frame is therefore of PSD type.
Applying the same argument after partial transposition shows that a frame with three elements in $\Gamma(\PSD)$ is of coPSD type.
Consequently, a frame of neither type has, after relabeling its elements, the form
\[
  (P_{v_1},P_{v_2},\Gamma(P_{v_3}),\Gamma(P_{v_4})).
\]
Let $\mathcal F_{2,2}$ denote the set of all quadruples of this form, with unit vectors $v_i\in\C^2\otimes\C^2$, whose elements are HS orthonormal and sum to $I_4$.
We do not require the elements of these quadruples to belong to a particular cone $K$.
In particular, $\mathcal F_{2,2}$ includes every orthonormal frame consisting entirely of product projectors.
This larger family is introduced to control both the matrices admitting decompositions over frames of neither type and those admitting decompositions over frames of both types.

To bound the size of the set of matrices generated by such frames, we use the dimension theory of semialgebraic sets.
A semialgebraic set is a set specified by a finite Boolean combination of polynomial equalities and inequalities over the real numbers, and its dimension is the largest real dimension of the smooth strata of a semialgebraic stratification (see Secs.~2.1, 2.3 and 2.8 of Ref.~\citenum{BCR}).
We use the Tarski--Seidenberg theorem and the standard dimension inequalities for semialgebraic maps $f:X\to Y$, namely $\dim f(X)\leq\dim X$ and $\dim X\leq\dim f(X)+\sup_{y\in f(X)}\dim f^{-1}(y)$ (see Secs.~2.2 and 2.8 of Ref.~\citenum{BCR}).
The complex projective space $\CP^k$ parametrizes complex lines in $\C^{k+1}$ and has real dimension $2k$.

Our aim is not merely to show that mixed-type decompositions are nongeneric, but to ensure that the exceptional set does not disconnect the ambient space. For this purpose, we establish a codimension bound of at least two in $\Herm(4)$, which has real dimension $16$.

\begin{lemma}\label{lem:app-thin}
  The set
  \begin{equation}\label{eq:app-mixed-set}
    \mathcal H:=\Bigl\{\sum_{i=1}^4\lambda_iP_i:(P_i)_{i=1}^4\in\mathcal F_{2,2},\ \lambda\in\R^4\Bigr\}
  \end{equation}
  is a closed semialgebraic subset of $\Herm(4)$ with $\dim_{\R}\mathcal H\leq14$.
\end{lemma}
\begin{proof}
  Fix $(P_{v_1},P_{v_2},\Gamma(P_{v_3}),\Gamma(P_{v_4}))\in\mathcal F_{2,2}$ and set $R:=P_{v_1}+P_{v_2}$ and $S:=P_{v_3}+P_{v_4}$.
  By the orthonormality and normalization of the frame,
  \[
    R^2=R,\qquad S^2=S,\qquad \Tr R=\Tr S=2,\qquad \Gamma(S)=I_4-R\in\PSD.
  \]
  Thus, $S$ is PPT, and $S\in\SEP$ by Eq.~\eqref{eq:app-22-decomposable}.

  \textbf{(1) Structure of rank-two separable projectors.}
  By Lemma~1 of Ref.~\citenum{ChitambarDuanHsieh2014}, the range of a rank-two separable projector in a two-qubit system admits an orthonormal basis of product vectors. Consequently, there exist local unit vectors $a,a',c,c'$ such that
  \begin{equation}\label{eq:app-ranktwo-separable}
    S=P_a\otimes P_c+P_{a'}\otimes P_{c'},\qquad
    \langle a,a'\rangle\langle c,c'\rangle=0.
  \end{equation}

  \textbf{(2) Dimension bound.}
  Let $\mathcal S$ be the set of projectors $S$ obtained from frames in $\mathcal F_{2,2}$. The relevant sets and maps are semialgebraic. Indeed, rank-one orthogonal projectors are described by the polynomial conditions $P=P^\dagger$, $P^2=P$ and $\Tr P=1$ in real coordinates. Partial transposition, the frame conditions, the map extracting $S$, and the map $((P_i),\lambda)\mapsto\sum_i\lambda_iP_i$ are polynomial in these coordinates. The Tarski--Seidenberg theorem therefore ensures that their relevant images, including $\mathcal S$ and $\mathcal H$, are semialgebraic (see Sec.~2.2 of Ref.~\citenum{BCR}).

  In the case $\langle a,a'\rangle=0$, the line $[a']$ is determined by $[a]$; the projector $S$ is therefore parametrized by $([a],[c],[c'])\in(\CP^1)^3$.
  Representing the complex lines by their rank-one projectors, this parametrization is the polynomial map
  \[
    (P_a,P_c,P_{c'})\longmapsto P_a\otimes P_c+(I_2-P_a)\otimes P_{c'}.
  \]
  The same bound holds when $\langle c,c'\rangle=0$, with the two subsystems interchanged.
  Since $\mathcal S$ is contained in the union of the images of the two parametrizations, we have
  \[
    \dim_{\R}\mathcal S\leq\dim_{\R}(\CP^1)^3=6.
  \]
  In contrast, the space of all rank-two projectors on $\C^4$, identified with the complex Grassmannian of two-dimensional subspaces, has real dimension $2\cdot2(4-2)=8$. The separability constraint on $S$ thus reduces the dimension bound by at least two.

  For fixed $S\in\mathcal S$, $R=I_4-\Gamma(S)$ is also fixed. Each ordered orthogonal rank-one decomposition of $R$ or $S$ is determined by a complex line in its two-dimensional range and is thus parametrized by $\CP^1$.
  The fibre of the map $\mathcal F_{2,2}\to\mathcal S$ corresponds to a semialgebraic subset of $\CP^1\times\CP^1$, subject to the additional cross-orthogonality conditions $\Tr(P_{v_i}\Gamma(P_{v_j}))=0$ for $i\in\{1,2\}$ and $j\in\{3,4\}$. Hence, each fibre has real dimension at most four.
  Applying the dimension inequality for the fibres of the map from $\mathcal F_{2,2}$ to $S$ gives
  \begin{align*}
    \dim_{\R}\mathcal F_{2,2}&\leq6+2+2=10,\\
    \dim_{\R}\mathcal H&\leq\dim_{\R}(\mathcal F_{2,2}\times\R^4)\leq14.
  \end{align*}

  \textbf{(3) Closedness.}
  The set $\mathcal F_{2,2}$ is compact, since the sets of rank-one projectors and their partial transposes are compact and the orthonormality and normalization conditions are closed.
  Let $X_j=\sum_{i=1}^4\lambda_{ji}P_{ji}\in\mathcal H$ with $X_j\to X$.
  By orthonormality,
  \[
    \sum_{i=1}^4\lambda_{ji}^2=\norm{X_j}_2^2.
  \]
  Since $X_j\to X$, the sequence of coefficient vectors $(\lambda_j)_j$, where $\lambda_j:=(\lambda_{j1},\ldots,\lambda_{j4})$, is bounded.
  By compactness of $\mathcal F_{2,2}$ and boundedness of the coefficients, pass to a subsequence with $P_{ji}\to P_i$ and $\lambda_{ji}\to\lambda_i$ for every $i$.
  Taking limits gives $(P_i)\in\mathcal F_{2,2}$ and $X=\sum_i\lambda_iP_i\in\mathcal H$.
\end{proof}

We use the following topological consequence of the dimension inequalities for semialgebraic sets.

\begin{lemma}\label{lem:app-connected}
  If a closed semialgebraic subset $Z\subseteq\R^d$ has dimension at most $d-2$, then $\R^d\setminus Z$ is dense and path-connected.
\end{lemma}
\begin{proof}
  By Lemma~8.1 of Ref.~\citenum{Jelonek2002}, $\R^d\setminus Z$ is connected. Since $Z$ is closed, its complement is an open connected subset of $\R^d$ and hence path-connected. Density follows from $\dim Z<d$, since a lower-dimensional semialgebraic set has empty interior (see Sec.~2.8 of Ref.~\citenum{BCR}).
\end{proof}

\begin{proposition}\label{prop:app-22}
  If $m=n=2$ and an admissible composition cone $K$ is HS self-dual and admits the orthonormal decompositions in Eq.~\eqref{eq:app-localframe}, then $K=\PSD_4$ or $K=\Gamma(\PSD_4)$.
\end{proposition}
\begin{proof}
  \textbf{(1) Exceptional sets and connectedness.}
  Let $\mathcal D\subseteq\Herm(4)$ be the set of Hermitian matrices with repeated eigenvalues. The discriminant of the characteristic polynomial vanishes exactly on $\mathcal D$, so $\mathcal D$ is a closed real algebraic set. By the von Neumann--Wigner codimension theorem\cite{vonNeumannWigner1929} (see also Sec.~2.1 of Ref.~\citenum{FrankEtAl2026}),
  \[
    \dim_{\R}\mathcal D=16-3=13.
  \]
  Together with Lemma~\ref{lem:app-thin}, this implies that $\mathcal H\cup\mathcal D$ is a closed semialgebraic set of real dimension at most $14$. Hence, by Lemma~\ref{lem:app-connected}, the set
  \[
    \mathcal G:=\Herm(4)\setminus(\mathcal H\cup\mathcal D)
  \]
  is dense and path-connected.

  \textbf{(2) Cover by two closed sets.}
  Let $\mathcal F_+(K)$ and $\mathcal F_-(K)$ be the families of PSD-type and coPSD-type orthonormal frames of $K$, respectively, and define
  \[
    \mathcal A_\pm:=\Bigl\{\sum_{i=1}^4\lambda_iP_i:(P_i)\in\mathcal F_\pm(K),\ \lambda\in\R^4\Bigr\}.
  \]
  Both frame families are compact by closedness of $K$ and the frame conditions and by compactness of rank-one projectors and their partial transposes.
  The bounded-coefficient argument in the proof of Lemma~\ref{lem:app-thin} then shows that both $\mathcal A_+$ and $\mathcal A_-$ are closed.
  Every $X\in\mathcal G$ admits a decomposition as in Eq.~\eqref{eq:app-localframe}.
  If its frame were neither of PSD type nor of coPSD type, the frame would belong to $\mathcal F_{2,2}$ after relabeling, implying $X\in\mathcal H$. This contradicts the definition of $\mathcal G$. Thus, every $X\in\mathcal G$ belongs to either $\mathcal A_+$ or $\mathcal A_-$, and we obtain
  \begin{equation}\label{eq:app-G-cover}
    \mathcal G=(\mathcal G\cap\mathcal A_+)\cup(\mathcal G\cap\mathcal A_-).
  \end{equation}

  \textbf{(3) Disjointness by spectral uniqueness.}
  We show that the two sets in Eq.~\eqref{eq:app-G-cover} are disjoint.
  Suppose that $X\in\mathcal G\cap\mathcal A_+\cap\mathcal A_-$, with decompositions $X=\sum_i\lambda_iP_i=\sum_j\mu_jQ_j$ over PSD-type and coPSD-type frames, respectively.
  The coefficients $\lambda_i$ are the ordinary eigenvalues of $X$ and are distinct because $X\notin\mathcal D$.
  The uniqueness argument in step (4) of Theorem~\ref{thm:app-rigidity} applies to these orthonormal frames, since it uses only self-duality, orthonormality, normalization of the frame elements, and the common frame sum. In particular, the coefficient multisets coincide, and the sums of frame elements corresponding to each coefficient are independent of the decomposition. Since the coefficients $\lambda_i$ are distinct, we obtain, after relabeling,
  \[
    \lambda_i=\mu_i,\qquad P_i=Q_i\qquad(i\in[4]).
  \]
  Each common frame element is thus a rank-one projector belonging to both $\PSD$ and $\Gamma(\PSD)$. By the PPT criterion (Eq.~\eqref{eq:app-22-decomposable}), it is separable and hence a product projector. Consequently, $(P_i)\in\mathcal F_{2,2}$, which implies $X\in\mathcal H$, contradicting $X\in\mathcal G$.

  \textbf{(4) Classification by connectedness.}
  Equation~\eqref{eq:app-G-cover} expresses the connected space $\mathcal G$ as the disjoint union of two relatively closed sets, so one of them must be empty.
  Hence, either $\mathcal G\subseteq\mathcal A_+$ or $\mathcal G\subseteq\mathcal A_-$.
  By density of $\mathcal G$ and closedness of $\mathcal A_\pm$, we have either $\mathcal A_+=\Herm(4)$ or $\mathcal A_-=\Herm(4)$.
  In the first case, every rank-one projector $P$ admits an ordinary spectral decomposition over a PSD-type frame $(P_i)_{i=1}^4$ of $K$. Since the eigenvalues of $P$ are $1,0,0,0$, after relabeling we have $P=P_1\in K$. As the rank-one projectors generate $\PSD_4$, we obtain $\PSD_4\subseteq K$.
  Taking dual cones and using self-duality, we obtain
  \[
    \PSD_4\subseteq K=K^*\subseteq\PSD_4^*=\PSD_4.
  \]
  Therefore, $K=\PSD_4$.
  In the second case, partial transposition maps every coPSD-type frame of $K$ to a PSD-type frame of $\Gamma(K)$. Since partial transposition preserves the HS inner product and admissibility and is an involution, the first case applied to $\Gamma(K)$ yields $\Gamma(K)=\PSD_4$, or equivalently, $K=\Gamma(\PSD_4)$.
\end{proof}

\subsubsection*{Extension to arbitrary bipartite dimensions}
We now consider $m,n\geq2$, since $\SEP=\BP=\PSD_D$ if one of the local Hilbert spaces is one-dimensional.
For local two-dimensional subspaces $S_A\subseteq\C^m$ and $S_B\subseteq\C^n$, let $Q_A,Q_B$ be their orthogonal projectors, and set $S:=S_A\otimes S_B$ and $Q:=Q_A\otimes Q_B$.
We use $\Herm(S):=\{X\in\Herm(D):QXQ=X\}$ for the space of Hermitian matrices supported on $S$.

\begin{lemma}\label{lem:app-localface}
  Suppose that the admissible composition cone $K$ is HS self-dual and satisfies the spectral decomposition property in Eq.~\eqref{eq:app-localframe}.
  The exposed face $F_Q:=K\cap(I-Q)^\perp$ satisfies
  \begin{equation}\label{eq:app-localface}
    F_Q=K\cap\Herm(S),\qquad
    \SEP(S_A,S_B)\subseteq F_Q\subseteq\BP(S_A,S_B),
  \end{equation}
  where $\SEP(S_A,S_B)$ and $\BP(S_A,S_B)$ are the separable and block-positive cones on the two-qubit space $\Herm(S)$.
  The face $F_Q$ is HS self-dual in $\Herm(S)$, and every element of $\Herm(S)$ admits a decomposition over four trace-one orthonormal elements of $F_Q$ whose sum is $Q$.
  In particular, after identifying $S_A$ and $S_B$ with $\C^2$ by local isometries, the cone $F_Q$ satisfies all the hypotheses of Proposition~\ref{prop:app-22}.
\end{lemma}
\begin{proof}
  Since $I-Q\in\SEP\subseteq K^*$, $F_Q$ is an exposed face (with the entire cone allowed as a face when $I-Q=0$).
  With respect to the order induced by $\SEP$, the two inequalities
  \[
    0\leq_{\SEP}(I_m-Q_A)\otimes I_n\leq_{\SEP}I-Q,\qquad
    0\leq_{\SEP}I_m\otimes(I_n-Q_B)\leq_{\SEP}I-Q
  \]
  follow by expressing the differences as tensor products of positive semidefinite matrices.
  Indeed, the respective differences from $I-Q$ are $Q_A\otimes(I_n-Q_B)$ and $(I_m-Q_A)\otimes Q_B$, both of which belong to $\SEP$.
  For any $X\in F_Q$, evaluating these inequalities on $X$ gives
  \[
    \Tr((I_m-Q_A)X_A)=\Tr((I_n-Q_B)X_B)=0,
  \]
  where $X_A$ and $X_B$ are the partial traces, i.e., the marginals in Eq.~\eqref{eq:app-marginals} for local quantum systems.
  Positivity of $X_A$ and $X_B$ gives
  \[
    \Tr((I_m-Q_A)X_A)=\Tr((I_n-Q_B)X_B)=0
    \quad\Longrightarrow\quad Q_AX_AQ_A=X_A,\quad Q_BX_BQ_B=X_B.
  \]
  Applying Lemma~\ref{lem:app-marginal} to the local PSD faces supported on $S_A$ and $S_B$, and using the fact that their linear spans are $\Herm(S_A)$ and $\Herm(S_B)$, respectively, we obtain
  \[
    X\in\Herm(S_A)\otimes\Herm(S_B)=\Herm(S).
  \]
  Conversely, $QXQ=X$ implies $\Tr((I-Q)X)=0$.
  The cone inclusions in Eq.~\eqref{eq:app-localface} now follow from admissibility, and $\Span F_Q=\Herm(S)$ because the product projectors on $S$ span $\Herm(S)$.

  Choose local orthonormal bases $(a_i)_{i=1}^m$ and $(c_j)_{j=1}^n$ whose first two vectors span $S_A$ and $S_B$, respectively. The corresponding product projectors form an orthonormal frame of $K$, and
  \[
    Q=\sum_{i=1}^2\sum_{j=1}^2 P_{a_i}\otimes P_{c_j}
  \]
  is a partial sum of this frame. Since the structural assumptions in Eq.~\eqref{eq:app-localframe} satisfy the hypotheses of Lemma~\ref{lem:app-face} with $b=I_D$, that lemma implies that $F_Q$ is HS self-dual in its span $\Herm(S)$ and admits orthonormal decompositions with common frame sum $Q$.
  The normalization functional on this face is $X\mapsto\Tr(QX)=\Tr X$, and Lemma~\ref{lem:app-face} gives the number of frame elements as $r=u(Q)=\Tr Q=4$. Hence, each local two-qubit face satisfies the hypotheses of Proposition~\ref{prop:app-22}.
\end{proof}

By Lemma~\ref{lem:app-localface} and Proposition~\ref{prop:app-22}, every local two-qubit face is either a PSD cone or the partial transpose of a PSD cone.
We call a local two-qubit face PSD-type or coPSD-type if, under local identifications with $\C^2$, it coincides with $\PSD_4$ or the partial transpose of $\PSD_4$, respectively. These types are independent of the choice of local orthonormal bases, since both standard cones are invariant under local unitary conjugation.
We next show that these two types of local faces cannot coexist in the same global composition cone.

\begin{lemma}\label{lem:app-orientation}
  Under the assumptions of Eq.~\eqref{eq:app-localframe} and HS self-duality, either all local two-qubit faces of $K$ are of PSD type or all are of coPSD type.
\end{lemma}
\begin{proof}
  Let $\mathcal J$ be the space of pairs of local isometric embeddings, i.e.,
  \[
    \mathcal J:=\{(J_A,J_B):J_A:\C^2\to\C^m,\ J_B:\C^2\to\C^n,\ J_A^\dagger J_A=J_B^\dagger J_B=I_2\}.
  \]
  For $J=(J_A,J_B)\in\mathcal J$, define the embedding of Hermitian matrices by
  \[
    \iota_J(X):=(J_A\otimes J_B)X(J_A\otimes J_B)^\dagger\qquad(X\in\Herm(4)).
  \]
  Every local isometric embedding can be extended to a unitary matrix by completing its columns to an orthonormal basis. Hence, $\mathcal J$ is the image of $U(m)\times U(n)$ under the continuous map that takes the first two columns of each unitary matrix. Since the complex unitary groups are connected, so is $\mathcal J$.
  Write $\Gamma_2$ for partial transposition on the second two-dimensional subsystem before embedding, and define
  \[
    \mathcal J_+:=\{J\in\mathcal J:\iota_J(\PSD_4)\subseteq K\},\qquad
    \mathcal J_-:=\{J\in\mathcal J:\iota_J(\Gamma_2(\PSD_4))\subseteq K\}.
  \]
  By Lemma~\ref{lem:app-localface} and Proposition~\ref{prop:app-22}, the preimage $\iota_J^{-1}(K)$ is either $\PSD_4$ or $\Gamma_2(\PSD_4)$ for every $J\in\mathcal J$. Hence,
  \[
    \mathcal J=\mathcal J_+\cup\mathcal J_-.
  \]
  Moreover, the two cones are incomparable under inclusion: for a unit vector $\psi$ of Schmidt rank two, the partial transpose $\Gamma_2(P_\psi)$ has a negative eigenvalue by Eq.~\eqref{eq:app-schmidt-pt-spectrum}. Since partial transposition is an involution, neither cone contains the other. The preimage is therefore unable to contain both cones, and consequently
  \[
    \mathcal J_+\cap\mathcal J_-=\varnothing.
  \]
  Set $C_+:=\PSD_4$ and $C_-:=\Gamma_2(\PSD_4)$. By definition,
  \[
    \mathcal J_\pm=\bigcap_{X\in C_\pm}\{J\in\mathcal J:\iota_J(X)\in K\}.
  \]
  For each fixed $X\in C_\pm$, the set $\{J\in\mathcal J:\iota_J(X)\in K\}$ is closed in $\mathcal J$, since $J\mapsto\iota_J(X)$ is continuous and $K$ is closed. Hence, $\mathcal J_\pm$ are closed as intersections of closed sets.
  Since $\mathcal J$ is connected and is the disjoint union of these two closed subsets, one of them must be empty. Therefore, $\mathcal J=\mathcal J_+$ or $\mathcal J=\mathcal J_-$.

  To relate the latter case to the former, note that partial transposition and embedding satisfy
  \begin{equation}\label{eq:app-pt-embedding}
    \Gamma(\iota_{(J_A,J_B)}(X))=\iota_{(J_A,\overline{J_B})}(\Gamma_2(X)),
  \end{equation}
  where $\overline{J_B}$ denotes entrywise complex conjugation in the bases used for partial transposition.
  Since entrywise complex conjugation preserves isometric embeddings, $(J_A,\overline{J_B})\in\mathcal J$ whenever $(J_A,J_B)\in\mathcal J$. If all local faces of $K$ are of coPSD type, Eq.~\eqref{eq:app-pt-embedding} therefore gives
  \[
    \iota_J^{-1}(\Gamma(K))=\Gamma_2\bigl(\iota_{(J_A,\overline{J_B})}^{-1}(K)\bigr)=\PSD_4
  \]
  for every $J=(J_A,J_B)\in\mathcal J$. Thus, all local faces of $\Gamma(K)$ are of PSD type.
\end{proof}

The connectedness argument uses unitary groups only to parametrize local subspaces.
It does not assume that any local unitary transformation is physically allowed or preserves the cone $K$.

Although Lemma~\ref{lem:app-orientation} determines a common type for all local two-qubit faces, this does not immediately determine the entire composition cone. When all local faces are of PSD type, self-duality implies that every element of $K$ is 2-block-positive, as shown below. The following lemma combines this positivity condition with the HS norm equality for frame elements to establish their positive semidefiniteness.
We call a Hermitian matrix $X$ 2-block-positive if $\langle v,Xv\rangle\geq0$ for every vector $v$ of Schmidt rank at most two.

\begin{lemma}\label{lem:app-2bp}
  Let $m,n\geq2$.
  A 2-block-positive matrix $X\in\Herm(D)$ satisfies $\Tr X=\norm{X}_2=1$ if and only if $X$ is a rank-one orthogonal projector.
\end{lemma}
\begin{proof}
  By the separable-ball theorem of Gurvits and Barnum\cite{GB}, the condition $\norm{X}_2=1$ implies that $I-X\in\SEP$. Thus, there exist product unit vectors $v_i$ and positive coefficients $t_i$ such that
  \[
    I-X=\sum_i t_iP_{v_i}.
  \]
  Since $\Tr X=\Tr(X^2)=1$, we have
  \[
    0=\Tr(X(I-X))=\sum_i t_i\langle v_i,Xv_i\rangle.
  \]
  Block positivity gives $\langle v_i,Xv_i\rangle\geq0$ for every $i$. Since all $t_i$ are positive, the above equality implies $\langle v_i,Xv_i\rangle=0$ for every $i$.

  For any product vector $w$, every linear combination of $v_i$ and $w$ has Schmidt rank at most two. Therefore, 2-block positivity implies that
  \[
    \begin{pmatrix}
      \langle v_i,Xv_i\rangle & \langle v_i,Xw\rangle\\
      \langle w,Xv_i\rangle & \langle w,Xw\rangle
    \end{pmatrix}\geq0.
  \]
  Since its first diagonal entry is zero, $\langle w,Xv_i\rangle=0$. As product vectors span the composite Hilbert space, we obtain $Xv_i=0$ for every $i$. Consequently,
  \[
    X(I-X)=\sum_i t_iXP_{v_i}=0,
  \]
  which gives $X^2=X$. Since $X$ is Hermitian and $\Tr X=1$, it is a rank-one orthogonal projector. The converse is immediate.
\end{proof}

\subsubsection*{Completion of the proof}
\begin{proof}[Proof of Theorem~\ref{thm:local}]
  The capacity identity $N=D$ was established in Lemma~\ref{lem:app-localrigidity}.
  We prove the equivalence of (i)--(iii) and then establish the entropy gap.

  \textbf{(i)$\Rightarrow$(iii).}
  Suppose that capacity saturation holds, so Lemma~\ref{lem:app-localrigidity} gives HS self-duality and the orthonormal decompositions in Eq.~\eqref{eq:app-localframe}.
  If one local Hilbert space is one-dimensional, the admissible cone is necessarily $\PSD_D$, and the partial transpose maps $\PSD_D$ onto itself, proving (iii) in this case.
  Assume henceforth that $m,n\geq2$.
  Since partial transposition preserves admissibility, HS self-duality, and the orthonormal decomposition property in Eq.~\eqref{eq:app-localframe}, Lemma~\ref{lem:app-orientation} allows us to assume, after replacing $K$ by $\Gamma(K)$ if necessary, that every local two-qubit face is of PSD type.
  Every unit vector $v$ of Schmidt rank at most two is supported on a product of two local two-dimensional subspaces, by extending its local Schmidt bases if necessary.
  Since the corresponding local face $F_Q$ is of PSD type, $P_v\in F_Q\subseteq K$.
  Self-duality then implies
  \[
    \Tr(XP_v)\geq0\qquad(X\in K,\ v\text{ of unit norm and Schmidt rank at most two}).
  \]
  Thus, every matrix in $K$ is 2-block-positive.
  In particular, each frame element $P_i$ of Eq.~\eqref{eq:app-localframe} is 2-block-positive and satisfies $\Tr P_i=\norm{P_i}_2=1$.
  Lemma~\ref{lem:app-2bp} gives $P_i\in\PSD_D$ and $\rank P_i=1$.
  Let $X\in K$ and choose an orthonormal decomposition
  \[
    X=\sum_{i=1}^D\lambda_iP_i
  \]
  as in Eq.~\eqref{eq:app-localframe}. By orthonormality and self-duality, $\lambda_i=\Tr(P_iX)\geq0$ for every $i\in[D]$. Since each $P_i$ is positive semidefinite by Lemma~\ref{lem:app-2bp}, we obtain $X\in\PSD_D$. Thus, $K\subseteq\PSD_D$.
  Taking dual cones gives
  \[
    K\subseteq\PSD_D=\PSD_D^*\subseteq K^*=K.
  \]
  Therefore, $K=\PSD_D$ in the case where all local faces are of PSD type. Undoing the possible partial transposition yields (iii).

  \textbf{(iii)$\Rightarrow$(ii).}
  First suppose $K=\PSD_D$. By the quantum reduction of PIO entropy established at the end of Appendix~\ref{app:common-structure}, Eq.~\eqref{eq:app-rigidity-entropy-agreement}, we have
  \[
    \ObsEntropySymbol^{\PSD_D}(I_D/D)=\log_2 D.
  \]
  If $K=\Gamma(\PSD_D)$, partial transposition induces a normalization-preserving order isomorphism between the two state cones and their respective effect cones. Applying $\Gamma$ to both states and effects preserves their pairing, the order conditions characterizing \ObservablePlural{} in Lemma~\ref{lem:app-sharp}, and measurement refinements. Hence, it induces a bijection between the \PrimitiveObservableAbbrPlural{} of the two models that preserves their outcome distributions. Consequently,
  \[
    \ObsEntropySymbol^{\Gamma(\PSD_D)}(\Gamma(\rho))=\ObsEntropySymbol^{\PSD_D}(\rho)
  \]
  for every quantum state $\rho$. Since $\Gamma(I_D/D)=I_D/D$, this proves (ii) for both cones.

  \textbf{(ii)$\Rightarrow$(i).}
  The general capacity bound of Lemma~\ref{lem:app-entropy-continuity}, together with $N=D$, gives (i) whenever (ii) holds.

  \textbf{Entropy gap.}
  Suppose that $|M|=D$ for every $M\in\ObsMeasurementSet$.
  For any such $M=(e_i)_{i=1}^D$, Lemma~\ref{lem:app-observable-refinement} and Eq.~\eqref{eq:app-certain-trace} imply
  \[
    \Tr e_i\geq1\quad(i\in[D]),\qquad \sum_i\Tr e_i=D.
  \]
  Hence, $\Tr e_i=1$ for every $i$. Since $M$ was arbitrary, every $e\in\PIOEffectSet$ satisfies $\Tr(eI_D/D)=1/D$. Thus, $I_D/D$ is a \ReferenceStateAbbr. By Theorem~\ref{thm:app-saturation}, capacity saturation holds, and the equivalence of (i)--(iii) established above yields
  \[
    \bigl(\forall M\in\ObsMeasurementSet,\ |M|=D\bigr)
    \quad\Longrightarrow\quad K\in\{\PSD_D,\Gamma(\PSD_D)\}.
  \]
  By contraposition and the bound $|M|\leq D$, every other admissible cone admits a \PrimitiveObservableAbbr{} $M$ with $|M|\leq D-1$.
  For this fixed $M$, every state $\rho\in\Omega_K$ satisfies
  \[
    \ObsEntropySymbol^K(\rho)\leq H(M(\rho))\leq\log_2(D-1).
  \]
  Maximizing over $\rho$ gives Eq.~\eqref{eq:composition-gap}.
  The case of a nonstandard cone arises only when $m,n\geq2$, so $D\geq4$ in this bound.
\end{proof}

The proof also establishes a measurement-theoretic characterization of the quantum composition rule: every \PrimitiveObservableAbbr{} has a number of outcomes equal to the information capacity if and only if the composition cone is $\PSD_D$ or $\Gamma(\PSD_D)$.

\subsection{Comparison with \texorpdfstring{\PMEntropyName}{PM entropy}}\label{app:composition-pm}
Theorem~\ref{thm:local} characterizes the quantum composition rule through capacity saturation of \ObsEntropyName. We show that this characterization fails if \ObsEntropyName{} is replaced by \PMEntropyName.

\begin{proposition}\label{prop:app-composition-pm}
  For $m,n\geq2$, the admissible composition cone $K=\BP$ is neither $\PSD_D$ nor $\Gamma(\PSD_D)$. For every $0<\alpha\leq\infty$, it satisfies
  \[
    S_{\mathrm{\PrimitiveMeasurementAbbr},\alpha}^{\BP}(I_D/D)=\max_{\rho\in\Omega_{\BP}}S_{\mathrm{\PrimitiveMeasurementAbbr},\alpha}^{\BP}(\rho)=\log_2 D.
  \]
  In particular, the case $\alpha=1$ is Eq.~\eqref{eq:pm-composition-counterexample}.
\end{proposition}
\begin{proof}
  For $m,n\geq2$, the standard quantum cone is strictly contained in the maximal tensor product cone (see Sec.~8.2 of Ref.~\citenum{Plavala2023}):
  \[
    \PSD_D\subsetneq\BP.
  \]
  Since partial transposition preserves $\BP$, we also have $\Gamma(\PSD_D)\subsetneq\BP$. Thus, $\BP$ differs from both quantum-type cones.

  For $K=\BP$, the effect cone is $\SEP$, whose extreme rays are precisely those generated by product projectors. Indeed, this follows from the generation of $\SEP$ by product projectors and the extremality of rank-one projectors in $\PSD_D$. Each product projector is a normalized extreme effect, since it is an allowed normalized state on which its own expectation equals one and its complement is separable (complete the local vectors to a product basis). Thus, Eq.~\eqref{eq:app-pm-set} and the bound on its coefficients imply that every \PrimitiveMeasurementAbbr{} has the form
  \[
    M=(t_iP_{a_i}\otimes P_{c_i})_i,\qquad 0<t_i\leq1,
  \]
  where $a_i,c_i$ are local unit vectors. Consequently,
  \[
    (M(I_D/D))_i=\frac{t_i}{D}\leq\frac1D.
  \]
  For every $0<\alpha\leq\infty$, we therefore have
  \[
    H_\alpha(M(I_D/D))\geq H_\infty(M(I_D/D))\geq\log_2 D.
  \]
  Taking the infimum over all \PrimitiveMeasurementAbbrPlural{} gives
  \[
    S_{\mathrm{\PrimitiveMeasurementAbbr},\alpha}^{\BP}(I_D/D)\geq\log_2 D.
  \]
  On the other hand, a product basis measurement is a \PrimitiveMeasurementAbbr{} and has $D$ outcomes. Thus, every $\rho\in\Omega_{\BP}$ satisfies
  \[
    S_{\mathrm{\PrimitiveMeasurementAbbr},\alpha}^{\BP}(\rho)\leq\log_2 D.
  \]
  Combining the two bounds, we obtain
  \[
    S_{\mathrm{\PrimitiveMeasurementAbbr},\alpha}^{\BP}(I_D/D)=\max_{\rho\in\Omega_{\BP}}S_{\mathrm{\PrimitiveMeasurementAbbr},\alpha}^{\BP}(\rho)=\log_2 D.
  \]
\end{proof}

For this nonstandard composite, \PMEntropyName{} attains the capacity bound at the product of the local maximally mixed states, whereas \ObsEntropyName{} is bounded above by $\log_2(D-1)$ on all states. This contrast holds for every positive R\'enyi order $0<\alpha\leq\infty$, since the entropy-gap argument in Theorem~\ref{thm:local} uses only the existence of a \PrimitiveObservableAbbr{} with at most $D-1$ outcomes and the bound $H_\alpha(a)\leq\log_2 r$ for $a\in\Delta_r$. Thus, replacing \PrimitiveObservableAbbrPlural{} by \PrimitiveMeasurementAbbrPlural{} in the capacity-saturation principle loses the characterization of the quantum composition rule.

\section{Proof of the entropic consistency theorem}\label{app:consistency}
The proof proceeds in three stages. First, we characterize equality in the preparation-observation bound in Eq.~\eqref{eq:preparation-observation-bound} through the existence of a common perfectly distinguishable decomposition, using the equality condition for the classical data-processing inequality.
Second, to prove Theorem~\ref{thm:consistency}, we use Lemma~\ref{lem:app-classical} and the differentiability of the variational functions introduced in Proposition~\ref{prop:app-spec} to obtain decompositions with the maximum number of perfectly distinguishable states. This argument also establishes the agreement of \ObsEntropyName{} and \PMEntropyName{} for all positive R\'enyi orders.
Finally, under the additional assumption of faithfulness, we establish strong spectrality and the frame extension property in Theorem~\ref{thm:strong}. We then give examples that distinguish entropic consistency, faithfulness and Jordan structure.

\subsection{Reverse-test relative entropy and its equality conditions}\label{app:reverse-test}
For $a,c\in\Delta_m$, the classical relative entropy is defined by
\begin{equation}\label{eq:app-kl}
  D_{\rm cl}(a\|c):=\sum_{i:a_i>0}a_i\log_2\frac{a_i}{c_i},
\end{equation}
with $D_{\rm cl}(a\|c)=+\infty$ if $a_i>0$ and $c_i=0$ for some $i$.

\begin{definition}[Reverse-test relative entropy]\label{def:app-reverse-test}
  For two states $\rho,\tau\in\Omega$, a reverse test consists of a finite family of states $(\sigma_i)_{i=1}^m$ and two probability distributions $a,c\in\Delta_m$ satisfying $\rho=\sum_i a_i\sigma_i$ and $\tau=\sum_i c_i\sigma_i$.
  Following the notion of reverse tests in quantum theory\cite{Matsumoto2010}, we define
  \begin{equation}\label{eq:app-reverse-test}
    R_K(\rho\|\tau):=\inf\left\{D_{\rm cl}(a\|c):
    \begin{array}{l}
      m\in\mathbb N,\ \sigma_i\in\Omega,\ a,c\in\Delta_m,\\
      \rho=\sum_{i=1}^m a_i\sigma_i,\quad \tau=\sum_{i=1}^m c_i\sigma_i
    \end{array}\right\}.
  \end{equation}
  The constituent states need not be pure or perfectly distinguishable.
\end{definition}

The relative entropy $D_{\rm cl}(a\|c)$ quantifies distinguishability when the classical preparation labels are accessible.
The infimum in Eq.~\eqref{eq:app-reverse-test} removes the dependence on a particular common preparation.
To study its equality with the relative entropy accessible through observations, we first establish that the infimum is attained whenever the reference state lies in the relative interior of the state space.
This attainment property allows us to apply the equality condition for the classical data-processing inequality to an optimal common preparation.

\begin{lemma}\label{lem:app-reverse-attain}
  For $\rho\in\Omega$ and $\tau\in\ri\Omega$, the reverse-test relative entropy $R_K(\rho\|\tau)$ is finite, and its infimum is attained by a reverse test with at most $2\dim V+2$ constituent states.
\end{lemma}
\begin{proof}
  Since $\tau\in\ri\Omega$, we can write $\tau=t\rho+(1-t)\sigma$ for some $t\in(0,1)$ and $\sigma\in\Omega$.
  Taking $(\rho,\sigma)$ as the common family of states gives a reverse test with
  \[
    R_K(\rho\|\tau)\leq D_{\rm cl}((1,0)\|(t,1-t))=-\log_2 t<\infty.
  \]
  Consider any finite-valued reverse test $(a,c,(\sigma_i)_{i=1}^m)$ and discard the terms with $a_i+c_i=0$.
  Define
  \[
    w_i:=\frac{a_i+c_i}{2},\qquad s_i:=\frac{a_i}{a_i+c_i}.
  \]
  By construction, $\sum_i w_i=1$ and $s_i\in[0,1]$. Finiteness of the relative entropy further excludes $s_i=1$.
  The constraints and the value of the relative entropy are encoded in the following convex combination in $V\oplus V\oplus\R$:
  \[
    \left(\frac{\rho}{2},\frac{\tau}{2},\frac{D_{\rm cl}(a\|c)}{2}\right)
    =\sum_i w_i\left(s_i\sigma_i,(1-s_i)\sigma_i,s_i\log_2\frac{s_i}{1-s_i}\right),
  \]
  where the last component is defined to be zero at $s_i=0$.
  Let $\mathcal C$ denote the set of points of the form appearing in this convex combination, with $\sigma\in\Omega$ and $s\in[0,1)$, including the stated convention at $s=0$.
  By Carath\'eodory's theorem (Theorem~17.1 of Ref.~\citenum{Rockafellar1970}) in the real vector space of dimension $2\dim V+1$, the same point can be expressed as a convex combination of at most $2\dim V+2$ points of $\mathcal C$.
  Denote the resulting weights and parameters by $w'_i,s'_i,\sigma'_i$, respectively, and set
  \[
    a'_i:=2w'_i s'_i,\qquad c'_i:=2w'_i(1-s'_i).
  \]
  Comparing the first two components and applying $u$, we obtain
  \[
    \rho=\sum_i a'_i\sigma'_i,\quad \tau=\sum_i c'_i\sigma'_i,
    \qquad \sum_i a'_i=\sum_i c'_i=1.
  \]
  Comparing the third component gives $D_{\rm cl}(a'\|c')=D_{\rm cl}(a\|c)$.
  Thus, the new reverse test has the same relative entropy and at most $2\dim V+2$ constituent states.

  By adding arbitrary constituent states with both coefficients equal to zero, we may fix $m:=2\dim V+2$. Consider the constraint set
  \[
    \mathcal T_{\rho,\tau}:=\Bigl\{((\sigma_i),a,c)\in\Omega^m\times\Delta_m^2:
    \sum_i a_i\sigma_i=\rho,\ \sum_i c_i\sigma_i=\tau\Bigr\}.
  \]
  Since the two constraints are closed conditions, $\mathcal T_{\rho,\tau}$ is a closed subset of the compact set $\Omega^m\times\Delta_m^2$, and hence is compact.
  By the lower semicontinuity of $D_{\rm cl}$ on $\Delta_m\times\Delta_m$, the finite infimum is attained on $\mathcal T_{\rho,\tau}$.
\end{proof}

Suppose that a \ReferenceStateAbbr{} $\omega$ exists, and use $b=N\omega$ and $T(e)=e(b)$ as in Lemma~\ref{lem:app-uz}.
For any $M\in\ObsMeasurementSet$, the reference distribution is $M(\omega)=\ones/N$, so
\[
  D_{\rm cl}(M(\rho)\|M(\omega))=\log_2 N-H(M(\rho)).
\]
Taking the supremum over $M\in\ObsMeasurementSet$, we define
\begin{equation}\label{eq:observation-relative-entropy}
  \begin{aligned}
    J(\rho)&:=\sup_{M\in\ObsMeasurementSet}D_{\rm cl}(M(\rho)\|M(\omega))\\
    &=\log_2 N-\ObsEntropySymbol(\rho).
  \end{aligned}
\end{equation}
For a reverse test $\rho=\sum_i a_i\sigma_i$, $\omega=\sum_i c_i\sigma_i$ and a measurement $M=(f_j)_{j=1}^r$, the matrix $W$ with entries $W_{ji}:=f_j(\sigma_i)$ is column-stochastic.
Since $M(\rho)=Wa$ and $M(\omega)=Wc$, the classical data-processing inequality (obtained by applying the log-sum inequality, Theorem~2.7.1 of Ref.~\citenum{CoverThomas2006}, to each observation label) gives
\begin{equation}\label{eq:app-jr-bound}
  D_{\rm cl}(M(\rho)\|M(\omega))=D_{\rm cl}(Wa\|Wc)\leq D_{\rm cl}(a\|c).
\end{equation}
Taking the infimum over all reverse tests gives
\[
  D_{\rm cl}(M(\rho)\|M(\omega))\leq R_K(\rho\|\omega).
\]
Taking the supremum over \PrimitiveObservableAbbrPlural{} then yields
\[
  J(\rho)\leq R_K(\rho\|\omega),
\]
which, together with Eq.~\eqref{eq:observation-relative-entropy}, proves the preparation-observation bound in Eq.~\eqref{eq:preparation-observation-bound}.
Equality $J(\rho)=R_K(\rho\|\omega)$ means that the relative entropy of an optimal common preparation can be approached arbitrarily closely by the relative entropies of \PrimitiveObservableAbbr{} outcome distributions. We do not assume that the supremum over \PrimitiveObservableAbbrPlural{} is attained. The following proposition characterizes this equality in terms of the decomposition structure of the two states.

\begin{proposition}\label{prop:app-equality}
  Suppose that a \ReferenceStateAbbr{} $\omega$ exists.
  For a state $\rho\in\Omega$, the equality $J(\rho)=R_K(\rho\|\omega)$ holds if and only if $\rho$ and $\omega$ admit a common perfectly distinguishable decomposition as in Eq.~\eqref{eq:app-common-decomposition}.
\end{proposition}
\begin{proof}
  \par\medskip\noindent\textbf{Step (1): Construction of a limiting measurement.}\par\nopagebreak
  Suppose that $J(\rho)=R_K(\rho\|\omega)$.
  By Lemma~\ref{lem:app-uz}, every \PrimitiveObservableAbbr{} has exactly $N$ outcomes and yields the uniform distribution at $\omega$. By the definition of $J(\rho)$, choose a sequence $(M_n)_{n\in\mathbb N}$ of \PrimitiveObservableAbbrPlural, with $M_n=(f_{nj})_{j=1}^N$, such that
  \[
    D_{\rm cl}(M_n(\rho)\|\ones/N)\longrightarrow J(\rho).
  \]
  By compactness of $[0,u]_E^N$, pass to a subsequence with $f_{nj}\to f_j$ for all $j\in[N]$.
  Taking limits gives
  \[
    f_j\in E,\qquad \sum_{j=1}^N f_j=u,\qquad f_j(\omega)=1/N\quad(j\in[N]).
  \]
  In particular, every $f_j$ is nonzero. Thus, the limit $M_*:=(f_j)_{j=1}^N$ is a measurement, although it need not be a \PrimitiveObservableAbbr.
  Since $M_*(\omega)=\ones/N$ and $D_{\rm cl}(\cdot\|\ones/N)=\log_2 N-H(\cdot)$ is continuous on $\Delta_N$, we obtain
  \begin{equation}\label{eq:app-reverse-equality}
    D_{\rm cl}(M_*(\rho)\|M_*(\omega))=J(\rho)=R_K(\rho\|\omega).
  \end{equation}

  \par\medskip\noindent\textbf{Step (2): Equality in the classical data-processing inequality.}\par\nopagebreak
  By Lemma~\ref{lem:app-uz}, $\omega\in\ri\Omega$. Hence, Lemma~\ref{lem:app-reverse-attain} guarantees the existence of an optimal reverse test $(a,c,(\sigma_i)_{i=1}^m)$ with finite relative entropy.
  After discarding terms with both weights zero, we have $c_i>0$ for every $i$.
  Set $W_{ji}:=f_j(\sigma_i)$. By the optimality of the reverse test and Eq.~\eqref{eq:app-reverse-equality}, we obtain
  \[
    D_{\rm cl}(Wa\|Wc)=D_{\rm cl}(a\|c),\qquad (Wc)_j=1/N>0.
  \]
  Since the classical data-processing inequality is obtained by summing the log-sum inequalities over the observation labels $j$, equality must hold in each of these inequalities. The equality condition for the log-sum inequality (Theorem~2.7.1 of Ref.~\citenum{CoverThomas2006}) then gives, for every $i\in[m]$ and $j\in[N]$,
  \begin{equation}\label{eq:app-likelihood-ratio}
    W_{ji}>0\quad\Longrightarrow\quad \frac{a_i}{c_i}=\frac{(Wa)_j}{(Wc)_j}.
  \end{equation}
  \par\medskip\noindent\textbf{Step (3): Construction of a common perfectly distinguishable decomposition.}\par\nopagebreak
  Let $\ell_1,\ldots,\ell_s$ be the distinct values of $a_i/c_i$, and partition the preparation and observation labels according to their likelihood ratios:
  \[
    I_k:=\{i\in[m]:a_i/c_i=\ell_k\},\qquad J_k:=\{j\in[N]:(Wa)_j/(Wc)_j=\ell_k\}\qquad(k\in[s]).
  \]
  Each $J_k$ is nonempty because for $i\in I_k$ there exists $j$ with $W_{ji}>0$, and Eq.~\eqref{eq:app-likelihood-ratio} then implies $j\in J_k$.
  Conversely, $(Wc)_j>0$ guarantees some $i$ with $W_{ji}>0$ for each $j$, so $[N]=\bigsqcup_k J_k$.
  Equation~\eqref{eq:app-likelihood-ratio} and column stochasticity give
  \begin{equation}\label{eq:app-likelihood-block-sum}
    \sum_{j\in J_k}W_{ji}=\begin{cases}1,&i\in I_k,\\0,&i\notin I_k.\end{cases}
  \end{equation}
  Combining the preparation states with equal likelihood ratios and coarse-graining the measurement according to the same ratios, define
  \begin{align*}
    c'_k&:=\sum_{i\in I_k}c_i, & a'_k&:=\sum_{i\in I_k}a_i,\\
    \sigma'_k&:=\frac1{c'_k}\sum_{i\in I_k}c_i\sigma_i, & e_k&:=\sum_{j\in J_k}f_j.
  \end{align*}
  By construction, $a',c'\in\Delta_s$, with $c'_k>0$ and $a'_k=\ell_k c'_k$ for every $k\in[s]$. Since $a_i=\ell_k c_i$ for every $i\in I_k$, we obtain
  \[
    \rho=\sum_{k=1}^s a'_k\sigma'_k,\qquad
    \omega=\sum_{k=1}^s c'_k\sigma'_k.
  \]
  Evaluating $e_k$ on $\sigma'_l$ and applying Eq.~\eqref{eq:app-likelihood-block-sum}, we obtain
  \[
    e_k(\sigma'_l)=\frac1{c'_l}\sum_{i\in I_l}c_i\sum_{j\in J_k}W_{ji}=\delta_{kl}.
  \]
  Thus, the coarse-graining $(e_k)_{k=1}^s$ of $M_*$ perfectly distinguishes the states $(\sigma'_k)_{k=1}^s$, establishing a common perfectly distinguishable decomposition.
  Moreover, $(e_k)_{k=1}^s$ is an \ObservableName{} by Lemma~\ref{lem:app-interior}, because $\omega\in\ri\Omega$ and all $c'_k>0$.

  \par\medskip\noindent\textbf{Step (4): Converse implication.}\par\nopagebreak
  Conversely, suppose that $\rho$ and $\omega$ satisfy Eq.~\eqref{eq:app-common-decomposition}.
  Since this common decomposition is a reverse test, we have
  \[
    R_K(\rho\|\omega)\leq D_{\rm cl}(a\|c).
  \]
  For the integers $r_i=Nc_i$ and the vector $v$ in Lemma~\ref{lem:app-classical},
  \begin{align*}
    D_{\rm cl}(a\|c)&=\sum_{i:a_i>0}a_i\log_2\frac{Na_i}{r_i}\\
    &=\log_2 N-H(v)=J(\rho),
  \end{align*}
  where the last equality follows from $\ObsEntropySymbol(\rho)=H(v)$ in Lemma~\ref{lem:app-classical} and Eq.~\eqref{eq:observation-relative-entropy}.
  Combining this upper bound with Eq.~\eqref{eq:preparation-observation-bound} proves the required equality.
\end{proof}

\subsection{Entropic consistency and spectral decompositions}\label{app:consistent-spectra}
Entropic consistency, as defined by condition~(i) of Theorem~\ref{thm:consistency}, does not require the reference state to be a \ReferenceStateAbbr{} a priori.
Even after establishing statewise equality with a \ReferenceStateAbbr, Proposition~\ref{prop:app-equality} only gives a common perfectly distinguishable decomposition, which may have fewer than $N$ constituent states.
By Lemma~\ref{lem:app-classical}, if the common decomposition has fewer than $N$ constituent states, its associated probability vector has repeated entries. To obtain a compatible decomposition with $N$ states, we establish the uniqueness of maximizing effects on a dense set of states and use this uniqueness to rule out such degeneracies. Compactness then extends the existence of compatible decompositions to all states.
The same uniqueness also yields \PrimitiveMeasurementAbbrPlural{} on that dense set, which will be used to prove the entropy agreement.

\begin{proof}[Proof of Theorem~\ref{thm:consistency}]
  \par\medskip\noindent\textbf{Capacity saturation and common decompositions.}\par\nopagebreak
  Suppose condition~(i) holds.
  Setting $\rho=\omega$ in Eq.~\eqref{eq:entropic-consistency} gives
  \[
    \ObsEntropySymbol(\omega)=\log_2 N-R_K(\omega\|\omega)=\log_2 N.
  \]
  Theorem~\ref{thm:app-saturation} implies that $\omega$ is a \ReferenceStateAbbr.
  For every $\rho\in\Omega$, Eq.~\eqref{eq:observation-relative-entropy} now gives $J(\rho)=R_K(\rho\|\omega)$, and Proposition~\ref{prop:app-equality} gives a common perfectly distinguishable decomposition.
  If $N=1$, Lemma~\ref{lem:app-observable-refinement} and Eq.~\eqref{eq:app-generators} give $\PIOEffectSet=\{u\}$ and $E=\R_{\geq0}u$; the model then has a single state and all conclusions of the theorem are trivial.
  We assume $N\geq2$ below.

  \par\medskip\noindent\textbf{Uniqueness of maximizing effects on a dense set.}\par\nopagebreak
  Write $C:=[0,u]_E$ and, for each $k\in\{0,\ldots,N\}$, define
  \[
    C_k:=\{e\in C:T(e)=k\}.
  \]
  We use $L_k(x)=\max_{e\in C_k}e(x)$ as defined in Eq.~\eqref{eq:app-Lk-definition}.
  Each $C_k$ is nonempty, compact and convex.
  Since $b\in\Int K$, we have $C_0=\{0\}$ and $C_N=\{u\}$.
  Let $A:=\{x\in V:u(x)=1\}$.
  Since each $L_k$ is a finite convex function, its restriction to $A$ is differentiable almost everywhere (Theorem~25.5 of Ref.~\citenum{Rockafellar1970}).
  We call a state in $\ri\Omega$ generic if all $L_k|_A$ are differentiable at that state.
  Since there are only finitely many $k$, the generic states form a dense subset of $\Omega$.

  Fix a generic state $\rho$.
  If two effects $e,e'\in C_k$ both attain $L_k(\rho)$, then their restrictions to $\ker u$ coincide with the differential of $L_k|_A$ at $\rho$:
  \[
    e|_{\ker u}=e'|_{\ker u}=d(L_k|_A)_\rho.
  \]
  Hence, $e-e'=tu$ for some $t\in\R$.
  Since $e(\rho)=e'(\rho)$ and $u(\rho)=1$, we obtain $t=0$.
  Thus, for every generic state $\rho$, the maximizing effect on each $C_k$ is unique.

  \par\medskip\noindent\textbf{Maximum-capacity decompositions of generic states.}\par\nopagebreak
  For a generic state $\rho$, apply Lemma~\ref{lem:app-classical} to a common perfectly distinguishable decomposition of $\rho$ and $\omega$.
  Let $(f_i)_{i=1}^N$ be the \PrimitiveObservableAbbr{} constructed there, relabeled so that its outcome distribution $v$ on $\rho$ satisfies $v_1\geq\cdots\geq v_N$.
  Repeating each constituent state according to its block size and relabeling in the same order, as in the proof of Lemma~\ref{lem:app-classical}, gives a family $(\eta_i)_{i=1}^N$ satisfying
  \[
    \rho=\sum_{i=1}^N v_i\eta_i,\qquad b=\sum_{i=1}^N\eta_i.
  \]
  For every $e\in C_k$, set $d_i:=e(\eta_i)$.
  Then, $0\leq d_i\leq1$ and $\sum_i d_i=T(e)=k$. Since $v_1\geq\cdots\geq v_N$, these constraints give
  \[
    e(\rho)=\sum_{i=1}^N v_i d_i\leq\sum_{i=1}^k v_i.
  \]
  The effect $e_k:=\sum_{i=1}^k f_i$ belongs to $C_k$, since $T(f_i)=1$ for each $i$, and attains this upper bound. Thus, by the definition of $L_k$, we obtain
  \[
    L_k(\rho)=\sum_{i=1}^k v_i.
  \]
  Suppose that $v_k=v_{k+1}$ for some $1\leq k<N$.
  Define $e'_k:=e_k-f_k+f_{k+1}$.
  Then $e'_k\in C_k$ and
  \[
    e'_k(\rho)=e_k(\rho)-v_k+v_{k+1}=L_k(\rho).
  \]
  By Lemma~\ref{lem:app-observable-refinement}, the \PrimitiveObservableAbbr{} effects are pairwise distinct.
  Thus, $e'_k\ne e_k$, contradicting the uniqueness of the maximizer on $C_k$.
  We conclude that the ordered entries of $v$ are strictly decreasing, i.e.,
  \begin{equation}\label{eq:app-generic-distinct}
    v_1>v_2>\cdots>v_N.
  \end{equation}
  Since each block of Eq.~\eqref{eq:app-classical-vector} has $r_i$ equal entries, Eq.~\eqref{eq:app-generic-distinct} implies
  \[
    r_i=1,\qquad c_i=1/N\quad(i\in[m]),\qquad m=N.
  \]
  This proves condition~(ii) for all generic states.

  \par\medskip\noindent\textbf{Extension to arbitrary states.}\par\nopagebreak
  Let $\rho\in\Omega$ be arbitrary and choose generic states $\rho_n\to\rho$.
  For each $n$, the preceding argument gives a compatible decomposition with coefficients $\lambda_{ni}$ arranged in decreasing order and a corresponding \PrimitiveObservableAbbr{} $(f_{ni})_{i=1}^N$, so that
  \[
    \rho_n=\sum_{i=1}^N\lambda_{ni}\sigma_{ni},\qquad
    b=\sum_{i=1}^N\sigma_{ni},\qquad f_{ni}(\sigma_{nj})=\delta_{ij}.
  \]
  By compactness of $\Delta_N\times\Omega^N\times C^N$, we may take a subsequence along which the coefficients, states and effects converge simultaneously to $(\lambda_i)$, $(\sigma_i)$ and $(f_i)$, respectively.
  The limits satisfy
  \[
    \rho=\sum_{i=1}^N\lambda_i\sigma_i,\qquad b=\sum_{i=1}^N\sigma_i,\qquad
    f_i(\sigma_j)=\delta_{ij},\qquad f_i\in E,\qquad\sum_{i=1}^N f_i=u.
  \]
  By Lemma~\ref{lem:app-interior}, the limiting measurement $(f_i)_{i=1}^N$ is a \PrimitiveObservableAbbr, since it perfectly distinguishes the $N$ states $(\sigma_i)_{i=1}^N$ whose uniform mixture is $\omega\in\ri\Omega$.
  This proves condition~(ii) for every $\rho\in\Omega$.
  Proposition~\ref{prop:app-spec} gives the uniqueness and variational characterization of $\lambda(\rho)$, and Lemma~\ref{lem:app-classical} gives $S_{\mathrm{\PrimitiveObservableAbbr},\alpha}(\rho)=H_\alpha(\lambda(\rho))$ for every $0<\alpha\leq\infty$.

  Conversely, under condition~(ii), every state has a common perfectly distinguishable decomposition with the \ReferenceStateAbbr{} as in Eq.~\eqref{eq:app-common-decomposition}.
  Applying Proposition~\ref{prop:app-equality} to each state yields condition~(i), with the same reference state.
  This proves the equivalence; uniqueness of the reference state follows from Lemma~\ref{lem:app-uz}.

  \par\medskip\noindent\textbf{Primitive measurements for generic states.}\par\nopagebreak
  Under the equivalent conditions of the theorem, fix a generic state $\rho$ and one of the compatible decompositions constructed above, with frame $((\sigma_i),(f_i))$ and strictly decreasing coefficients $\lambda_1>\cdots>\lambda_N$.
  For $k\in\{0,\ldots,N\}$, write $e_k:= \sum_{i=1}^k f_i$, with $e_0=0$.
  For $1\leq k\leq N$, consider the exposed face of $C$ given by
  \[
    G_k:=\operatorname*{argmax}_{e\in C}\{e(\rho)-\lambda_k T(e)\}.
  \]
  For every $e\in C$, using the decompositions of $\rho$ and $b$ in the fixed frame gives
  \[
    e(\rho)-\lambda_k T(e)=\sum_{i=1}^N(\lambda_i-\lambda_k)e(\sigma_i)
    \leq\sum_{i<k}(\lambda_i-\lambda_k).
  \]
  Both $e_{k-1}$ and $e_k$ attain this upper bound.
  Since the coefficients $\lambda_i-\lambda_k$ are strictly positive for $i<k$ and strictly negative for $i>k$, equality in the bound characterizes the exposed face as
  \begin{equation}\label{eq:app-generic-face}
    G_k=\{e\in C:e(\sigma_i)=1\text{ for }i<k,\ e(\sigma_i)=0\text{ for }i>k\}.
  \end{equation}
  In particular, $k-1\leq T(e)\leq k$ for every $e\in G_k$.
  Since $G_k$ is a face of $C$, $\operatorname{ext}G_k\subseteq\operatorname{ext}C$.
  For $e\in C$, any nonzero $g\in[0,e]_E\cap[0,u-e]_E$ gives
  \[
    e=\tfrac12(e+g)+\tfrac12(e-g),\qquad e\pm g\in C,\quad e+g\ne e-g.
  \]
  Therefore, by Eq.~\eqref{eq:app-sharpness}, every extreme point of $C$ is sharp, and Lemma~\ref{lem:app-uz} gives $T(e)\in\{k-1,k\}$ for $e\in\operatorname{ext}G_k$.
  By Eq.~\eqref{eq:app-generic-face} and Proposition~\ref{prop:app-spec}, each $e\in G_k\cap C_l$ with $l\in\{k-1,k\}$ attains $L_l(\rho)$.
  Uniqueness of the maximizer yields
  \[
    G_k\cap C_l=\{e_l\}\quad(l=k-1,k),\qquad
    \operatorname{ext}G_k\subseteq\{e_{k-1},e_k\}.
  \]
  By Corollary~18.5.1 of Ref.~\citenum{Rockafellar1970}, $G_k=\conv(\operatorname{ext}G_k)$.
  Since both $e_{k-1}$ and $e_k$ belong to $G_k$, we obtain
  \[
    G_k=\conv\{e_{k-1},e_k\}.
  \]

  Take any $g\in[0,f_k]_E$.
  Positivity gives
  \[
    0\leq_E e_{k-1}+g\leq_E e_k\leq_E u,\qquad 0\leq g(\sigma_i)\leq f_k(\sigma_i)=0\quad(i\ne k).
  \]
  Thus, Eq.~\eqref{eq:app-generic-face} implies that $e_{k-1}+g\in G_k$.
  Since $G_k=\conv\{e_{k-1},e_k\}$, there exists $t\in[0,1]$ such that
  \[
    e_{k-1}+g=(1-t)e_{k-1}+te_k.
  \]
  It follows that
  \[
    g=t(e_k-e_{k-1})=tf_k.
  \]
  Hence, $f_k$ generates an extreme ray of $E$ for every $k\in[N]$, so $(f_i)_{i=1}^N$ is a \PrimitiveMeasurementAbbr.

  \par\medskip\noindent\textbf{Equality of the entropies.}\par\nopagebreak
  For any $\rho\in\Omega$, Lemma~\ref{lem:app-classical} applied to a compatible decomposition gives the lower bound $S_{\mathrm{\PrimitiveMeasurementAbbr},\alpha}(\rho)\geq H_\alpha(\lambda(\rho))$ for every $0<\alpha\leq\infty$.
  For the opposite bound, use the sequence of generic states and the convergent subsequence of their frames constructed in the extension argument above.
  The measurements $M_n=(f_{ni})_{i=1}^N$ are \PrimitiveMeasurementAbbrPlural{} by the preceding argument.
  Evaluated on the fixed state $\rho$, their probability distributions converge to $(f_i(\rho))_{i=1}^N=\lambda(\rho)$, where the equality follows from the limiting compatible decomposition and the decreasing order of the limiting coefficients.
  Since every $M_n$ is a \PrimitiveMeasurementAbbr, the definition of $S_{\mathrm{\PrimitiveMeasurementAbbr},\alpha}$ gives
  \[
    S_{\mathrm{\PrimitiveMeasurementAbbr},\alpha}(\rho)\leq H_\alpha(M_n(\rho))
  \]
  for every $n$.
  Since $M_n(\rho)\to\lambda(\rho)$ and $H_\alpha$ is continuous on $\Delta_N$, taking the limit yields
  \[
    S_{\mathrm{\PrimitiveMeasurementAbbr},\alpha}(\rho)\leq H_\alpha(\lambda(\rho)).
  \]
  Combining the upper and lower bounds with the formula for \ObsEntropyName{} established above gives
  \begin{equation}\label{eq:app-consistency-renyi-agreement}
    S_{\mathrm{\PrimitiveObservableAbbr},\alpha}(\rho)=S_{\mathrm{\PrimitiveMeasurementAbbr},\alpha}(\rho)=H_\alpha(\lambda(\rho))
    \qquad(\rho\in\Omega,\ 0<\alpha\leq\infty).
  \end{equation}
  In particular, Eq.~\eqref{eq:entropy-agreement} holds for $\alpha=1$.
  This argument does not require the limiting measurement itself to be a \PrimitiveMeasurementAbbr.
\end{proof}

\subsection{Faithfulness, strong spectrality and frame extension}\label{app:strong-spectrality}
\begin{definition}[Weak spectrality, strong spectrality and faithfulness]\label{def:app-strong}
  Following Ref.~\citenum{BarnumEtAl2015}, we say that a GPT satisfies weak spectrality if every state $\rho\in\Omega$ has a decomposition
  \[
    \rho=\sum_{i=1}^m a_i\varphi_i,\qquad a\in\Delta_m,\qquad \varphi_i\in\operatorname{ext}\Omega,
  \]
  where $(\varphi_i)_{i=1}^m$ is perfectly distinguishable.
  Strong spectrality (called unique spectrality in Ref.~\citenum{BarnumEtAl2015}) requires weak spectrality and, in addition, that the multisets of positive coefficients of any two such decompositions of the same state coincide.
  We call \ObsEntropyName{} faithful if
  \begin{equation}\label{eq:app-faithful}
    \ObsEntropySymbol(\rho)=0\quad\Longrightarrow\quad \rho\in\operatorname{ext}\Omega\qquad(\rho\in\Omega).
  \end{equation}
  The converse implication holds for every GPT by Lemma~\ref{lem:app-purezero}.
\end{definition}

The compatible frames obtained in Theorem~\ref{thm:consistency} need not consist of pure states.
However, each constituent state $\sigma_i$ of such a frame gives a deterministic distribution for the distinguishing \PrimitiveObservableAbbr, so $\ObsEntropySymbol(\sigma_i)=0$.
If \ObsEntropyName{} is faithful, every compatible frame therefore consists of pure states.
In the following lemmas and the frame extension theorem, we use only the existence of pure compatible decompositions for every state, rather than assuming entropic consistency and faithfulness explicitly.
This formulation allows the same argument to be applied to the pure frames obtained from second-order regularity.
The existence of pure compatible decompositions immediately implies weak spectrality.
To establish strong spectrality, however, we must relate arbitrary perfectly distinguishable pure-state decompositions to compatible ones.
We do so by establishing the frame extension property below.

\begin{lemma}\label{lem:app-pureframes}
  Suppose that a \ReferenceStateAbbr{} exists and every state has a compatible decomposition over a pure frame.
  Then the following statements hold.
  \begin{enumerate}[label=(\roman*)]
    \item For every $e\in\PIOEffectSet$, the certainty face $D_1(e):=\{\rho\in\Omega:e(\rho)=1\}$ consists of a single pure state.
    \item Every $x\in V$ admits a decomposition over a pure \ReferenceStateShort-compatible frame $((\psi_j)_{j=1}^N,(f_j)_{j=1}^N)$ of the form
    \begin{equation}\label{eq:app-signed-pure}
      x=\sum_{j=1}^N\lambda_j\psi_j,\qquad \lambda_j=f_j(x)\in\R,\qquad
      b=\sum_{j=1}^N\psi_j,\qquad f_j(\psi_k)=\delta_{jk}.
    \end{equation}
    The coefficient vector arranged in decreasing order is independent of the choice of the decomposition.
    Moreover, $x\in K$ if and only if all $\lambda_j\geq0$, and $x\in[0,b]_K$ if and only if all $0\leq\lambda_j\leq1$.
    \item Every pure state belongs to some pure \ReferenceStateShort-compatible frame.
  \end{enumerate}
\end{lemma}
\begin{proof}
  (i) We first show that the existence of pure compatible decompositions implies faithfulness.
  By Lemma~\ref{lem:app-classical}, we have $\ObsEntropySymbol(\rho)=H(\lambda(\rho))$ for every $\rho\in\Omega$.
  Hence,
  \[
    \ObsEntropySymbol(\rho)=0\quad\Longrightarrow\quad\lambda(\rho)=(1,0,\ldots,0).
  \]
  Since the compatible decomposition consists of pure states, $\rho$ is pure.
  For any $e\in\PIOEffectSet$, the set $D_1(e)$ is nonempty by Lemma~\ref{lem:app-observable-refinement} and is convex.
  Since a \PrimitiveObservableAbbr{} containing $e$ gives a deterministic distribution on each $\rho\in D_1(e)$, we have
  \[
    D_1(e)\subseteq\{\rho\in\Omega:\ObsEntropySymbol(\rho)=0\}\subseteq\operatorname{ext}\Omega.
  \]
  A nonempty convex subset of $\operatorname{ext}\Omega$ is a singleton.

  (ii) For $x\in V$, choose $c>0$ sufficiently large that $x+cb\in\Int K$, using $b\in\Int K$.
  Set $t:=u(x+cb)>0$ and take a compatible decomposition of the normalized state $(x+cb)/t$ over a pure frame $((\psi_j),(f_j))$,
  \[
    \frac{x+cb}{t}=\sum_{j=1}^N a_j\psi_j,\qquad a\in\Delta_N,\qquad b=\sum_{j=1}^N\psi_j.
  \]
  Subtracting $cb$ from $t$ times this decomposition gives
  \[
    x=\sum_j\lambda_j\psi_j,\qquad\lambda_j=ta_j-c=f_j(x),\qquad
    b-x=\sum_j(1-\lambda_j)\psi_j.
  \]
  Using positivity of each $f_j$ and of each $\psi_j$, we obtain
  \begin{align*}
    x\in K&\quad\Longleftrightarrow\quad \lambda_j\geq0\quad(j\in[N]),\\
    x\in[0,b]_K&\quad\Longleftrightarrow\quad0\leq\lambda_j\leq1\quad(j\in[N]).
  \end{align*}
  For two decompositions of the form in Eq.~\eqref{eq:app-signed-pure}, add a common sufficiently large multiple $cb$ and divide by $u(x+cb)$ to obtain two compatible state decompositions.
  Proposition~\ref{prop:app-spec} implies that their decreasingly ordered coefficient vectors coincide.
  Undoing the common shift and normalization proves the uniqueness of the decreasingly ordered real coefficients in Eq.~\eqref{eq:app-signed-pure}.

  (iii) A compatible decomposition $\varphi=\sum_j a_j\psi_j$ of a pure state $\varphi$ over a pure frame is a convex combination of distinct states.
  Since $\varphi\in\operatorname{ext}\Omega$, exactly one coefficient is positive and $\varphi$ equals the corresponding frame state.
\end{proof}

For every $x\in V$ under the hypotheses of Lemma~\ref{lem:app-pureframes}, we use $\lambda(x)$ for the decreasingly ordered real coefficient vector in Eq.~\eqref{eq:app-signed-pure}.
This agrees with the state spectrum of Proposition~\ref{prop:app-spec} on $\Omega$ and with the spectrum under Theorem~\ref{thm:app-rigidity} whenever its hypotheses hold.

\begin{lemma}\label{lem:app-zeroface}
  Under the hypotheses of Lemma~\ref{lem:app-pureframes}, let $\varphi$ be the unique state with $e(\varphi)=1$ for an effect $e\in\PIOEffectSet$.
  Then
  \begin{equation}\label{eq:app-zeroface}
    [0,b]_K\cap\ker e=[0,b-\varphi]_K.
  \end{equation}
  Equivalently, every $x\in[0,b]_K$ with $e(x)=1$ satisfies $\varphi\leq_K x$.
\end{lemma}
\begin{proof}
  Put $z:=b-\varphi\in K$ by Lemma~\ref{lem:app-uz}.
  Since $z\leq_K b$ and $e(z)=0$, for every $x\in[0,z]_K$ we have
  \[
    0\leq_K x\leq_K z\leq_K b,\qquad 0\leq e(x)\leq e(z)=0.
  \]
  This proves $[0,z]_K\subseteq[0,b]_K\cap\ker e$.

  Conversely, take $x\in[0,b]_K\cap\ker e$, and apply Lemma~\ref{lem:app-pureframes}(ii) to $y:=z+x\in K$ to obtain a pure compatible frame $((\psi_j),(f_j))$ with
  \[
    y=\sum_{j=1}^N\gamma_j\psi_j,\qquad \gamma_j=f_j(y)\geq0,\qquad b=\sum_{j=1}^N\psi_j.
  \]
  Evaluating these decompositions with $e$ gives
  \[
    \sum_{j=1}^N\gamma_j e(\psi_j)=e(y)=0,\qquad \sum_{j=1}^N e(\psi_j)=e(b)=1.
  \]
  Since $\sum_j e(\psi_j)=1$, there exists an index $j$ with $e(\psi_j)>0$.
  Since every term $\gamma_j e(\psi_j)$ is nonnegative and their sum is zero, we have $\gamma_j=0$ for such an index.
  For every $j$ with $\gamma_j=0$, the bound $z\leq_K y$ gives
  \[
    0\leq f_j(z)\leq f_j(y)=\gamma_j=0,\qquad
    f_j(\varphi)=f_j(b)-f_j(z)=1.
  \]
  By Lemma~\ref{lem:app-pureframes}(i), $\varphi=\psi_j$.
  Since the frame states are distinct, there is exactly one such index $j_0$.
  Substituting $\varphi=\psi_{j_0}$ in the definitions of $z$ and $y$ gives
  \[
    z=\sum_{j\ne j_0}\psi_j,\qquad x=y-z=\sum_{j\ne j_0}(\gamma_j-1)\psi_j.
  \]
  Since $0\leq_K x\leq_K b$, we have $0\leq f_j(x)=\gamma_j-1\leq1$ for every $j\ne j_0$.
  It follows that
  \[
    z-x=\sum_{j\ne j_0}(2-\gamma_j)\psi_j\in K,
  \]
  proving Eq.~\eqref{eq:app-zeroface}.
  Applying this identity to $b-x$ for any $x\in[0,b]_K$ satisfying $e(x)=1$ gives $b-x\leq_K b-\varphi$, or equivalently $\varphi\leq_K x$.
  The argument also applies when $N=1$ by the empty-sum convention.
\end{proof}

Equation~\eqref{eq:app-zeroface} also implies the face identity
\begin{equation}\label{eq:app-zeroface-cone}
  K\cap\ker e=F_K(b-\varphi).
\end{equation}
Indeed, for $y\in K\cap\ker e$, interiority of $b$ allows us to choose $t>0$ such that $ty\leq_K b$.
Applying Eq.~\eqref{eq:app-zeroface} gives $ty\leq_K b-\varphi$, so $y\in F_K(b-\varphi)$ by Eq.~\eqref{eq:app-minimal-face}.
Conversely, $y\in F_K(b-\varphi)$ implies $y\leq_K s(b-\varphi)$ for some $s\geq0$, and hence $0\leq e(y)\leq se(b-\varphi)=0$.

\begin{lemma}\label{lem:app-orthorder}
  Under the hypotheses of Lemma~\ref{lem:app-pureframes}, any two perfectly distinguishable states $\rho,\sigma\in\Omega$ satisfy $\rho+\sigma\leq_K b$.
  Moreover, every effect $e\in\PIOEffectSet$ satisfying $e(\rho)=1$ satisfies $e(\sigma)=0$.
\end{lemma}
\begin{proof}
  Since $\rho$ and $\sigma$ are perfectly distinguishable, choose an effect $e\in[0,u]_E$ with $e(\rho)=1$ and $e(\sigma)=0$.
  Take a decomposition of $x:=\rho-\sigma$ as in Eq.~\eqref{eq:app-signed-pure}, and put $J:=\{j:\lambda_j>0\}$ and $f:=\sum_{j\in J}f_j$.
  For every $g\in[0,u]_E$, the inequalities $0\leq g(\psi_j)\leq1$ give
  \[
    g(x)=\sum_{j=1}^N\lambda_j g(\psi_j)\leq\sum_{j\in J}\lambda_j=f(x).
  \]
  Applying this bound to $e$ and using $f\in[0,u]_E$, we obtain
  \[
    1=e(x)\leq f(x)=f(\rho)-f(\sigma)\leq1.
  \]
  Equality requires $f(\rho)=1$ and $f(\sigma)=0$, which give
  \[
    \sum_{j\notin J}f_j(\rho)=0,\qquad\sum_{j\in J}f_j(\sigma)=0.
  \]
  Thus, $f_j(\rho)=0$ for $j\notin J$ and $f_j(\sigma)=0$ for $j\in J$.
  Since $f$ is a partial sum of the effects of a \PrimitiveObservableAbbr, it is sharp by Lemma~\ref{lem:app-sharp}, and $(f,u-f)$ is a two-outcome \ObservableName.

  Let $z:=\sum_{j\in J}\psi_j$, write $[N]\setminus J=\{j_1,\ldots,j_r\}$, and define
  \[
    x_0:=\rho,\qquad x_k:=\rho+\sum_{l=1}^k\psi_{j_l}\quad(1\leq k\leq r).
  \]
  Lemma~\ref{lem:app-uz} gives $x_0\leq_K b$.
  If $x_{k-1}\leq_K b$, then
  \[
    x_{k-1}\in[0,b]_K,\qquad
    f_{j_k}(x_{k-1})=f_{j_k}(\rho)+\sum_{l<k}\delta_{j_kj_l}=0.
  \]
  Applying Lemma~\ref{lem:app-zeroface} gives
  \[
    x_{k-1}\leq_K b-\psi_{j_k}\quad\Longrightarrow\quad x_k\leq_K b.
  \]
  By induction, $\rho+(b-z)=x_r\leq_K b$, i.e., $\rho\leq_K z$.
  Applying the same argument to $\sigma$ with indices in $J$ gives $\sigma\leq_K b-z$, and adding the bounds yields $\rho+\sigma\leq_K b$.

  For any $e\in\PIOEffectSet$ with $e(\rho)=1$, applying $e$ to this bound gives
  \[
    1\leq 1+e(\sigma)=e(\rho+\sigma)\leq e(b)=1,
  \]
  so $e(\sigma)=0$.
\end{proof}

Uniqueness of the coefficients of compatible decompositions does not by itself establish their uniqueness for arbitrary perfectly distinguishable pure-state decompositions.
The order bound in Lemma~\ref{lem:app-orthorder} and the complement relation in Lemma~\ref{lem:app-zeroface} allow us to extend a given family of pairwise perfectly distinguishable pure states to a pure compatible frame without assuming self-duality or an inner product.
The key is to consider a positive linear combination with distinct coefficients and show that every constituent pure state must belong to its compatible frame.

\begin{theorem}[Extension of pairwise perfectly distinguishable pure states]\label{thm:app-frame-extension}
  Suppose that a \ReferenceStateAbbr{} exists and every state admits a compatible decomposition over a pure frame.
  Let $(\varphi_i)_{i=1}^m$ be a finite pairwise perfectly distinguishable family of pure states.
  Then $m\leq N$, and there exists a pure \ReferenceStateShort-compatible frame containing every $\varphi_i$.
  In particular, the family is perfectly distinguishable by a single measurement.
  The GPT satisfies strong spectrality, and the decreasingly ordered positive coefficients of any perfectly distinguishable pure-state decomposition of $\rho$, padded with zeros, coincide with $\lambda(\rho)$.
  Moreover, the sum of any subfamily of $(\varphi_i)_{i=1}^m$ has real spectral coefficients in $\{0,1\}$ in the sense of Eq.~\eqref{eq:app-signed-pure}.
\end{theorem}
\begin{proof}
  \par\medskip\noindent\textbf{Order bound on the sum of the states.}\par\nopagebreak
  By Lemma~\ref{lem:app-pureframes}(iii), choose $e_i\in\PIOEffectSet$ with $e_i(\varphi_i)=1$ for each $i\in[m]$.
  Applying Lemma~\ref{lem:app-orthorder} to each pair of states gives $e_i(\varphi_j)=\delta_{ij}$ for all $i,j\in[m]$.
  We do not assume that $(e_i)_{i=1}^m$ is a measurement.
  Define $w_k:=\sum_{i=1}^k\varphi_i$ for $0\leq k\leq m$.
  The base case is $w_0=0\in[0,b]_K$.
  Since $e_k(w_{k-1})=\sum_{i<k}\delta_{ki}=0$, Lemma~\ref{lem:app-zeroface} gives the inductive step
  \[
    w_{k-1}\in[0,b]_K\cap\ker e_k
    \quad\Longrightarrow\quad w_{k-1}\leq_K b-\varphi_k
    \quad\Longrightarrow\quad w_k\in[0,b]_K.
  \]
  Induction establishes
  \begin{equation}\label{eq:app-sumdom}
    0\leq_K\sum_{i=1}^m\varphi_i\leq_K b.
  \end{equation}
  Applying $u$ to the upper bound in Eq.~\eqref{eq:app-sumdom}, we obtain $m\leq u(b)=N$.

  \par\medskip\noindent\textbf{Extension to a compatible frame.}\par\nopagebreak
  Choose real numbers $a_1>\cdots>a_m>0$ and consider $z:=\sum_{i=1}^m a_i\varphi_i$.
  By Lemma~\ref{lem:app-pureframes}(ii), choose a pure compatible frame $((\psi_j),(f_j))$ such that
  \[
    z=\sum_{j=1}^N\beta_j\psi_j.
  \]
  Suppose that the index set
  \[
    I:=\{i\in[m]:\varphi_i\notin\{\psi_j\}_{j=1}^N\}
  \]
  is nonempty. Define
  \[
    y:=\sum_{i\in I}a_i\varphi_i=z-\sum_{i\notin I}a_i\varphi_i.
  \]
  By construction, $y$ belongs to $\operatorname{span}\{\psi_j\}_{j=1}^N$, and hence
  \[
    y=\sum_{j=1}^N f_j(y)\psi_j.
  \]
  Choose $k\in I$ such that $a_k=\max_{i\in I}a_i$.
  By Eq.~\eqref{eq:app-sumdom}, we have
  \[
    f_j(y)=\sum_{i\in I}a_i f_j(\varphi_i)
    \leq a_k\sum_{i\in I}f_j(\varphi_i)\leq a_k
  \]
  for every $j\in[N]$.
  On the other hand,
  \[
    a_k=e_k(y)=\sum_{j=1}^N f_j(y)e_k(\psi_j),\qquad
    \sum_{j=1}^N e_k(\psi_j)=1.
  \]
  Since $e_k(\psi_j)\geq0$ for every $j$, there exists $j_*\in[N]$ such that $f_{j_*}(y)=a_k$.
  Since the coefficients $(a_i)_{i=1}^m$ are pairwise distinct, equality in
  \[
    a_k=\sum_{i\in I}a_i f_{j_*}(\varphi_i)
    \leq a_k\sum_{i\in I}f_{j_*}(\varphi_i)\leq a_k
  \]
  implies $f_{j_*}(\varphi_k)=1$.
  By Lemma~\ref{lem:app-pureframes}(i), we obtain $\varphi_k=\psi_{j_*}$, contradicting $k\in I$.
  Hence, $I=\varnothing$, and the chosen frame contains every $\varphi_i$.
  After permuting the frame, we have $\psi_i=\varphi_i$ for every $i\in[m]$.
  For $m<N$, coarse-graining the additional outcomes into the first $m$ outcomes gives a measurement distinguishing the original family; for $m=N$, the frame measurement itself distinguishes the family.

  \par\medskip\noindent\textbf{Strong spectrality.}\par\nopagebreak
  Weak spectrality holds by the existence of pure compatible decompositions for all states.
  For any perfectly distinguishable pure-state decomposition $\rho=\sum_{i=1}^m a_i\varphi_i$, extend its constituent states to a pure compatible frame by the preceding argument.
  Appending zero coefficients gives a compatible decomposition, so Proposition~\ref{prop:app-spec} yields
  \[
    \lambda(\rho)=(a_1,\ldots,a_m,0,\ldots,0)^\downarrow.
  \]
  Since this identity holds for every perfectly distinguishable pure-state decomposition of $\rho$, the multiset of positive coefficients is unique, proving strong spectrality.
  In the extended frame, the sum of any subfamily of the original states has coefficient one at the indices of the subfamily and zero at the remaining indices.
  The uniqueness statement in Lemma~\ref{lem:app-pureframes}(ii) proves the final claim about its real spectral coefficients.
\end{proof}

\begin{corollary}[Entropic consistency and faithful entropy]\label{cor:app-pure}
  Entropic consistency together with faithfulness is equivalent to the existence of a \ReferenceStateAbbr{} and of a compatible decomposition over a pure frame for every state.
  Under either condition, all conclusions of Theorem~\ref{thm:app-frame-extension} hold, and the spectrum in Eq.~\eqref{eq:app-consistency-renyi-agreement} coincides, up to zero padding, with the spectrum defined by strong spectrality.
\end{corollary}
\begin{proof}
  Entropic consistency gives a \ReferenceStateAbbr{} and a compatible decomposition for every state by Theorem~\ref{thm:consistency}.
  Each state of a compatible frame has zero \ObsEntropyName, so faithfulness makes every such frame pure.
  Conversely, the existence of a \ReferenceStateAbbr{} and pure compatible decompositions for all states implies entropic consistency by Theorem~\ref{thm:consistency} and faithfulness by the proof of Lemma~\ref{lem:app-pureframes}(i).
  The remaining claims follow from Theorem~\ref{thm:app-frame-extension} and Eq.~\eqref{eq:app-consistency-renyi-agreement}.
\end{proof}

\noindent\textit{Proof of Theorem~\ref{thm:strong}.}
The assumptions of Theorem~\ref{thm:strong} are precisely those of Corollary~\ref{cor:app-pure}, whose conclusions include strong spectrality and the extension of every finite pairwise perfectly distinguishable pure-state family to a pure \ReferenceStateShort-compatible frame.\hfill\(\square\)

\subsection{Examples illustrating the scope of entropic consistency}\label{app:consistency-examples}
To distinguish the implications of entropic consistency from those of faithfulness and regularity, we first establish entropic consistency for a class of GPTs with centrally symmetric state spaces.
This class contains both GPTs without weak spectrality and GPTs with strong spectrality that are not of Euclidean Jordan-algebraic type.
The relation between central symmetry and spectrality in rank-two convex state spaces has been studied in Ref.~\citenum{Harremoes2018}.

\begin{proposition}\label{prop:app-symmetric-consistency}
  Let $B\subseteq\R^d$, with $d\geq1$, be a compact convex set satisfying $B=-B$ and $\aff B=\R^d$.
  Consider the GPT with
  \[
    V=\R\oplus\R^d,\qquad \Omega=\{(1,x):x\in B\},\qquad K=\cone\Omega,\qquad u(t,x)=t.
  \]
  This GPT has information capacity $N=2$, its central state $\omega=(1,0)$ is a \ReferenceStateAbbr, and it satisfies entropic consistency.
  If $B$ is strictly convex, then \ObsEntropyName{} is also faithful and the GPT satisfies strong spectrality.
\end{proposition}
\begin{proof}
  By central symmetry, for every state $\rho=(1,x)\in\Omega$, we have
  \[
    2\omega-\rho=(1,-x)\in\Omega\subset K.
  \]
  Thus, $\rho\leq_K 2\omega$ for every $\rho\in\Omega$, and hence
  \[
    M_K(e)\leq 2e(\omega)\qquad(e\in E).
  \]
  For any \DistinguishingMeasurementAbbr{} $(e_i)_{i=1}^r$, we obtain
  \[
    r=\sum_i M_K(e_i)\leq 2\sum_i e_i(\omega)=2.
  \]
  Therefore, $N\leq2$.
  For any $x\in\partial B$, choose a supporting functional $\ell$ normalized by $\ell(x)=\max_{y\in B}\ell(y)=1$.
  Such a normalization is possible since $0\in\Int B$.
  By central symmetry, $|\ell(y)|\leq1$ for every $y\in B$.
  Define two effects by
  \[
    e_\pm(1,y):=\frac{1\pm\ell(y)}2.
  \]
  Then $e_++e_-=u$ and $e_+(1,x)=e_-(1,-x)=1$.
  Thus, $(e_+,e_-)$ perfectly distinguishes $(1,x)$ and $(1,-x)$, establishing $N=2$.
  Since
  \[
    \tfrac12\bigl((1,x)+(1,-x)\bigr)=\omega\in\ri\Omega,
  \]
  Lemma~\ref{lem:app-interior} implies that $(e_+,e_-)$ is a \PrimitiveObservableAbbr.
  Lemma~\ref{lem:app-observable-refinement} implies $|M|=2$ for all $M\in\ObsMeasurementSet$, since $(u)$ has a nontrivial refinement into an \ObservableName.
  For each $M=(e_1,e_2)\in\ObsMeasurementSet$, the bound $M_K(e_i)\leq2e_i(\omega)$ gives
  \[
    e_i(\omega)\geq1/2\quad(i=1,2),\qquad e_1(\omega)+e_2(\omega)=1.
  \]
  Therefore, $M(\omega)=(1/2,1/2)$ for all such $M$, and $\omega$ is a \ReferenceStateAbbr.

  Every $y\in B$ lies on a line segment joining two antipodal boundary points $x,-x$ (for $y=0$, any such segment suffices).
  Thus, for some $x\in\partial B$ and $t\in[0,1]$, we have
  \[
    (1,y)=t(1,x)+(1-t)(1,-x),\qquad \omega=\tfrac12\bigl((1,x)+(1,-x)\bigr).
  \]
  The two constituent states are perfectly distinguishable by the measurement constructed above, and therefore the decompositions satisfy condition~(ii) of Theorem~\ref{thm:consistency}.
  This proves entropic consistency.
  When $B$ is strictly convex, all its boundary points are extreme points, so these decompositions are over pure compatible frames.
  Applying Corollary~\ref{cor:app-pure} proves faithfulness and strong spectrality.
\end{proof}

\begin{example}[Entropic consistency without weak spectrality]\label{ex:app-square-bit}
  Take $B=[-1,1]^2$ in Proposition~\ref{prop:app-symmetric-consistency}, corresponding to the square-bit model.
  This GPT satisfies entropic consistency by the proposition but fails to satisfy weak spectrality, as discussed in Sec.~IV of Ref.~\citenum{KrummEtAl2017}.
  Moreover, the mixed state $(1,1,0)$ gives a deterministic outcome distribution for the \PrimitiveObservableAbbr{} with effects $e_\pm(1,x,y)=(1\pm x)/2$ constructed in the proof of Proposition~\ref{prop:app-symmetric-consistency}.
  Consequently, \ObsEntropyName{} is not faithful in this GPT.
\end{example}

\begin{example}[Strong spectrality without Jordan structure]\label{ex:app-norm-ball}
  Non-Jordan spectral state spaces of rank two have previously been considered in Ref.~\citenum{Harremoes2018} (Fig.~3).
  For $1<p<\infty$ with $p\ne2$, consider the unit ball of the $\ell_p$ norm in two dimensions,
  \[
    B_p:=\{(x,y)\in\R^2:|x|^p+|y|^p\leq1\}.
  \]
  Since $B_p$ is strictly convex and centrally symmetric, Proposition~\ref{prop:app-symmetric-consistency} shows that the corresponding GPT has capacity two and satisfies entropic consistency, faithfulness and strong spectrality.
  However, $B_p$ is not an ellipse, since the $\ell_p$ norm does not satisfy the parallelogram identity for $p\ne2$.

  By the classification of finite-dimensional Euclidean Jordan algebras\cite{FK}, the normalized state space of a rank-two Euclidean Jordan algebra with its canonical trace is affinely isomorphic to a line segment or a Euclidean ball.
  Its information capacity equals its Jordan rank, as also follows from the spectral-frame construction used in Appendix~\ref{app:third-order}.
  Since the state space $B_p$ has dimension two and is not an ellipse, the GPT cannot be order-isomorphic, with its normalization, to a Euclidean Jordan-algebraic model with its canonical trace.
\end{example}

Examples~\ref{ex:app-square-bit} and \ref{ex:app-norm-ball} show, respectively, that entropic consistency alone does not imply weak spectrality and that entropic consistency together with faithfulness does not imply Euclidean Jordan structure.
The regularity conditions in the next section yield further structural constraints beyond those established by entropic consistency.

\section{Proofs of the entropic regularity theorems}\label{app:regularity}
We first show that capacity saturation and second-order regularity determine a positive-definite quadratic form on $V$.
The associated inner product satisfies the norm bounds required by Theorem~\ref{thm:app-rigidity}.
We then show that third-order regularity makes the sum of the cubes of the spectral coefficients a homogeneous cubic polynomial, from which we construct a Jordan product.
The final subsection examines the corresponding regularity conditions for \PMEntropyName.

\subsection{Second-order regularity and self-duality}\label{app:second-order}
Suppose that $\ObsEntropySymbol(\omega)=\log_2 N$ for a state $\omega\in\Omega$.
By Theorem~\ref{thm:app-saturation} and Lemma~\ref{lem:app-uz}, $\omega$ is the unique \ReferenceStateAbbr, and $\omega\in\ri\Omega$.
In particular, for $W:=\ker u$ and any fixed norm $\norm{\cdot}_0$ on $V$, we have $\omega+x\in\Omega$ for all $x\in W$ with sufficiently small $\norm{x}_0$.
We use second- and third-order regularity in the sense of Eqs.~\eqref{eq:taylor2} and \eqref{eq:taylor3}, respectively.
The remainder $r(x)=o(\norm{x}_0^k)$ means that $r(x)/\norm{x}_0^k\to0$ as $x\to0$ in $W$, whereas $r(x)=O(\norm{x}_0^k)$ means that this ratio is bounded in absolute value for sufficiently small nonzero $x\in W$.
Since the perturbation $x$ is a vector in $W$, we consider multivariate expansions rather than one-variable expansions along individual directions.
By regularity of order $k$, we mean the existence of a single polynomial of degree at most $k$ in $x$ that approximates \ObsEntropyName{} up to an error of $o(\norm{x}_0^k)$.
In particular, the quadratic and cubic terms must be generated by a common symmetric bilinear form and a common symmetric trilinear form, respectively, independently of the direction of perturbation.
This requirement is nontrivial because, although the Shannon entropy associated with each \PrimitiveObservableAbbr{} is smooth around $\omega$, taking the infimum over all such observables need not preserve this smoothness.
Our regularity conditions require only multivariate Peano expansions at the single point $\omega$, rather than continuous differentiability in a neighbourhood of $\omega$ or expansions with independently chosen coefficients along individual directions.
The choice of $\norm{\cdot}_0$ does not affect either condition because $V$ is finite-dimensional.

\begin{proof}[Proof of Theorem~\ref{thm:hessian}]
  \par\medskip\noindent\textbf{The quadratic form determined by the entropy.}\par\nopagebreak
To determine the second-order term of \ObsEntropyName{} after taking the infimum over \PrimitiveObservableAbbrPlural, define the function $P_2$ on $V$ by
  \begin{equation}\label{eq:P2}
    P_2(x):=\sup_{M=(e_i)\in\ObsMeasurementSet}\sum_{i=1}^N e_i(x)^2.
  \end{equation}
  By definition, $P_2(tx)=t^2P_2(x)$ for $t\in\R$ and $x\in V$.
  Let $\norm{\cdot}_{0,*}$ denote the dual norm of $\norm{\cdot}_0$.
  By compactness of $[0,u]_E$, the constant $C_0:=\max_{e\in[0,u]_E}\norm{e}_{0,*}$ is finite, and
  \[
    |e_i(x)|\leq C_0\norm{x}_0\qquad(x\in V,\ M=(e_i)\in\ObsMeasurementSet,\ i\in[N]).
  \]
  By Lemma~\ref{lem:app-uz}, for every $M=(e_i)_{i=1}^N\in\ObsMeasurementSet$ and $x\in W$, we have
  \[
    e_i(\omega+x)=\frac1N+e_i(x),\qquad
    \sum_{i=1}^N e_i(x)=u(x)=0.
  \]
  For sufficiently small $\norm{x}_0$, all these probabilities lie in $I_N:=[1/(2N),3/(2N)]$, uniformly in $M$.
  Define $h(t):=-t\log_2t$ for $t>0$.
  Its derivatives satisfy
  \[
    h'(t)=-\frac{1+\ln t}{\ln 2},\quad
    h''(t)=-\frac{1}{t\ln 2},\quad
    \sup_{t\in I_N}|h^{(3)}(t)|=\frac{4N^2}{\ln 2}.
  \]
  Applying Taylor's theorem to each summand in $H(M(\omega+x))$, we obtain
  \begin{align*}
    H(M(\omega+x))
      &=Nh(1/N)+h'(1/N)\sum_i e_i(x)
        +\frac12 h''(1/N)\sum_i e_i(x)^2+r_M(x),\\
    |r_M(x)|&\leq\frac{2N^2}{3\ln 2}\sum_i |e_i(x)|^3
      \leq\frac{2N^3 C_0^3}{3\ln 2}\norm{x}_0^3.
  \end{align*}
  Substituting the values of $h$ and $h''$ and using $u(x)=0$, we obtain
  \begin{equation}\label{eq:app-uniform-entropy-expansion}
    H(M(\omega+x))=\log_2 N-\frac{N}{2\ln 2}\sum_{i=1}^N e_i(x)^2+O(\norm{x}_0^3).
  \end{equation}
  The estimate is uniform in $M$, so taking the infimum yields Eq.~\eqref{eq:P2-taylor}, i.e.,
  \[
    \ObsEntropySymbol(\omega+x)=\log_2 N-\frac{N}{2\ln 2}P_2(x)+O(\norm{x}_0^3)\qquad(x\in W).
  \]
  No attainment of the infimum is needed.
  For fixed $x\in W$, applying this identity and Eq.~\eqref{eq:taylor2} to $tx$ gives
  \[
    \frac12 t^2 B(x,x)+o(t^2)=-\frac{N}{2\ln 2}t^2P_2(x)+O(|t|^3).
  \]
  Dividing by $t^2$ and letting $t\to0$, we obtain
  \begin{equation}\label{eq:app-P2-tangent}
    P_2(x)=-\frac{\ln 2}{N}B(x,x)\qquad(x\in W).
  \end{equation}
Conversely, if the restriction of $P_2$ to $W$ is a quadratic form, Eq.~\eqref{eq:P2-taylor} immediately implies second-order regularity.

  For $x\in V$, set $x_0:=x-u(x)\omega\in W$.
  Since $e_i(\omega)=1/N$ and $\sum_i e_i(x_0)=0$, for any $M=(e_i)\in\ObsMeasurementSet$ we have
  \begin{align*}
    \sum_{i=1}^N e_i(x)^2
      &=\sum_{i=1}^N\left(e_i(x_0)+\frac{u(x)}N\right)^2\\
      &=\sum_{i=1}^N e_i(x_0)^2+\frac{u(x)^2}{N}.
  \end{align*}
  Taking the supremum over $M$ and applying Eq.~\eqref{eq:app-P2-tangent}, we obtain
\begin{align}
    P_2(x)&=P_2(x_0)+\frac{u(x)^2}{N},\label{eq:P2-extension}\\
      &=-\frac{\ln 2}{N}B(x_0,x_0)+\frac{u(x)^2}{N}.\label{eq:app-P2-extension}
  \end{align}
  Equation~\eqref{eq:app-P2-extension} expresses $P_2$ as a quadratic form on $V$ because $x\mapsto x_0$ is linear; nonnegativity follows from its definition.
  Moreover, by the definition of $P_2$ and Eq.~\eqref{eq:app-generators}, we have the implications
  \[
    P_2(x)=0\quad\Longrightarrow\quad
    e(x)=0\ (e\in\PIOEffectSet)\quad\Longrightarrow\quad x=0.
  \]
  Therefore, polarization of $P_2$ gives the positive-definite inner product in Eq.~\eqref{eq:entropy-inner-product}, i.e.,
  \[
    \ip{x}{y}=\frac12\bigl(P_2(x+y)-P_2(x)-P_2(y)\bigr),\qquad \norm{x}^2=P_2(x).
  \]
  In particular, $B(x,x)<0$ for every nonzero $x\in W$ by Eq.~\eqref{eq:app-P2-tangent}.
Equivalently, the inner product is given by
  \[
    \ip{x}{y}=-\frac{\ln 2}{N}B(x_0,y_0)+\frac{u(x)u(y)}{N},
  \]
  where $x_0:=x-u(x)\omega$ and $y_0:=y-u(y)\omega$.
  In particular, $\ip{N\omega}{x}=u(x)$.

  \par\medskip\noindent\textbf{Application of inner-product spectral rigidity.}\par\nopagebreak
  For each $\rho\in\Omega$, the nonnegativity and normalization of every outcome distribution give
  \[
    \norm{\rho}^2=\sup_{M=(e_i)\in\ObsMeasurementSet}\sum_i e_i(\rho)^2
    \leq\sup_{M=(e_i)\in\ObsMeasurementSet}\left(\sum_i e_i(\rho)\right)^2=1.
  \]
  Furthermore, for each $e\in\PIOEffectSet$, we obtain
  \[
    |e(x)|^2\leq P_2(x)=\norm{x}^2\quad(x\in V),\qquad
    \norm{\widehat{e}}=\sup_{x\ne0}\frac{|e(x)|}{\norm{x}}\leq1,
  \]
  where $\widehat{e}$ is the Riesz representative of $e$ for the constructed inner product.
  Since $\ExtremeEffectSet\subseteq\PIOEffectSet$ by Lemma~\ref{lem:app-extract}, these estimates verify Eq.~\eqref{eq:app-rigidity-assumptions}.
  Applying Theorem~\ref{thm:app-rigidity}, we obtain $K=E$ under the Riesz identification, $\widehat u=b=N\omega$, and, for every $x\in V$, an orthonormal spectral decomposition
  \[
    x=\sum_{i=1}^N\lambda_i\varphi_i,\qquad
    b=\sum_{i=1}^N\varphi_i,\qquad
    \ip{\varphi_i}{\varphi_j}=\delta_{ij},\qquad
    \varphi_i\in\operatorname{ext}\Omega.
  \]
  Here $(\varphi_i)_{i=1}^N$ is a pure \ReferenceStateShort-compatible frame, and both the multiset of coefficients and the sum of the frame states associated with each distinct coefficient are unique.

  For $\rho\in\Omega$, the spectral coefficients satisfy $\lambda_i(\rho)\geq0$ and $\sum_i\lambda_i(\rho)=u(\rho)=1$ by Theorem~\ref{thm:app-rigidity}.
  Equation~\eqref{eq:app-rigidity-entropy-agreement} gives
  \begin{equation}\label{eq:app-regularity-entropy-agreement}
    S_{\mathrm{\PrimitiveObservableAbbr},\alpha}(\rho)=S_{\mathrm{\PrimitiveMeasurementAbbr},\alpha}(\rho)=H_\alpha(\lambda(\rho))\qquad(0<\alpha\leq\infty).
  \end{equation}
Since every state admits a compatible decomposition over a pure frame, Corollary~\ref{cor:app-pure} establishes entropic consistency, faithfulness, strong spectrality and the extension of every finite pairwise perfectly distinguishable pure-state family to a pure \ReferenceStateShort-compatible frame.
  In particular,
  \[
    R_K(\rho\|\omega)=\log_2 N-H(\lambda(\rho))=\log_2 N-\ObsEntropySymbol(\rho).
  \]
\end{proof}

\subsection{Third-order regularity and Jordan structure}\label{app:third-order}
Second-order regularity provides an inner product and a spectral decomposition of every element of $V$, but does not yet provide an algebraic product on $V$.
The spectral decomposition naturally suggests a square map obtained by squaring each spectral coefficient.
However, since the spectral frame depends on the element being decomposed, it is not immediate that this map is a quadratic polynomial map on $V$.

The key role of third-order regularity is to make the third spectral moment a homogeneous cubic polynomial.
We show that its gradient, divided by three, coincides with the spectral square map.
Polarizing this quadratic map then yields a commutative bilinear product on $V$.

To formulate the algebraic structure obtained in this way, we first recall the definition of Euclidean Jordan algebras and the conventions for their normalized probabilistic models.
We use the standard definitions and conventions of Ref.~\citenum{FK}.

\begin{definition}[Euclidean Jordan algebras]\label{def:app-eja}
  A Euclidean Jordan algebra (EJA) is a finite-dimensional real vector space $V$ equipped with a commutative bilinear product $\circ:V\times V\to V$, a unit element $b\in V$ and a positive-definite inner product $\ip{\cdot}{\cdot}$ satisfying
  \begin{align*}
    b\circ x&=x,\qquad x\circ y=y\circ x,\\
    x^2\circ(x\circ y)&=x\circ(x^2\circ y),\qquad x^2:=x\circ x,\\
    \ip{x\circ y}{z}&=\ip{y}{x\circ z}
  \end{align*}
  for every $x,y,z\in V$.
  The second line is the Jordan identity.
  Its cone of squares is $K_J:=\{x^2:x\in V\}$.
  An element $c\in V$ satisfying $c^2=c$ is called an idempotent.
  A nonzero idempotent is primitive if it cannot be written as the sum of two nonzero idempotents $c_1,c_2$ with $c_1\circ c_2=0$.
  A Jordan frame is a family $(c_i)_{i=1}^{n_J}$ of primitive idempotents satisfying
  \[
    c_i\circ c_j=\delta_{ij}c_i,\qquad \sum_{i=1}^{n_J}c_i=b.
  \]
  The length $n_J$ of a Jordan frame is independent of the choice of the frame and is called the rank of the EJA.
  By the spectral theorem for EJAs, every $x\in V$ has a decomposition $x=\sum_i\lambda_i c_i$ over a Jordan frame with a unique multiset of coefficients $\lambda_i\in\R$.
  The canonical Jordan trace is the linear functional $\operatorname{tr}_J$ defined by $\operatorname{tr}_J(x):=\sum_i\lambda_i$ in such a decomposition.
  The corresponding trace inner product is $(x,y)\mapsto\operatorname{tr}_J(x\circ y)$.
\end{definition}

We use the standard spectral theorem for EJAs, the self-duality of their cones of squares with respect to the trace inner product, the correspondence between primitive idempotents and extreme rays, the description of faces by Peirce-1 subalgebras and the classification of simple EJAs\cite{FK}.
An order isomorphism between normalized models is a linear bijection $\Phi:V\to V_J$ such that $\Phi(K)=K_J$ and $\operatorname{tr}_J\circ\Phi=u$, where $V_J$ is the underlying vector space of the EJA in the target model.
In the reconstruction below, we construct the product on the original vector space $V$ and show that $K$ and $u$ coincide with its cone of squares and canonical Jordan trace.

The reconstruction of a commutative bilinear product does not by itself establish the Jordan identity, which involves two arbitrary elements of $V$ that need not admit a common spectral frame.
In contrast, identities involving only powers of a single element can be established directly within its spectral frame.
We will use the fourth-degree identity $x^2\circ x^2=x\circ(x\circ x^2)$.
For a commutative algebra with a nondegenerate associative bilinear form, this identity implies the Jordan identity by Proposition~A.8 of Ref.~\citenum{ChayetGaribaldi2021}.
This allows us to reconstruct the Jordan algebra directly, without first deriving homogeneity of the state cone.

\begin{proof}[Proof of Theorem~\ref{thm:eja}]
  \par\medskip\noindent\textbf{The third spectral moment as a cubic polynomial.}\par\nopagebreak
  Suppose that capacity saturation and third-order regularity hold.
  Since Eq.~\eqref{eq:taylor3} implies Eq.~\eqref{eq:taylor2}, we use the inner product constructed in Theorem~\ref{thm:hessian} throughout the proof of this direction.
  Let $\lambda(x)$ denote the decreasingly ordered vector of coefficients in the orthonormal spectral decomposition of $x\in V$ given by Theorem~\ref{thm:app-rigidity}.
  This vector is independent of the choice of the frame.
Define the third spectral moment by
  \begin{equation}\label{eq:P3}
    P_3(x):=\sum_{i=1}^N\lambda_i(x)^3\qquad(x\in V).
  \end{equation}
  This function is well defined on $V$ before any multiplication on $V$ has been introduced.
  Scaling a spectral decomposition gives $P_3(tx)=t^3P_3(x)$ for every $t\in\R$.
  The orthonormality of the frame states and their normalization give
  \[
    P_2(x)=\norm{x}^2=\sum_{i=1}^N\lambda_i(x)^2,\qquad u(x)=\sum_{i=1}^N\lambda_i(x).
  \]
The crucial point is that third-order regularity implies second-order regularity, so that the spectral decomposition and the entropy agreement established in Theorem~\ref{thm:hessian} are already available.
  For a fixed direction $x\in W$, a spectral frame for $x$ also provides a compatible decomposition of $\omega+tx$ for all sufficiently small $t\in\R$, with coefficients $1/N+t\lambda_i(x)$.
  Consequently, by Eq.~\eqref{eq:app-regularity-entropy-agreement},
  \[
    \ObsEntropySymbol(\omega+tx)=H\bigl(\ones/N+t\lambda(x)\bigr).
  \]
  The symmetry of $H$ makes the ordering of these coefficients immaterial.
  This representation allows us to compute the Taylor expansion along each direction by expanding the Shannon entropy at the uniform distribution, without differentiating the spectral coefficients or the spectral frame with respect to $x$.
  For $x\in W$ with sufficiently small norm, the frame for $x$ also gives
  \[
    \omega+x=\sum_{i=1}^N\bigl(1/N+\lambda_i(x)\bigr)\varphi_i\in\Omega,
    \qquad \ones/N+\lambda(x)\in\Delta_N.
  \]
  Applying Eq.~\eqref{eq:app-regularity-entropy-agreement} and Taylor's theorem at the uniform distribution gives
  \begin{equation}\label{eq:app-P3-expansion}
    \ObsEntropySymbol(\omega+x)=\log_2 N-\frac{N}{2\ln 2}P_2(x)+\frac{N^2}{6\ln 2}P_3(x)+O(\norm{x}^4)\qquad(x\in W).
  \end{equation}
  For $h(t)=-t\log_2t$, the cubic coefficient is $h^{(3)}(1/N)/6=N^2/(6\ln2)$.
  Since $|\lambda_i(x)|\leq\norm{x}$ and $h^{(4)}$ is bounded on $[1/(2N),3/(2N)]$, the Taylor remainder is bounded by a constant times $\sum_i|\lambda_i(x)|^4\leq N\norm{x}^4$.
While the above expansion follows solely from second-order regularity, third-order regularity requires its cubic term to be generated by a single symmetric trilinear form on $W$.
  Comparing these two expansions therefore establishes the polynomial nature of the third spectral moment.
  For fixed $x\in W$ and $t>0$, comparing Eqs.~\eqref{eq:app-P3-expansion} and \eqref{eq:taylor3} at $tx$ and cancelling the quadratic terms using Eq.~\eqref{eq:app-P2-tangent} gives
  \[
    \frac{t^3}{6}C(x,x,x)+o(t^3)=\frac{N^2t^3}{6\ln2}P_3(x)+O(t^4).
  \]
  Dividing by $t^3$ and taking $t\to0^+$ yields
  \begin{equation}\label{eq:app-P3-tangent}
    P_3(x)=\frac{\ln 2}{N^2}C(x,x,x)\qquad(x\in W).
  \end{equation}
Conversely, if $P_3|_W$ is a homogeneous cubic polynomial, Eq.~\eqref{eq:app-P3-expansion} immediately implies third-order regularity.

  For any $x\in V$ and $c\in\R$, a frame for $x$ is also a frame for $x+cb$, with coefficients shifted by $c$.
  Expanding the cubes of the shifted coefficients gives
  \begin{equation}\label{eq:app-P3-shift}
    P_3(x+cb)=P_3(x)+3cP_2(x)+3c^2u(x)+Nc^3.
  \end{equation}
  For $x_0=x-u(x)b/N\in W$, we can apply this identity to $x_0$ and $c=u(x)/N$ to obtain
  \begin{equation}\label{eq:app-P3-extension}
    P_3(x)=\frac{\ln 2}{N^2}C(x_0,x_0,x_0)+\frac{3u(x)}N P_2(x_0)+\frac{u(x)^3}{N^2}.
  \end{equation}
  Each term on the right-hand side is a homogeneous polynomial of degree three in $x$, since $x_0$ is linear in $x$ and $P_2$ is a quadratic form on $V$.
  This proves that $P_3$ is a homogeneous cubic polynomial on $V$.

  \par\medskip\noindent\textbf{Reconstruction of the square map.}\par\nopagebreak
  For a differentiable function $f:V\to\R$, we write $\nabla f(x)$ for its gradient with respect to the inner product in Eq.~\eqref{eq:entropy-inner-product}, i.e., $\ip{\nabla f(x)}{y}=df_x(y)$ for every $y\in V$.
  Define the quadratic polynomial map $Q:V\to V$ by $Q(x):=\nabla P_3(x)/3$.
  We show that this map coincides with componentwise squaring in every spectral frame.
The difficulty is that the spectral frame of an element may change under perturbation.
  To avoid differentiating the spectral coefficients or the frame itself, we compare $P_3$ with a polynomial obtained by fixing a spectral frame of $x$.
  We show that this polynomial is a lower bound for $P_3$ on $K$ and coincides with $P_3$ at $x$.
  Their gradients must therefore agree at $x$ when $x$ is an interior point of $K$.

  Let $x\in\Int K$ and choose a decomposition $x=\sum_i\lambda_i\varphi_i$ over an orthonormal pure \ReferenceStateShort-compatible frame.
  For any $y\in K$, choose an orthonormal spectral decomposition $y=\sum_j\mu_j\psi_j$ with $\mu_j\geq0$.
  For $A_{ij}:=\ip{\varphi_i}{\psi_j}$, self-duality and the common frame sum $b=\widehat u$ give
  \[
    A_{ij}\geq0,\qquad \sum_jA_{ij}=\ip{\varphi_i}{b}=1,
    \qquad \sum_iA_{ij}=\ip{b}{\psi_j}=1.
  \]
  Since $A$ is doubly stochastic and $(\ip{\varphi_i}{y})_{i=1}^N=A\mu$, we obtain
  \[
    \lambda(y)\succ\bigl(\ip{\varphi_i}{y}\bigr)_{i=1}^N.
  \]
  The components of both vectors are nonnegative for $y\in K$.
  Since $t\mapsto t^3$ is convex on $[0,\infty)$, this majorization relation implies
  \begin{equation}\label{eq:app-P3-majorization}
    P_3(y)\geq F(y),\qquad F(y):=\sum_{i=1}^N\ip{\varphi_i}{y}^3\qquad(y\in K).
  \end{equation}
  At $y=x$, the chosen frame gives $F(x)=P_3(x)$.
  Thus, $P_3-F\geq0$ on $K$ with equality at the interior point $x$, so
  \[
    d(P_3-F)_x=0,\qquad \nabla P_3(x)=\nabla F(x).
  \]
  Differentiating $F$ yields
  \[
    Q(x)=\frac13\nabla F(x)=\sum_{i=1}^N\lambda_i^2\varphi_i.
  \]

  To extend this identity to arbitrary $x\in V$, choose $c>0$ sufficiently large that $x+cb\in\Int K$, using $b\in\Int K$.
  Differentiating Eq.~\eqref{eq:app-P3-shift} with respect to $x$ and using $\nabla P_2(x)=2x$ and $\nabla u(x)=b$, we obtain
  \begin{equation}\label{eq:app-square-shift}
    Q(x+cb)=Q(x)+2cx+c^2b.
  \end{equation}
  For any orthonormal spectral decomposition $x=\sum_i\lambda_i\varphi_i$, the same frame decomposes the interior element $x+cb$ with coefficients $\lambda_i+c$.
  Applying the formula for $Q$ on $\Int K$ to that decomposition and using Eq.~\eqref{eq:app-square-shift}, we obtain
  \begin{equation}\label{eq:app-square-map}
    Q(x)=\sum_{i=1}^N(\lambda_i+c)^2\varphi_i-2cx-c^2b=\sum_{i=1}^N\lambda_i^2\varphi_i.
  \end{equation}
  In particular, Eq.~\eqref{eq:app-square-map} holds for every orthonormal spectral decomposition of $x$.

  \par\medskip\noindent\textbf{The product and the Jordan identity.}\par\nopagebreak
We define the product $\circ$ by polarizing $Q$:
  \begin{equation}\label{eq:entropy-jordan-product}
    x\circ y:=\frac12\bigl(Q(x+y)-Q(x)-Q(y)\bigr).
  \end{equation}
  Since $Q$ is a homogeneous quadratic polynomial map, its polarization is a commutative bilinear product satisfying $x\circ x=Q(x)$.
  Let $C_3:V^3\to\R$ be the symmetric trilinear form obtained by polarizing the cubic polynomial $P_3$, so that $P_3(x)=C_3(x,x,x)$.
  Differentiation and polarization give, respectively,
  \[
    \ip{Q(x)}{z}=C_3(x,x,z),\qquad \ip{x\circ y}{z}=C_3(x,y,z)=\ip{y}{x\circ z}.
  \]
  The second identity uses the symmetry of $C_3$ and of the inner product, and establishes self-adjointness of every left multiplication operator $L_x$.

Applying Eq.~\eqref{eq:app-square-map} in the same spectral frame gives
  \[
    Q(\varphi_i)=\varphi_i\quad(i\in[N]),\qquad
    Q(\varphi_i+\varphi_j)=\varphi_i+\varphi_j\quad(i\ne j).
  \]
  Substitution into the definition of the product yields
  \begin{equation}\label{eq:app-frame-product}
    \varphi_i\circ\varphi_j=\delta_{ij}\varphi_i.
  \end{equation}
  Thus, the product of two elements belonging to the span of the same spectral frame is given by componentwise multiplication:
  \[
    \left(\sum_i\lambda_i\varphi_i\right)\circ\left(\sum_j\mu_j\varphi_j\right)
    =\sum_i\lambda_i\mu_i\varphi_i.
  \]
  In particular, since $b=\sum_i\varphi_i$, we have $b\circ x=x$ and $x^2=\sum_i\lambda_i^2\varphi_i$ for every $x\in V$.
  Using componentwise multiplication within a spectral frame, we obtain
  \[
    x^2\circ x^2=\sum_{i=1}^N\lambda_i^4\varphi_i=x\circ(x\circ x^2).
  \]
  Together with commutativity of the reconstructed algebra and the existence of a positive-definite associative inner product, this fourth-degree identity implies the Jordan identity by Proposition~A.8 of Ref.~\citenum{ChayetGaribaldi2021}.
  We have thus constructed an EJA $(V,\circ,b,\ip{\cdot}{\cdot})$ in the sense of Definition~\ref{def:app-eja}.

  \par\medskip\noindent\textbf{Identification of the cone, trace and inner product.}\par\nopagebreak
  For any $x\in V$, Eq.~\eqref{eq:app-square-map} gives $x^2=\sum_i\lambda_i(x)^2\varphi_i\in K$.
  Conversely, for $z\in K$, its spectral decomposition has nonnegative coefficients $\mu_i$ by Theorem~\ref{thm:app-rigidity}.
  Equation~\eqref{eq:app-frame-product} gives the square root identity
  \[
    z=\sum_i\mu_i\varphi_i=\Bigl(\sum_i\sqrt{\mu_i}\,\varphi_i\Bigr)^2.
  \]
  Hence,
  \[
    K=\{x^2:x\in V\}=K_J.
  \]
By Eq.~\eqref{eq:app-frame-product}, each pure frame state $\varphi_i$ is a nonzero idempotent.
  Since $\varphi_i$ generates an extreme ray of $K=K_J$, the correspondence between extreme rays and primitive idempotents (Ref.~\citenum{FK}) implies that $\varphi_i$ is primitive.
  Thus, each orthonormal spectral frame is a Jordan frame with $N$ members, and the Jordan rank is $n_J=N$.
  The normalization $u(\varphi_i)=1$ and orthonormality yield
  \[
    u(x)=\sum_{i=1}^N\lambda_i(x)=\operatorname{tr}_J(x),\qquad
    \norm{x}^2=\sum_{i=1}^N\lambda_i(x)^2=\operatorname{tr}_J(x^2).
  \]
  Polarizing the last equality shows that $\ip{x}{y}=\operatorname{tr}_J(x\circ y)$ for all $x,y\in V$.
  This proves the forward implication in Theorem~\ref{thm:eja} and identifies the constructed product and inner product with those of the reconstructed Jordan model.

  \par\medskip\noindent\textbf{Converse: regularity in a Euclidean Jordan-algebraic model.}\par\nopagebreak
  Let $K_J$ be the cone of squares of a finite-dimensional EJA with unit $b$ and canonical Jordan trace $u=\operatorname{tr}_J$.
  We equip its underlying vector space with the canonical trace inner product and identify the effect cone $E$ with $K_J$ by the Riesz isomorphism, using self-duality of $K_J$ with respect to this inner product\cite{FK}.
  Under this identification, the unit effect is represented by $b$ and the effects belong to $[0,b]_{K_J}$.

  We first identify sharp effects.
  For $e\in[0,b]_{K_J}$, the EJA spectral theorem gives $e=\sum_i t_i c_i$ with a Jordan frame $(c_i)$ and $0\leq t_i\leq1$.
  If $0<t_i<1$ for some $i$, then
  \[
    0\ne \min\{t_i,1-t_i\}c_i\in[0,e]_{K_J}\cap[0,b-e]_{K_J}.
  \]
  Consequently, sharpness implies $t_i\in\{0,1\}$ for all $i$, or equivalently $e^2=e$.
  Conversely, suppose $e^2=e$ and $0\leq_{K_J}g\leq_{K_J}e,b-e$.
  Since $\ip{e}{b-e}=\operatorname{tr}_J(e-e^2)=0$, self-duality gives
  \[
    0\leq\ip{g}{e}\leq\ip{b-e}{e}=0,\qquad 0\leq\ip{g}{b-e}\leq\ip{e}{b-e}=0.
  \]
  Adding the two equalities yields $\operatorname{tr}_J(g)=\ip{g}{b}=0$, which implies $g=0$ because the canonical trace is strictly positive on $K_J\setminus\{0\}$.
  Therefore, the sharp effects are precisely the idempotents.

  For a measurement consisting of idempotents $(e_i)_{i=1}^r$ with $\sum_i e_i=b$, we have
  \[
    \sum_{j\ne i}\ip{e_i}{e_j}=\ip{e_i}{b}-\norm{e_i}^2=\operatorname{tr}_J(e_i-e_i^2)=0.
  \]
  Every term in this sum is nonnegative by self-duality, so the idempotents have pairwise zero inner products.
  In an EJA, two positive elements have zero trace inner product if and only if their Jordan product vanishes\cite{FK}.
  Thus, $e_i\circ e_j=0$ for $i\ne j$, and every partial sum of the idempotents is again an idempotent.
  Lemma~\ref{lem:app-sharp} now shows that the \ObservablePlural{} are precisely the measurements consisting of pairwise orthogonal idempotents with sum $b$.
By the EJA spectral theorem, each effect of such a measurement can be decomposed into primitive idempotents.
  Since the resulting family consists of primitive idempotents with sum $b$, the preceding argument ensures their pairwise orthogonality.
  Thus, every \ObservableName{} admits a refinement into a Jordan frame.
  Conversely, a Jordan frame is an \ObservableName{} and has no nontrivial refinement into an \ObservableName, since each primitive idempotent lies on an extreme ray of $K_J$ and any nonzero sharp effect on that ray must be the primitive idempotent itself.
  Hence, the \PrimitiveObservableAbbrPlural{} in this model are exactly the Jordan frames.

  For any effect $e=\sum_i t_i c_i\in[0,b]_{K_J}$, self-duality and the normalization of the primitive idempotents give
  \[
    M_{K_J}(e)=\max_i t_i\leq\sum_i t_i=\operatorname{tr}_J(e).
  \]
  Thus, for any \DistinguishingMeasurementAbbr{} $(e_i)_{i=1}^r$,
  \[
    r=\sum_i M_{K_J}(e_i)\leq\sum_i\operatorname{tr}_J(e_i)=n_J.
  \]
  Conversely, a Jordan frame distinguishes its $n_J$ normalized pure states, so $N=n_J$.
  For each \PrimitiveObservableAbbr{} effect $e$, we have $\operatorname{tr}_J(e)=1$.
  Consequently, $\omega=b/N$ is a \ReferenceStateAbbr{} and satisfies $\ObsEntropySymbol(\omega)=\log_2 N$ by Theorem~\ref{thm:app-saturation}.

  The Jordan spectral decomposition of every normalized state is a pure compatible decomposition because the primitive idempotents of a Jordan frame are perfectly distinguishable and sum to $b$.
  Lemma~\ref{lem:app-classical} then gives $\ObsEntropySymbol(\rho)=H(\lambda(\rho))$, where $\lambda(\rho)$ denotes the Jordan spectrum.
  In a neighbourhood of $\omega$, we have
  \begin{equation}\label{eq:app-jordan-entropy-expansion}
    \ObsEntropySymbol(\omega+x)=\sum_{i=1}^N h\left(\frac1N+\lambda_i(x)\right),\qquad h(t):=-t\log_2 t,
  \end{equation}
  for $x\in W=\ker u$.
  The scalar function $h$ has a convergent power series $h(1/N+t)=\sum_{k=0}^\infty a_k t^k$ for $|t|<1/N$.
  Define the Jordan powers by $x^0=b$ and $x^{k+1}=x\circ x^k$ for $k\geq0$; the spectral theorem gives $\operatorname{tr}_J(x^k)=\sum_i\lambda_i(x)^k$ for $k\geq1$.
  Since $|\lambda_i(x)|\leq\norm{x}$ for the trace inner product, Eq.~\eqref{eq:app-jordan-entropy-expansion} becomes
  \begin{equation}\label{eq:app-jordan-analytic-series}
    \ObsEntropySymbol(\omega+x)=\sum_{k=0}^\infty a_k\operatorname{tr}_J(x^k)
  \end{equation}
  for $x\in W$ with $\norm{x}<1/N$, with uniform convergence on each smaller closed ball.
Unlike in the forward direction, the Jordan product is already available here.
  Its bilinearity ensures that every spectral moment $\operatorname{tr}_J(x^k)$ is a homogeneous polynomial of degree $k$.
  It therefore remains to establish convergence as a multivariate power series.
  To establish multivariate analyticity, fix a basis $(v_j)$ of $W$, write $x=\sum_j x_jv_j$, and choose $L\geq1$ such that $\norm{y\circ z}\leq L\norm{y}\norm{z}$ for all $y,z\in V$.
  For $k\geq1$, the expansion by multilinearity and the trace Cauchy--Schwarz inequality give the absolute majorant for the monomials of $\operatorname{tr}_J(x^k)$:
  \[
    \norm{b} L^{k-1}\sum_{j_1,\ldots,j_k}\prod_{l=1}^k (|x_{j_l}|\norm{v_{j_l}})
    =\norm{b} L^{k-1}\Bigl(\sum_j |x_j|\norm{v_j}\Bigr)^k.
  \]
  By the radius of convergence of $h(1/N+t)$, Eq.~\eqref{eq:app-jordan-analytic-series} therefore converges absolutely as a multivariate power series whenever $\sum_j|x_j|\norm{v_j}<1/(NL)$.
  In particular, $\ObsEntropySymbol$ is real analytic at $\omega$, so third-order regularity holds.

Comparing the quadratic and cubic terms of the Jordan entropy expansion in Eq.~\eqref{eq:app-jordan-analytic-series} with the general entropy expansions in Eqs.~\eqref{eq:P2-taylor} and \eqref{eq:app-P3-expansion}, we obtain
  \[
    P_2(x)=\operatorname{tr}_J(x^2),\qquad P_3(x)=\operatorname{tr}_J(x^3)\qquad(x\in W).
  \]
  Since $\lambda(x+cb)=\lambda(x)+c\ones$, Eqs.~\eqref{eq:app-P2-extension} and \eqref{eq:app-P3-extension} extend both identities to $V$.
  Polarization of $P_2$ gives the trace inner product, and its associativity with the Jordan product gives
  \[
    dP_3(x)(y)=3\operatorname{tr}_J(x^2\circ y)=3\ip{x^2}{y},
    \qquad \tfrac13\nabla P_3(x)=x^2.
  \]
Writing $\circ_J$ for the original Jordan product, we have $Q(x)=x\circ_J x$.
  Polarizing this square map yields
  \[
    \begin{aligned}
      x\circ y&=\frac12\bigl(Q(x+y)-Q(x)-Q(y)\bigr)\\
      &=\frac12\bigl((x+y)\circ_J(x+y)-x\circ_J x-y\circ_J y\bigr)\\
      &=x\circ_J y.
    \end{aligned}
  \]
  Thus, the reconstructed product coincides with the original Jordan product.
  This proves the converse and the claimed correspondence between the entropy coefficients and the Jordan structure.
\end{proof}

\subsection{Comparison with \texorpdfstring{\PMEntropyName}{PM entropy}}\label{app:regularity-pm}
Theorem~\ref{thm:eja} characterizes Euclidean Jordan-algebraic models by capacity saturation and third-order regularity of \ObsEntropyName.
Importantly, neither the uniqueness of the maximizing state nor the nondegeneracy of the quadratic term is imposed as an independent assumption.

We show that this characterization fails when \ObsEntropyName{} is replaced by \PMEntropyName{} while keeping the same entropic conditions.
Indeed, even capacity saturation together with real analyticity around an interior maximizing state does not imply Jordan-algebraic structure.

\begin{proposition}\label{prop:app-pm-trapezoid}
  Consider the GPT with the state space in Eq.~\eqref{eq:pm-trapezoid}, represented in homogeneous coordinates by
  \[
    V=\R^3,\qquad \Omega=\{(1,x,y):0\leq y\leq1,\ |x|\leq1+y\},\qquad K=\cone\Omega,\qquad u(t,x,y)=t.
  \]
  Its information capacity is $N=2$, and its state cone with its normalization is not order-isomorphic to an EJA cone with the canonical trace.
  Nevertheless, $\max_{\rho\in\Omega}\PMEntropySymbol(\rho)=\log_2 N=1$, and $\PMEntropySymbol$ is real analytic in a neighbourhood of the interior maximizing state $\omega_0=(1,0,1/2)$.
  In contrast, $\max_{\rho\in\Omega}\ObsEntropySymbol(\rho)=h_2(2/5)<1$, where $h_2(t):=H(t,1-t)$ denotes the binary Shannon entropy.
\end{proposition}
\begin{proof}
  \par\medskip\noindent\textbf{Capacity and the normalized extreme effects.}\par\nopagebreak
  We suppress the first coordinate of each normalized state in the following computations and write effects as affine functions of $(x,y)$ on the state space.
  The capacity is at least two because the measurement with effects $y$ and $1-y$ distinguishes a state on the upper edge from a state on the lower edge.
By the capacity bound in Appendix~\ref{app:gpt-framework}, $N\leq\dim V=3$.
  If three states were perfectly distinguishable, their \DistinguishingMeasurementAbbr{} would be an affine map from $\Omega$ onto the two-dimensional probability simplex, mapping the three states to its three vertices.
  Such a map must be an affine isomorphism on the affine hull of $\Omega$ because its image has the same dimension.
  This contradicts the fact that $\Omega$ has four extreme points, whereas the simplex has three.
  Hence, $N=2$.
  As shown in Appendix~\ref{app:third-order}, the capacity of a normalized EJA model equals its Jordan rank.
  A rank-two EJA has a normalized state space affinely isomorphic either to a line segment or to a Euclidean ball\cite{FK}.
  The trapezoid is two-dimensional and is not centrally symmetric, since its two nonhorizontal edges are not parallel, so neither possibility applies.

  The normalized extreme effects in this GPT are
  \begin{equation}\label{eq:app-trapezoid-effects}
    f_1(x,y)=y,\qquad f_2(x,y)=1-y,\qquad f_3(x,y)=\frac{1+y+x}{4},\qquad f_4(x,y)=\frac{1+y-x}{4}.
  \end{equation}
An affine function $g(x,y)=\alpha+\beta x+\gamma y$ is nonnegative on the trapezoid if and only if
  \[
    \alpha\geq|\beta|,\qquad \alpha+\gamma\geq2|\beta|.
  \]
  Writing $\beta_\pm:=\max\{\pm\beta,0\}$, we have
  \[
    \begin{aligned}
      g={}&(\alpha+\gamma-2|\beta|)f_1+(\alpha-|\beta|)f_2\\
      &+4\beta_+f_3+4\beta_-f_4.
    \end{aligned}
  \]
  All coefficients are nonnegative for $g\in E$, so these four effects generate $E$.
  Moreover, each $f_j$ vanishes on a distinct edge of the trapezoid.
  In any positive decomposition of $f_j$, both summands must vanish on that edge and hence be proportional to $f_j$.
  Thus, these effects generate precisely the extreme rays of $E$.
  Since $M_K(f_j)=1$ for every $j$, they are the normalized extreme effects.
  They satisfy $f_1+f_2=u$ and $f_3+f_4=f_1+f_2/2$.

  \par\medskip\noindent\textbf{\PMEntropyName.}\par\nopagebreak
  Every \PrimitiveMeasurementAbbr{} has effects proportional to the $f_j$.
  Merging effects on the same extreme ray yields another \PrimitiveMeasurementAbbr, and the Shannon entropy cannot increase under this deterministic coarse-graining.
  Since the four effects span the three-dimensional dual space and their only independent linear relation is $f_3+f_4=f_1+f_2/2$, the normalization of a measurement after such merging gives the family
  \begin{equation}\label{eq:app-trapezoid-pm-family}
    M_t=\bigl((1-t)f_1,(1-t/2)f_2,tf_3,tf_4\bigr),\qquad 0\leq t\leq1,
  \end{equation}
  with zero effects omitted.
  Conversely, every member of this family is a \PrimitiveMeasurementAbbr{} after the zero effects have been removed.
  For fixed $(x,y)$, the probability distribution $M_t(x,y)$ depends affinely on $t$ if zero outcomes are retained.
  Concavity of the Shannon entropy then implies that the minimum over $t\in[0,1]$ is attained at an endpoint.
  Consequently,
  \begin{equation}\label{eq:app-trapezoid-pm-formula}
    \PMEntropySymbol(x,y)=\min\left\{h_2(y),\ H\left(\frac{1+y+x}{4},\frac{1+y-x}{4},\frac{1-y}{2}\right)\right\}.
  \end{equation}
  Equation~\eqref{eq:app-trapezoid-pm-formula} gives $\PMEntropySymbol(x,y)\leq h_2(y)\leq1$.
  At $(0,1/2)$ the two endpoint entropies satisfy
  \[
    H(1/2,1/2)=1< -\log_2(3/8)\leq H(3/8,3/8,1/4).
  \]
Hence, $\PMEntropySymbol(0,1/2)=1$.
  Since the inequality between the two endpoint entropies is strict at $(0,1/2)$, continuity ensures that the same endpoint measurement remains optimal throughout a neighbourhood of this state.
  Thus, $\PMEntropySymbol(x,y)=h_2(y)$ in that neighbourhood, and hence $\PMEntropySymbol$ is real analytic there.

  \par\medskip\noindent\textbf{\ObsEntropyName{} in the same model.}\par\nopagebreak
  We use the order-extraction result of Appendix~\ref{app:preliminaries} to evaluate the entropy without assuming that the \PrimitiveObservableAbbrPlural{} of the trapezoid coincide with its \PrimitiveMeasurementAbbrPlural.
By Lemma~\ref{lem:app-extract}, all four normalized extreme effects are \PrimitiveObservableAbbr{} effects.
  Since none of them equals $u$, there exists a nontrivial \PrimitiveObservableAbbr.
  Together with $N=2$ and Lemma~\ref{lem:app-observable-refinement}, this implies that every \PrimitiveObservableAbbr{} has exactly two outcomes and is of the form $(e,u-e)$ with $e,u-e\in\PIOEffectSet$.
  Define $m(\rho):=\min_{j\in[4]}f_j(\rho)$.
  For $e\in\PIOEffectSet$, write $e=\sum_j a_jf_j$ with $a_j\geq0$ by Eq.~\eqref{eq:app-generators}.
  By Lemma~\ref{lem:app-observable-refinement}, $1=M_K(e)\leq\sum_j a_j$, and hence
  \[
    e(\rho)=\sum_j a_jf_j(\rho)\geq m(\rho)\sum_j a_j\geq m(\rho).
  \]
  Applying the same bound to the complementary effect gives $e(\rho)\in[m(\rho),1-m(\rho)]$ for each binary \PrimitiveObservableAbbr.
  Since $f_j\in\PIOEffectSet$ for all $j$, the lower endpoint is attained by some effect.
  Also, $m(\rho)\leq\min\{y,1-y\}\leq1/2$.
  The symmetry and monotonicity of $h_2$ on the corresponding interval give
  \begin{equation}\label{eq:app-trapezoid-pio-formula}
    \ObsEntropySymbol(x,y)=h_2\left(\min\left\{y,1-y,\frac{1+y-|x|}{4}\right\}\right).
  \end{equation}
  To maximize the expression, use the bound
  \[
    m(x,y)\leq\min\{1-y,(1+y)/4\}\leq2/5,
    \qquad m(0,3/5)=2/5,
  \]
  where $m(x,y)$ denotes $m(\rho)$ in the affine coordinates.
  Thus, $\max_{\rho\in\Omega}\ObsEntropySymbol(\rho)=h_2(2/5)<1$.
\end{proof}

To clarify the relation to Theorem~\ref{thm:eja}, consider a perturbation $z=(0,\xi,\eta)\in W$ around the capacity-saturating state $\omega_0$.
By the local expression of \PMEntropyName{} established above,
\[
  \begin{aligned}
    \PMEntropySymbol(\omega_0+z)&=h_2(1/2+\eta)\\
    &=\log_2 N-\frac{2}{\ln 2}\eta^2+O(\norm{z}^4).
  \end{aligned}
\]
Thus, the model satisfies capacity saturation and both second- and third-order regularity in precisely the sense used in Theorem~\ref{thm:eja}, with \ObsEntropyName{} replaced by \PMEntropyName: the linear and cubic terms vanish, and the quadratic term is generated by the symmetric bilinear form $B(z,z')=-4\eta\eta'/\ln 2$ for $z'=(0,\xi',\eta')$.
Nevertheless, the model is not Jordan-algebraic.

Moreover, the difference between the two entropies already appears at the level of capacity saturation.
Even though \PMEntropyName{} attains the capacity bound, there is no state at which all normalized extreme effects take the same value.
Indeed, if $f_j(\omega)=c$ for every $j$, the relations
\[
  f_1+f_2=u,\qquad f_3+f_4=f_1+\tfrac12 f_2
\]
would imply $2c=1$ and $2c=3c/2$, a contradiction.

In the affine coordinates $(x,y)$ of Proposition~\ref{prop:app-pm-trapezoid}, the Hessian of \PMEntropyName{} at $\omega_0$ is
\begin{equation}\label{eq:app-trapezoid-hessian}
  D^2\PMEntropySymbol(\omega_0)=-\frac{4}{\ln 2}\begin{pmatrix}0&0\\0&1\end{pmatrix}.
\end{equation}
The Hessian is degenerate, and the maximum is not unique, since $\PMEntropySymbol(x,1/2)=1$ for all sufficiently small $|x|$.
Thus, even real analyticity together with capacity saturation of \PMEntropyName{} guarantees neither the uniqueness of the maximizing state nor the nondegeneracy of the quadratic term.
In contrast, capacity saturation of \ObsEntropyName{} guarantees a unique maximizing state by Theorem~\ref{thm:app-saturation} and Lemma~\ref{lem:app-uz}, and, as shown in the proof of Theorem~\ref{thm:hessian}, second-order regularity makes the quadratic term negative definite without any additional assumption.
These properties are derived, rather than assumed, in the characterization based on \ObsEntropyName.
The trapezoidal model therefore demonstrates that the choice of entropy is essential to the structural characterization in Theorem~\ref{thm:eja}.
However, this counterexample does not rule out a different characterization based on PM entropy that separately requires a nondegenerate quadratic term or a unique maximizing state.

\section{Characterization of complex quantum theory}\label{app:quantum}
Theorem~\ref{thm:eja} characterizes the normalized state cones of EJAs by capacity saturation and third-order regularity.
To distinguish complex quantum systems from other Jordan models, we apply this characterization to an admissible self-composite.
The following two lemmas relate the extreme rays of the local effect cones to those of the composite and, in the Jordan case, establish multiplicativity of the rank without imposing compatibility between the local and composite Jordan products.

\begin{lemma}\label{lem:app-product-extreme}
  Let $K_{AB}$ be an admissible composition cone and let $e\in E_A$ and $f\in E_B$ be nonzero elements generating extreme rays of their respective cones.
  Then $e\otimes f$ generates an extreme ray of $E_{AB}$.
  If $e$ and $f$ are normalized extreme effects, then so is $e\otimes f$.
\end{lemma}
\begin{proof}
  By duality, $E_{AB}$ lies between the minimal and maximal tensor products of $E_A$ and $E_B$.
  Choose $\tau_X\in\ri\Omega_X$ for $X=A,B$, and regard $E_X$ as a state cone with normalization functional given by evaluation at $\tau_X$ (using the canonical identification of $V_X$ with its bidual).
  Let $0\leq_{E_{AB}}h\leq_{E_{AB}}e\otimes f$.
  Its marginals satisfy the following bounds, where $\id_X$ denotes the identity on $V_X^*$:
  \[
    \begin{aligned}
      0&\leq_{E_A}(\id_A\otimes\tau_B)h\leq_{E_A}f(\tau_B)e,\\
      0&\leq_{E_B}(\tau_A\otimes\id_B)h\leq_{E_B}e(\tau_A)f.
    \end{aligned}
  \]
  Since $e$ and $f$ generate extreme rays, Lemma~\ref{lem:app-marginal}, applied to the dual cones, gives
  \[
    h\in(\R e)\otimes(\R f)=\R(e\otimes f).
  \]
  Hence, $h=t(e\otimes f)$ for some $t\in[0,1]$, establishing extremality.

  If $e,f$ are normalized extreme effects, their product is an effect by Appendix~\ref{app:gpt-composites}.
  Choose $\alpha\in\Omega_A$ and $\beta\in\Omega_B$ with $e(\alpha)=f(\beta)=1$; then
  \[
    1=(e\otimes f)(\alpha\otimes\beta)\leq M_{K_{AB}}(e\otimes f)\leq1.
  \]
  This proves normalization.
\end{proof}

\begin{lemma}\label{lem:app-rank-product}
  Suppose that the local models $A$ and $B$ and an admissible composite $AB$ are order-isomorphic to cones of squares of EJAs equipped with their canonical Jordan traces.
  The products of the effects corresponding to any two local Jordan frames correspond to a Jordan frame of the composite EJA.
  In particular,
  \begin{equation}\label{eq:app-jordan-rank-product}
    \rank(AB)=\rank(A)\rank(B).
  \end{equation}
\end{lemma}
\begin{proof}
  Let $(e_i)_{i=1}^{n_A}$ and $(f_j)_{j=1}^{n_B}$ be the effects corresponding to local Jordan frames, where $n_A=\rank(A)$ and $n_B=\rank(B)$.
  These effects are normalized extreme effects with respect to the canonical trace pairings of the respective local EJAs.
  By Lemma~\ref{lem:app-product-extreme}, each $e_i\otimes f_j$ is a normalized extreme effect of the composite.
  Under the trace inner product of the composite EJA, its Riesz representative is therefore a primitive idempotent.
  Writing $\widehat{e_i\otimes f_j}$ for the composite Riesz representatives and $b_{AB}$ for the composite Jordan unit, we obtain
  \[
    \sum_{i,j}e_i\otimes f_j=u_A\otimes u_B=u_{AB},\qquad
    \sum_{i,j}\widehat{e_i\otimes f_j}=b_{AB}.
  \]
  By the converse argument of Theorem~\ref{thm:eja}, primitive idempotents summing to the Jordan unit are pairwise orthogonal.
  They form a Jordan frame of cardinality $n_A n_B$, which proves Eq.~\eqref{eq:app-jordan-rank-product}.
\end{proof}

The identification of effects with elements of the underlying EJA in Lemma~\ref{lem:app-rank-product} uses the canonical trace inner product of each model separately.
In particular, the lemma does not assume a tensor-product identity for the Jordan products.

\begin{proof}[Proof of Theorem~\ref{thm:complex}]
  \par\smallskip\noindent\textbf{Local Jordan structure.}\par
  By Theorem~\ref{thm:eja}, the composite model $AA$ is order-isomorphic to the cone of squares of an EJA equipped with its canonical Jordan trace.
  We identify the composite with this Jordan model when discussing its algebraic structure.
  Fix a pure state $\varphi\in\Omega_A$ of the second copy of $A$.
  By Eq.~\eqref{eq:app-pure-marginal-face} and the subsequent identification of the pure-marginal face, the map $x\mapsto x\otimes\varphi$ is a normalization-preserving order isomorphism from $K_A$ onto the face
  \[
    F_\varphi=\{z\in K_{AA}:z_B\in\R_{\geq0}\varphi\},
  \]
  where the subscript $B$ denotes the marginal of the second copy of $A$.

  Every face of an EJA cone is the cone of squares of a Peirce-1 subalgebra\cite{FK}.
  For an idempotent $c$ in the composite EJA, this subalgebra is
  \[
    V_1(c):=\{z\in V_{AA}:c\circ z=z\},
  \]
  with Jordan unit $c$.
  A primitive idempotent of the face subalgebra generates an extreme ray of the face.
  Since an extreme ray of a face is also an extreme ray of the entire cone, the correspondence between extreme rays and primitive idempotents (Ref.~\citenum{FK}) implies that it is primitive in the composite EJA.
  In particular, for a Jordan frame $(c_i)$ of the face subalgebra and real coefficients $\lambda_i$, the restriction of the canonical composite trace satisfies
  \[
    \operatorname{tr}_J^{AA}\left(\sum_i\lambda_i c_i\right)
    =\sum_i\lambda_i
    =\operatorname{tr}_J^{\mathrm{face}}\left(\sum_i\lambda_i c_i\right).
  \]
  Since every element of the face subalgebra admits such a spectral decomposition, its canonical trace agrees with the restriction of the composite trace on its entire linear span.
  The normalization-preserving order isomorphism onto $F_\varphi$ therefore identifies $K_A$ with an EJA cone and $u_A$ with its canonical Jordan trace.
  No entropy condition on $A$ itself has been used.

  \par\smallskip\noindent\textbf{Irreducibility of the self-composite.}\par
  A cone is irreducible if it is not a direct sum of two nonzero cones in complementary linear subspaces.
  An EJA is simple if its only ideals are the zero ideal and the entire algebra, where an ideal is a linear subspace $J$ satisfying $V\circ J\subseteq J$.
  The cones of squares of simple EJAs are irreducible, and the decomposition of an EJA into simple ideals induces the decomposition of its cone into irreducible cones\cite{FK}.
  Suppose first that $K_A$ is irreducible and write the composite cone as the direct sum $K_{AA}=\bigoplus_t C_t$ of its irreducible components.
  Any face $F$ of this cone satisfies
  \[
    F=\bigoplus_t(F\cap C_t),
  \]
  because each positive summand of an element of $F$ belongs to $F$.
  Since $F_\varphi$ is order-isomorphic to the irreducible cone $K_A$, its face decomposition has exactly one nonzero summand, so $F_\varphi\subseteq C_{t(\varphi)}$ for some $t(\varphi)$.
  Similarly, $\widetilde F_\psi:=\{z\in K_{AA}:z_A\in\R_{\geq0}\psi\}\subseteq C_{s(\psi)}$ for a pure state $\psi$ of the first copy.
  For any local pure states $\psi,\varphi$,
  \[
    0\ne\psi\otimes\varphi\in F_\varphi\cap\widetilde F_\psi
    \subseteq C_{t(\varphi)}\cap C_{s(\psi)}.
  \]
  Distinct direct summands intersect only at zero, so $t(\varphi)=s(\psi)$ for every pair.
  Thus, some common component $C_{t_0}$ contains every pure product state, and
  \[
    \Span C_{t_0}\supseteq\Span\{\psi\otimes\varphi:\psi,\varphi\in\operatorname{ext}\Omega_A\}
    =V_A\otimes V_A=V_{AA}.
  \]
  Here we used that the local pure states span $V_A$ and local tomography holds.
  Since the components form a direct sum, $K_{AA}=C_{t_0}$; both EJAs are simple.

  \par\smallskip\noindent\textbf{Classification by rank and dimension.}\par
  Let $n$ be the Jordan rank of the simple local EJA.
  If $n=1$, the local cone is the one-dimensional classical cone $\R_{\geq0}$.
  For $n\geq2$, let $\delta$ be the Peirce constant, namely, the common real dimension of the off-diagonal Peirce spaces
  \[
    V_{ij}:=\{x\in V_A:c_i\circ x=c_j\circ x=x/2\}\qquad(i\neq j)
  \]
  associated with distinct members of a local Jordan frame $(c_i)_{i=1}^n$.
  The dimension formula for simple EJAs (Sec.~IV.2 of Ref.~\citenum{FK}) gives
  \[
    d:=\dim V_A=n+\frac{\delta}{2}n(n-1).
  \]
  Lemma~\ref{lem:app-rank-product} and local tomography give $\rank(AA)=n^2$ and $\dim V_{AA}=d^2$, respectively.
  Since the composite EJA is simple, its Peirce constant $\delta'$ satisfies
  \begin{align*}
    n^2+\frac{\delta'}2 n^2(n^2-1)
    &=\left(n+\frac{\delta}{2}n(n-1)\right)^2,\\
    \delta'&=\frac{\delta[4+\delta(n-1)]}{2(n+1)}.
  \end{align*}
  The composite has rank $n^2\geq4$, so the classification of simple EJAs restricts $\delta'$ to $\{1,2,4\}$ (Chapter~V of Ref.~\citenum{FK}).
  For local rank $n\geq3$, the possible values of $\delta$ and the resulting values of $\delta'$ are listed in Table~\ref{tab:app-peirce}.
  \begin{table}[tbp]
    \centering
    \caption{Peirce constants of simple local EJAs of rank $n\geq3$ and the values required of an admissible simple Jordan self-composite.}\label{tab:app-peirce}
    \begin{tabular}{@{}lll@{}}
      \toprule
      Local EJA & $\delta$ & $\delta'$ \\
      \midrule
      Real symmetric matrices & $1$ & $(n+3)/(2(n+1))<1$ \\
      Complex Hermitian matrices & $2$ & $2$ \\
      Quaternionic Hermitian matrices & $4$ & $8n/(n+1)>4$ \\
      Exceptional algebra ($n=3$) & $8$ & $20$ \\
      \bottomrule
    \end{tabular}
  \end{table}
  Only the complex Hermitian matrix algebra is compatible with the allowed values of $\delta'$.
  For local rank $n=2$, a simple EJA is a spin factor, with an integer Peirce constant $\delta\geq1$ (Corollary~IV.1.5 of Ref.~\citenum{FK}).
  Substituting $n=2$ into the formula for $\delta'$, we obtain
  \[
    \delta'=\frac{\delta(\delta+4)}6=
    \begin{cases}
      5/6 & \delta=1,\\
      2 & \delta=2,\\
      7/2 & \delta=3,\\
      \text{at least }16/3 & \delta\geq4.
    \end{cases}
  \]
  The only admissible value is again $\delta=2$, corresponding to the complex Hermitian $2\times2$ matrix algebra.
  Thus, in every irreducible case, the normalized local model is order-isomorphic to $\PSD_n$ with its standard matrix trace.

  \par\smallskip\noindent\textbf{Reduction to irreducible sectors.}\par\nopagebreak
  For a general local EJA, let $K_A=\bigoplus_s K_s$ and $V_A=\bigoplus_s V_s$ be the decompositions into simple Jordan sectors and their underlying spaces.
  Write $n_s$ for the Jordan rank of sector $s$ and $u_s$ for its canonical trace extended by zero to all other sectors, so that $u_A=\sum_s u_s$.
  For each sector $s$, define $e_{ss}:=u_s\otimes u_s$ and consider
  \[
    F_{ss}:=K_{AA}\cap\ker(u_{AA}-e_{ss}).
  \]
  Since $0\leq_{E_{AA}}e_{ss}\leq_{E_{AA}}u_{AA}$, the functional $u_{AA}-e_{ss}$ is positive.
  Thus, $F_{ss}$ is an exposed face of $K_{AA}$.
  By the face structure of EJA cones and the trace restriction established in the first part of the proof, $F_{ss}$ is itself an EJA cone with its canonical trace.

  We show that $F_{ss}$ is an admissible self-composition cone for sector $s$.
  First, for any $z\in K_{AA}$, we have
  \begin{equation}\label{eq:app-sector-marginals}
    z\in F_{ss}\quad\Longleftrightarrow\quad z_A\in K_s,\ z_B\in K_s.
  \end{equation}
  Positivity of product effects gives the two order bounds
  \[
    e_{ss}\leq_{E_{AA}}u_s\otimes u_A\leq_{E_{AA}}u_{AA},\qquad
    e_{ss}\leq_{E_{AA}}u_A\otimes u_s\leq_{E_{AA}}u_{AA}.
  \]
  For $z\in F_{ss}$, evaluation on $z$ and equality $e_{ss}(z)=u_{AA}(z)$ imply
  \[
    (u_A-u_s)(z_A)=(u_A-u_s)(z_B)=0.
  \]
  Strict positivity of the sector traces on nonzero positive elements implies $z_A,z_B\in K_s$.
  Conversely, if $z_A,z_B\in K_s$, then
  \begin{align*}
    (u_{AA}-e_{ss})(z)
      &=((u_A-u_s)\otimes u_A)(z)+(u_s\otimes(u_A-u_s))(z)\\
      &\leq (u_A-u_s)(z_A)+(u_A-u_s)(z_B)=0.
  \end{align*}
  Both summands are nonnegative on $K_{AA}$, so $z\in F_{ss}$, proving Eq.~\eqref{eq:app-sector-marginals}.

  By Lemma~\ref{lem:app-marginal}, the face $F_{ss}$ is contained in $V_s\otimes V_s$.
  Since all positive products from $K_s$ belong to $F_{ss}$ by Eq.~\eqref{eq:app-sector-marginals}, their linear span gives $\Span F_{ss}=V_s\otimes V_s$, and their conic hull gives $K_s\otimes_{\min}K_s\subseteq F_{ss}$.
  To establish the upper inclusion, extend arbitrary positive functionals on $K_s$ by zero on all other local sectors. Their products are nonnegative on $F_{ss}$. We thus obtain
  \begin{equation}\label{eq:app-sector-composite}
    K_s\otimes_{\min}K_s\subseteq F_{ss}\subseteq K_s\otimes_{\max}K_s,
    \qquad \Span F_{ss}=V_s\otimes V_s.
  \end{equation}
  The normalization on this face is the restriction of $u_A\otimes u_A$, which is $u_s\otimes u_s$ on $V_s\otimes V_s$.
  Therefore, Eq.~\eqref{eq:app-sector-composite} defines an admissible locally tomographic self-composite of sector $s$ under the no-restriction hypothesis.
  Since $K_s$ is irreducible and admits the normalized EJA cone $F_{ss}$ as an admissible locally tomographic self-composite, the preceding irreducibility and classification arguments apply.
  Thus, $K_s$ is order-isomorphic to $\PSD_{n_s}$ with its canonical matrix trace.
  Taking the direct sum of these order isomorphisms proves Eq.~\eqref{eq:complex-algebra-cone}.

  \par\smallskip\noindent\textbf{Converse and the composition rule in the irreducible case.}\par
  For a local model given by Eq.~\eqref{eq:complex-algebra-cone}, the standard self-composite of the finite-dimensional complex $C^*$-algebra has state cone and normalization
  \[
    K_{AA}=\bigoplus_{s,t}\PSD_{n_sn_t},\qquad
    u_{AA}=\sum_{s,t}\Tr_{st}.
  \]
  In the standard tensor-product coordinates, the cone contains all positive product states and pairs nonnegatively with every positive product effect.
  Moreover,
  \[
    \dim V_{AA}=\sum_{s,t}(n_sn_t)^2=\Bigl(\sum_s n_s^2\Bigr)^2=(\dim V_A)^2,
  \]
  and the underlying real vector space is identified with $V_A\otimes V_A$.
  Thus, this is an admissible locally tomographic self-composite under the no-restriction hypothesis.
  Theorem~\ref{thm:eja} gives capacity saturation and third-order regularity because the composite is an EJA model with its canonical trace.
  Finally, if the local cone is irreducible and non-classical, it is order-isomorphic to $\PSD_n$ for $n\geq2$ with trace normalization.
  In these fixed local quantum coordinates, capacity saturation of the composite alone is sufficient to apply Theorem~\ref{thm:local}.
  Consequently,
  \[
    K_{AA}=\PSD_{n^2}\quad\text{or}\quad K_{AA}=\Gamma(\PSD_{n^2}).
  \]
\end{proof}

The characterization concerns the normalized state and effect cones.
It does not determine the allowed transformations, reversible interactions, Lie bracket, orientation of the complex structure, or consistency of composition for arbitrary numbers of systems.
For reducible local models, no assertion is made that partial-transposition choices can be made uniform across all pairs of sectors.

\end{document}